\pdfoutput=1
\documentclass[acmsmall,screen,nonacm]{acmart}
\usepackage{amsmath,amssymb,amsthm,mathtools}
\usepackage{stmaryrd}
\usepackage{microtype}
\usepackage{hyperref}
\usepackage{braket}   
\usepackage{listings}
\usepackage{fancyhdr}

\usepackage{booktabs}                        
\usepackage{subcaption}   
\usepackage{graphicx}
\usepackage{dsfont}
\usepackage[all]{xy}
\usepackage{multirow}
\usepackage{qcircuit}

\usepackage{caption}
\usepackage{float}
\usepackage{placeins}
\usepackage{array}

\usepackage{comment}

\definecolor{loccbg}{rgb}{0.96,0.97,0.98} 
\definecolor{locckey}{RGB}{0, 51, 179}     
\definecolor{loccquant}{RGB}{128, 0, 128}  
\definecolor{locctype}{RGB}{166, 38, 164}    
\definecolor{loccop}{RGB}{200, 50, 50}       
\definecolor{locccomment}{RGB}{80, 161, 79}    
\definecolor{loccstring}{RGB}{193, 132, 1}
\definecolor{loccsurfline}{RGB}{239, 247, 255}
\definecolor{loccsurflinealt}{RGB}{250, 253, 255}
\definecolor{loccmodelline}{RGB}{244, 244, 244}
\definecolor{loccmodellinealt}{RGB}{251, 251, 251}

\makeatletter
\lst@Key{numbers}{none}{%
    \def\lst@PlaceNumber{\lst@linebgrd}%
    \lstKV@SwitchCases{#1}%
    {none:\\%
     left:\def\lst@PlaceNumber{\llap{\normalfont
                \lst@numberstyle{\thelstnumber}\kern\lst@numbersep}\lst@linebgrd}\\%
     right:\def\lst@PlaceNumber{\rlap{\normalfont
                \kern\linewidth \kern\lst@numbersep
                \lst@numberstyle{\thelstnumber}}\lst@linebgrd}%
    }{\PackageError{Listings}{Numbers #1 unknown}\@ehc}}
\lst@Key{linebackgroundcolor}{}{\def\lst@linebgrdcolor{#1}}
\lst@Key{linebackgroundsep}{0pt}{\def\lst@linebgrdsep{#1}}
\lst@Key{linebackgroundwidth}{\linewidth}{\def\lst@linebgrdwidth{#1}}
\lst@Key{linebackgroundheight}{\ht\strutbox}{\def\lst@linebgrdheight{#1}}
\lst@Key{linebackgrounddepth}{\dp\strutbox}{\def\lst@linebgrddepth{#1}}
\lst@Key{linebackgroundcmd}{\color@block}{\def\lst@linebgrdcmd{#1}}
\newcommand{\lst@linebgrd}{%
    \ifx\lst@linebgrdcolor\empty\else
    \rlap{%
        \lst@basicstyle
        \color{-.}%
        \lst@linebgrdcolor{%
        \kern-\dimexpr\lst@linebgrdsep\relax%
        \lst@linebgrdcmd{\lst@linebgrdwidth}{\lst@linebgrdheight}{\lst@linebgrddepth}%
        }%
    }%
    \fi
}
\makeatother

\lstdefinestyle{quantum-locc}{
    language=Erlang,
    backgroundcolor=\color{loccbg},   
    basicstyle=\ttfamily\small,     
    numbers=left,
    numbersep=8pt,
    numberstyle=\tiny\color{gray},
    frame=lines,                     
    rulecolor=\color{black!20},    
    breaklines=true,
    columns=fullflexible,           
    keepspaces=true,
    showstringspaces=false,
    mathescape=true,                  
    commentstyle=\color{locccomment}\itshape,
    stringstyle=\color{loccstring},
    keywordstyle=\color{locckey}\bfseries,
    morekeywords={let, if, else, then, end, receive, case, of},
    keywords=[2]{CNOT, CX, H, CZ, Z, X, meas, tele_send, start_send, tele_recv, start_recv, self, spawn},
    keywordstyle=[2]\color{loccquant}\bfseries,
    keywords=[3]{true, false, qstate, undefined},
    keywordstyle=[3]\color{locctype},
    literate=
        {->}{{\textcolor{loccop}{$\to$}}}2           
        {<-}{{\textcolor{loccop}{$\leftarrow$}}}2    
        {:=}{{\textcolor{loccop}{$\coloneqq$}}}2     
        {!}{{\textcolor{orange}{\textbf{!}}}}1       
        {?}{{\textcolor{orange}{\textbf{?}}}}1       
        {_}{{\_}}1                                   
}

\lstdefinestyle{locc-surface-panel}{
    style=quantum-locc,
    backgroundcolor=\color{white},
    frame=none,
    numbers=none,
    basicstyle=\ttfamily\scriptsize,
    aboveskip=0.1em,
    belowskip=0.1em,
    linebackgroundcolor={\ifodd\value{lstnumber}\color{loccsurfline}\else\color{loccsurflinealt}\fi},
    linebackgroundheight=0.98\baselineskip,
    linebackgrounddepth=0.22\baselineskip
}

\lstdefinestyle{locqhl-model-panel}{
    style=quantum-locc,
    language={},
    backgroundcolor=\color{white},
    frame=none,
    numbers=none,
    basicstyle=\footnotesize,
    keywordstyle=\color{black},
    keywordstyle=[2]\color{black},
    keywordstyle=[3]\color{black},
    aboveskip=0.1em,
    belowskip=0.1em,
    linebackgroundcolor={\ifodd\value{lstnumber}\color{loccmodelline}\else\color{loccmodellinealt}\fi},
    linebackgroundheight=0.98\baselineskip,
    linebackgrounddepth=0.22\baselineskip
}

\lstnewenvironment{locclisting}[1][]
{
    \lstset{style=quantum-locc, #1}
}
{}

\newcolumntype{L}[1]{>{\raggedright\arraybackslash}p{#1}}
\newcolumntype{C}[1]{>{\centering\arraybackslash}p{#1}}

\def\>{\ensuremath{\rangle}}
\def\<{\ensuremath{\langle}}

\newcommand{\hs}{\mathcal{H}}

\newcommand {\tr} {{\mathit{tr}}}

\newcommand{\sysname}{\textsf{LocQHL}}

\usepackage[inline]{enumitem}
\definecolor{LC}{RGB}{218,112,214}

\usepackage[normalem]{ulem}

\newcommand{\RuleName}[1]{\mbox{(#1)}}
\newcommand{\RuleTarget}[1]{\hypertarget{rule:#1}{\RuleName{#1}}}
\newcommand{\RuleRef}[1]{\hyperlink{rule:#1}{\textsc{#1}}}

\AtEndPreamble{\theoremstyle{acmdefinition}\newtheorem{remark}[theorem]{Remark}\theoremstyle{acmplain}}

\newcommand{\CSKeyword}[1]{\mathbf{#1}}
\newcommand{\CSComm}[1]{#1}
\newcommand{\CSChoice}{\mathbin{\Box}}
\newcommand{\CSFont}{\scriptsize}
\newcommand{\CSLabel}[1]{\textcolor{black!50}{\textit{//\,#1}}}

\newcommand{\CSCode}[1]{\begin{array}[t]{@{}>{\textstyle}l@{}}#1\end{array}}
\newsavebox{\CSBoxA}\newsavebox{\CSBoxB}\newsavebox{\CSBoxC}
\newlength{\CSBarHt}\newlength{\CSBarDp}
\newcommand{\CSBarFit}[1]{%
  \ifdim\ht#1>\CSBarHt\setlength{\CSBarHt}{\ht#1}\fi
  \ifdim\dp#1<\CSBarDp\setlength{\CSBarDp}{\dp#1}\fi}
\newcommand{\CSBar}{\vrule height\CSBarHt depth\CSBarDp width0.4pt\hskip1.5pt\vrule height\CSBarHt depth\CSBarDp width0.4pt}
\newcommand{\CSParL}[4]{%
  \sbox{\CSBoxA}{$\CSCode{#2}$}\sbox{\CSBoxB}{$\CSCode{#4}$}%
  \setlength{\CSBarHt}{0pt}\setlength{\CSBarDp}{\maxdimen}%
  \CSBarFit{\CSBoxA}\CSBarFit{\CSBoxB}%
  \begin{array}[t]{@{}l@{\hspace{0.7em}}c@{\hspace{0.7em}}l@{}}
    \CSLabel{#1} & & \CSLabel{#3}\\
    \usebox{\CSBoxA} & \CSBar & \usebox{\CSBoxB}
  \end{array}}
\newcommand{\CSParThree}[6]{%
  \sbox{\CSBoxA}{$\CSCode{#2}$}\sbox{\CSBoxB}{$\CSCode{#4}$}\sbox{\CSBoxC}{$\CSCode{#6}$}%
  \setlength{\CSBarHt}{0pt}\setlength{\CSBarDp}{\maxdimen}%
  \CSBarFit{\CSBoxA}\CSBarFit{\CSBoxB}\CSBarFit{\CSBoxC}%
  \begin{array}[t]{@{}l@{\hspace{0.7em}}c@{\hspace{0.7em}}l@{\hspace{0.7em}}c@{\hspace{0.7em}}l@{}}
    \CSLabel{#1} & & \CSLabel{#3} & & \CSLabel{#5}\\
    \usebox{\CSBoxA} & \CSBar & \usebox{\CSBoxB} & \CSBar & \usebox{\CSBoxC}
  \end{array}}
\newcommand{\CSPar}[2]{\CSParL{Alice}{#1}{Bob}{#2}}
\newsavebox{\CSProgramBox}
\newcommand{\CSDisplay}[1]{\par\begingroup\CSFont
  \sbox{\CSProgramBox}{$\displaystyle #1$}%
  \noindent\makebox[\linewidth][c]{%
    \ifdim\wd\CSProgramBox>0.98\linewidth
      \resizebox{0.98\linewidth}{!}{\usebox{\CSProgramBox}}%
    \else\usebox{\CSProgramBox}\fi}%
  \par\endgroup}

\newcommand{\CSTele}{\CSPar{
 \mathit{CNOT}[A_1,A_2];H[A_1];\\
 m_1:=M[A_1];m_2:=M[A_2];\\
 p_A:=0;d_{Az}:=\mathit{false};d_{Ax}:=\mathit{false};\\
 \CSKeyword{do}\ (p_A=0\wedge\neg d_{Az});\CSComm{c_z!m_1}\to d_{Az}:=\mathit{true};\\
 \quad\CSKeyword{if}\ d_{Az}\wedge d_{Ax}\ \CSKeyword{then}\ \mathbf{skip};p_A:=1\\
 \quad\CSKeyword{else}\ \mathbf{skip}\ \CSKeyword{fi}\\
 \CSChoice\ (p_A=0\wedge\neg d_{Ax});\CSComm{c_x!m_2}\to d_{Ax}:=\mathit{true};\\
 \quad\CSKeyword{if}\ d_{Az}\wedge d_{Ax}\ \CSKeyword{then}\ \mathbf{skip};p_A:=1\\
 \quad\CSKeyword{else}\ \mathbf{skip}\ \CSKeyword{fi}\ \CSKeyword{od}
}{
 p_B:=0;d_{Bz}:=\mathit{false};d_{Bx}:=\mathit{false};\\
 \CSKeyword{do}\ (p_B=0\wedge\neg d_{Bz});\CSComm{c_z?i}\to d_{Bz}:=\mathit{true};\\
 \quad\CSKeyword{if}\ d_{Bz}\wedge d_{Bx}\ \CSKeyword{then}\\
 \qquad\CSKeyword{if}\ j=1\ \CSKeyword{then}\ X[B]\ \CSKeyword{else}\ \mathbf{skip}\ \CSKeyword{fi};\\
 \qquad\CSKeyword{if}\ i=1\ \CSKeyword{then}\ Z[B]\ \CSKeyword{else}\ \mathbf{skip}\ \CSKeyword{fi};p_B:=1\ \CSKeyword{else}\ \mathbf{skip}\ \CSKeyword{fi}\\
 \CSChoice\ (p_B=0\wedge\neg d_{Bx});\CSComm{c_x?j}\to d_{Bx}:=\mathit{true};\\
 \quad\CSKeyword{if}\ d_{Bz}\wedge d_{Bx}\ \CSKeyword{then}\\
 \qquad\CSKeyword{if}\ j=1\ \CSKeyword{then}\ X[B]\ \CSKeyword{else}\ \mathbf{skip}\ \CSKeyword{fi};\\
 \qquad\CSKeyword{if}\ i=1\ \CSKeyword{then}\ Z[B]\ \CSKeyword{else}\ \mathbf{skip}\ \CSKeyword{fi};p_B:=1\ \CSKeyword{else}\ \mathbf{skip}\ \CSKeyword{fi}\ \CSKeyword{od}
}}

\newcommand{\CSSwap}{\CSParThree{Charlie}{
 \mathit{CNOT}[C_A,C_B];H[C_A];\\
 m_1:=M[C_A];m_2:=M[C_B];\\
 d_{CA}:=\mathit{false};d_{CB}:=\mathit{false};\\
 \CSKeyword{do}\ \neg d_{CA};\CSComm{c_A!m_1}\to\\
 \quad d_{CA}:=\mathit{true}\\
 \CSChoice\ \neg d_{CB};\CSComm{c_B!m_2}\to\\
 \quad d_{CB}:=\mathit{true}\ \CSKeyword{od}
}{Alice}{
 p_A:=0;\\
 \CSKeyword{do}\ p_A=0;\CSComm{c_A?i}\to\\
 \quad\CSKeyword{if}\ i=1\ \CSKeyword{then}\ Z[A]\\
 \quad\CSKeyword{else}\ \mathbf{skip}\ \CSKeyword{fi};\\
 \quad p_A:=1\ \CSKeyword{od}
}{Bob}{
 p_B:=0;\\
 \CSKeyword{do}\ p_B=0;\CSComm{c_B?j}\to\\
 \quad\CSKeyword{if}\ j=1\ \CSKeyword{then}\ X[B]\\
 \quad\CSKeyword{else}\ \mathbf{skip}\ \CSKeyword{fi};\\
 \quad p_B:=1\ \CSKeyword{od}
}}

\newcommand{\CSRCNOT}{\CSPar{
 \mathit{CNOT}[C,A];m_1:=M[A];\\
 p_A:=0;d_A:=\mathit{false};\\
 \CSKeyword{do}\ \neg d_A;\CSComm{c_1!m_1}\to d_A:=\mathit{true}\\
 \CSChoice\ p_A=0;\CSComm{c_2?j}\to\\
 \quad\CSKeyword{if}\ j=1\ \CSKeyword{then}\ Z[C]\ \CSKeyword{else}\ \mathbf{skip}\ \CSKeyword{fi};p_A:=1\ \CSKeyword{od}
}{
 \mathit{CNOT}[B,T];H[B];m_2:=M[B];\\
 p_B:=0;d_B:=\mathit{false};\\
 \CSKeyword{do}\ p_B=0;\CSComm{c_1?i}\to\\
 \quad\CSKeyword{if}\ i=1\ \CSKeyword{then}\ X[T]\ \CSKeyword{else}\ \mathbf{skip}\ \CSKeyword{fi};p_B:=1\\
 \CSChoice\ \neg d_B;\CSComm{c_2!m_2}\to d_B:=\mathit{true}\ \CSKeyword{od}
}}

\newcommand{\CSDInit}[1]{#1}
\newcommand{\CSDExchange}[1]{#1}
\newcommand{\CSDAccept}[1]{#1}
\newcommand{\CSDRetry}[1]{#1}
\newcommand{\CSDistillBody}[2]{%
 \quad\CSDExchange{\CSKeyword{if}\ \mathit{sent}_{#1}\wedge\mathit{recv}_{#1}\ \CSKeyword{then}}\\
 \qquad\CSDAccept{\CSKeyword{if}\ m_{#1}=r_{#1}\ \CSKeyword{then}\ \mathit{done}_{#1}:=\mathit{true}}\ \CSDRetry{\CSKeyword{else}\ k_{#1}:=k_{#1}+1;}\\
 \qquad\quad\CSDRetry{\mathit{CNOT}[#2_c[k_{#1}],#2_t[k_{#1}]];m_{#1}:=M[#2_t[k_{#1}]];}\\
 \qquad\quad\CSDRetry{\mathit{sent}_{#1}:=\mathit{false};\mathit{recv}_{#1}:=\mathit{false}}\ \CSKeyword{fi}\ \CSDExchange{\CSKeyword{else}\ \mathbf{skip}\ \CSKeyword{fi}}}
\newcommand{\CSDistillParty}[4]{
 \CSDInit{k_{#1}:=0;r_{#1}:=0;\mathit{done}_{#1}:=\mathit{false};}\\
 \CSDInit{\mathit{CNOT}[#2_c[k_{#1}],#2_t[k_{#1}]];m_{#1}:=M[#2_t[k_{#1}]];}\\
 \CSDInit{\mathit{sent}_{#1}:=\mathit{false};\mathit{recv}_{#1}:=\mathit{false};}\\
 \CSKeyword{do}\ \CSDExchange{(\neg\mathit{done}_{#1}\wedge\neg\mathit{sent}_{#1});\CSComm{c_{#3}!m_{#1}}\to\mathit{sent}_{#1}:=\mathit{true};}\\
 \CSDistillBody{#1}{#2}\\
 \CSChoice\ \CSDExchange{(\neg\mathit{done}_{#1}\wedge\neg\mathit{recv}_{#1});\CSComm{c_{#4}?r_{#1}}\to\mathit{recv}_{#1}:=\mathit{true};}\\
 \CSDistillBody{#1}{#2}\ \CSKeyword{od}
}
\newcommand{\CSDistill}{\CSPar{\CSDistillParty{A}{a}{AB}{BA}}{\CSDistillParty{B}{b}{BA}{AB}}}

\begin{document}
\title{A Framework for Compositional Verification of LOCC Quantum Protocols}
\author{Le Chang}
\affiliation{%
  \institution{University of Maryland}
  \city{College Park}
  \state{MD}
  \country{USA}}
\email{lchang21@umd.edu}

\author{Kevin Ye}
\affiliation{%
  \institution{University of Maryland}
  \city{College Park}
  \state{MD}
  \country{USA}}
\email{kevinyy@umd.edu}

\author{Junyi Liu}
\affiliation{%
  \institution{University of Maryland}
  \city{College Park}
  \state{MD}
  \country{USA}}
\email{junyiliu@umd.edu}

\author{Xiaodi Wu}
\affiliation{%
  \institution{University of Maryland}
  \city{College Park}
  \state{MD}
  \country{USA}}
\email{xwu@cs.umd.edu}

\author{Mingsheng Ying}
\affiliation{%
  \institution{University of Technology Sydney}
  \city{Sydney}
  \state{NSW}
  \country{Australia}}
\email{mingshengying@gmail.com}

\author{Runzhou Tao}
\affiliation{%
  \institution{University of Maryland}
  \city{College Park}
  \state{MD}
  \country{USA}}
\email{rztao@umd.edu}

\begin{abstract}
Local Operations and Classical Communication (LOCC) protocols are fundamental to distributed quantum computation and quantum networking.
In LOCC, parties may share entangled qubits in advance, perform quantum operations on their own qubits, and coordinate only through classical messages.
Such protocols enable quantum-state transfer and entanglement-assisted gates between remote quantum processors.
Verifying these protocols is essential, and it requires showing that the local actions of all parties, in every order the messages permit, jointly establish the intended global properties.
Existing approaches verify communicating processes through behavioral equivalence or compose proofs of input-output properties for computation and communication steps under mutually exclusive Boolean guards.

We propose \sysname, a compositional Hoare logic that combines proofs of computation and communication to establish quantitative input-output guarantees under nondeterministic communication choices.
Our distributed operational semantics separates scheduling nondeterminism from quantum measurement branching.
It records measurement branches and their probabilities within each schedule, while treating different schedules as nondeterministic alternatives.
On top of this semantics, we develop a proof system using classical-quantum (cq) assertions for local reasoning even when the global state is entangled.
We prove soundness for both partial and total correctness.
We also establish relative completeness under a compatibility condition that allows overlapping guards.

We demonstrate the framework on canonical LOCC benchmarks, including quantum teleportation, entanglement swapping, and BBPSSW entanglement distillation.
These benchmarks demonstrate that \sysname\ supports entanglement shared across parties, messages that arrive in any order, unbounded loops, and quantitative guarantees such as output fidelity.
VeriLocQ, the first automated verifier for a Hoare logic of LOCC protocols, derives the Hoare triples of these protocols from their annotated programs.
A Rocq artifact mechanizes the semantics, the proof rules, the soundness and completeness theorems, and the protocol proofs.
\end{abstract}
\maketitle

\section{Introduction}
\label{sec:intro}

Quantum computers promise to solve problems far beyond the reach of classical machines, yet physical constraints such as wiring, cooling, and crosstalk cap the number of qubits a single processor can hold.
Distributed quantum computing breaks this ceiling by joining many processors into one larger quantum computer~\cite{Main2025DQCOpticalLink}.
Quantum processors can communicate by sharing entangled pairs in advance and exchanging classical messages~\cite{WehnerElkoussHanson2018QuantumInternet}.
Within this setting, \textbf{L}ocal \textbf{O}perations and \textbf{C}lassical \textbf{C}ommunication (\textbf{LOCC}) protocols provide a fundamental programming pattern for transferring quantum states and applying gates across processors~\cite{Chitambar2014LOCC,Eisert2000NonlocalGates}.
For example, in the quantum teleportation protocol, Alice and Bob act on their own qubits and exchange classical messages to transfer Alice's input state to Bob~\cite{Bennett1993Teleportation}.

Verifying LOCC protocols is both important and difficult.
Testing an LOCC protocol is costly and cannot by itself establish correctness for all inputs, motivating rigorous proofs.
Correctness proofs must track what each party can access and how classical communication coordinates their local operations.
Physicists have begun to verify individual protocols in the Lean proof assistant~\cite{BenShahar2026QKDLean}.
These proofs reason directly about the quantum channel that each protocol implements, without using a program logic.
A program logic provides a principled way to organize such proofs, using rules that follow the structure of LOCC programs.

There are many approaches to verify distributed quantum programs~\cite{GayNagarajan2005CQP,FengDuanJiYing2007qCCS,GayNagarajanPapanikolaou2005PRISM,ArdeshirLarijaniGayNagarajan2018QEC,DoTakagiOgata2025CDQL,ChangEtAl2026DisQ}.
Feng et al.~\cite{FengLiYing2022DQP} are the first to verify them with a Hoare logic.
But their cq-assertions map classical states to quantum predicates given as matrices of exponential size, so measurement outcomes must be treated pointwise.
Their logic also requires mutually exclusive guards, so each process fixes the order of its messages.
These restrictions reduce both the efficiency and the expressiveness of the logic.
We present \sysname, a compositional Hoare-style program logic for LOCC protocols.
It builds on the quantum Hoare logic QHL$^+$~\cite{Ying2026QHLPlus} for local computation and on the global-invariant proof system for communicating sequential processes~\cite{Apt09} for communication.
Its proof rules combine reasoning about local computations and matching communications to establish protocol correctness without enumerating interleavings.
Our design addresses the challenges of verifying three key features of LOCC protocols. 
Each party acts only on its own qubits, measurement outcomes are sent as classical messages, and these messages may arrive in any order.

\paragraph{Challenges.}
Combining these two foundations for LOCC raises two challenges.
The first challenge is that a local operation may act on one party's qubits, but the property being proved concerns entanglement across several parties.
Disjoint ownership does not imply that the shared quantum state can be factored into independent states for the parties.

The second challenge is that measurement branching and scheduling nondeterminism occur together.
In teleportation, for example, the four Bell-measurement outcomes are probabilistic branches.
In each branch the two classical messages may arrive in either order.
Measurement outcomes carry probabilities, and message orders are chosen nondeterministically.
Correctness requires summing the weighted outcome contributions under each schedule and establishing the guarantee for every schedule.
Feng et al. require every process to be deterministic, so their programs are semantically deterministic~\cite[Theorem~3.9]{FengLiYing2022DQP}.
\sysname\ admits overlapping guards and requires correctness for every enabled communication choice.

\paragraph{Our Approach.}
For the first challenge, \sysname\ uses global assertions to express entanglement shared across parties.
It verifies local computations using the rules of QHL$^+$~\cite{Ying2026QHLPlus}.
Each party owns its variables and qubits, so local actions of different parties commute on the global state.
Reordering these actions preserves joint outcome probabilities even when their qubits are entangled.

For the second challenge, the semantics keeps measurement outcomes as weighted branches within each schedule and treats different schedules as nondeterministic alternatives.
\sysname\ uses the classical record of a measurement to describe every branch with one global invariant, whatever message order the scheduler picks in that branch.
In teleportation, the scheduler may deliver Alice's two bits in different orders in different measurement branches.
The invariant takes the recorded outcomes as parameters and covers all four branches in either order.
The rule \RuleRef{Distributed} requires this invariant to be preserved by each matching communication followed by both branch bodies.
This establishes correctness under every schedule.
At the end of teleportation, Bob holds the input state in all four branches, and the recorded outcomes still tell them apart.
Because correctness is quantitative, adding up the proofs for individual outcomes requires counting each branch at most once.
The classical record guarantees exactly this.
Our rule \RuleRef{Branch-Accum} adds up the proofs for the individual outcomes of each measurement inside the premises of \RuleRef{Distributed}.

\subsection{Main Contributions}
\begin{itemize}
    \item \textbf{A distributed quantum model for LOCC protocols.}
    We give a CSP-style model combining local classical and quantum computation with synchronous classical communication.

    \item \textbf{A compositional Hoare logic for LOCC protocols.}
    It composes local proofs over global cq-assertions and is sound for partial and total correctness.
    Relative completeness holds on a fixed finite register set under a compatibility condition admitting overlapping guards.
    \item \textbf{Verification of representative LOCC protocols.}
    We verify teleportation, entanglement swapping, BBPSSW entanglement distillation, non-local CNOT, remote state preparation, and phase choice.
    
    \item \textbf{Mechanization and automated verification.}
    The Rocq artifact mechanizes the semantics, the proof rules, the soundness and completeness theorems, and all the case studies.
    VeriLocQ is, to our knowledge, the first automated verifier for a Hoare logic of LOCC protocols.
    It derives the Hoare triples of all case studies from their specifications and annotated programs.

\end{itemize}

\section{Previous Work}
\label{sec:relatwork}
This section relates \sysname\ to program logics and to other verification methods for quantum programs and protocols.

\subsection{Quantum Hoare Logics}
Quantum Hoare logic~\cite{Ying11} uses quantum predicates~\cite{DHondtPanangaden2006QWP} as assertions about quantum programs.
Its extension with classical variables~\cite{FengYing2021QHLClassicalVars} represents an assertion as a map from classical states to quantum predicates, so first-order logic cannot be applied directly to the classical states, which must often be treated pointwise.
QHL$^+$~\cite{Ying2026QHLPlus} removes this drawback by pairing a first-order classical formula with a quantum predicate formula that may depend on classical variables, and adds quantum arrays and parameterized gates.
\sysname\ adopts the cq-assertion language of QHL$^+$.
Ying et al.~\cite{YingZhouLiFeng2022Parallel} verify disjoint parallel quantum programs whose specifications may describe entanglement across processes, and Feng and Xu~\cite{FengX} verify sequential programs with nondeterministic choice.
Neither setting has communication between processes, which is what \sysname\ adds.

\subsection{Distributed Quantum Hoare Logic}
Feng et al.~\cite{FengLiYing2022DQP} give a Hoare logic for distributed quantum systems.
Like \sysname, it verifies CSP-style distributed quantum programs using a global invariant. But 
\sysname\ is designed specifically for LOCC protocols.
\paragraph{Assertions.}
Their logic builds on~\cite{FengYing2021QHLClassicalVars}, where a cq-assertion is a map from classical states to quantum effects with a countable image.
For $n$ qubits, the explicit matrix representation of each quantum effect has $4^n$ entries, giving an exponential growth in representation size.
\sysname\ builds on QHL$^+$~\cite{Ying2026QHLPlus}, pairing a classical first-order formula with a symbolic quantum predicate formula parameterized by classical variables.
This lets us express and reason about structured predicates compactly without expanding their full matrices.
In remote state preparation (Appendix~\ref{app:case-study:rsp}), one parameterized assertion describes a continuum of target states.
Their logic expresses outcome-dependent predicates through the cq-assertion map.
In \sysname\ a measurement outcome is named by a logical variable, so a proof can follow each outcome separately and add the results at the end.
Measurement outcomes are thus available explicitly for first-order reasoning throughout a proof.

\paragraph{Communication and scheduling.}
Feng et al. require the Boolean guards of each process to be mutually exclusive, so at every classical state a process can take at most one communication, and the order of its messages is determined by the program.
In their teleportation program, Bob must receive the bit for the $X$ correction before the bit for the $Z$ correction, and stage variables enforce this order~\cite[Example~2.3]{FengLiYing2022DQP}.
Under this restriction all computations of a program compute the same cq-state~\cite[Theorem~3.9]{FengLiYing2022DQP}, and the program is sequentialized into a single sequential program~\cite[Theorem~4.2]{FengLiYing2022DQP}.
In \sysname\ several communication branches can be enabled in the same state, and the scheduler may choose any matching pair.
The teleportation program of Section~\ref{subsec:language-example} lets either bit rendezvous first.
Lemma~\ref{lem:compatible} shows that every scheduler still produces the same output for this program.
\sysname\ also verifies programs whose quantum output depends on the scheduler's choice, such as phase choice (Appendix~\ref{app:case-study:phase}).
With overlapping guards the sequentialized program is nondeterministic, and the logic of Feng and Xu~\cite{FengX} applies to such programs.
Neither work provides a sequentialization theorem for this case.
\sysname\ proves the soundness of its distributed rule on the interleaved executions themselves, by showing that independent local steps of different parties commute on the entangled global state and preserve outcome probabilities.

\paragraph{Tool support.}
\sysname\ comes with a Rocq mechanization and with the automated verifier VeriLocQ of Section~\ref{subsec:verilocq}, which derives the Hoare triples of every case study from the program, the specification, the invariant, and the bound function.

\subsection{Quantum Separation Logics}
Quantum separation logics~\cite{ZhouBartheHsuYingYu2021QSL,LeLinSunSanan2022QSL,Qafny2024} support local reasoning through separating conjunctions that require the quantum state to factor into a tensor product.
However, an LOCC specification such as a Bell pair shared by two parties cannot be split by party.
Zhou et al.~\cite{ZhouBartheHsuYingYu2021QSL} note this and add a separate rule with auxiliary variables for such entangled predicates.
RapunSL~\cite{Matsushita2026RapunSL} writes entangled states as linear combinations of separated parts. 
Like the other separation logics, it targets sequential programs without communication between processes.
\sysname\ keeps assertions global, so it never splits an entangled state.

\subsection{Process Algebras and Model Checking}
Quantum process calculi~\cite{LalireJorrand2004QPAlg,GayNagarajan2005CQP,FengDuanJiYing2007qCCS} verify a protocol by bisimulation or simulation against a specification~\cite{FengDuanYing2011BisimulationPOPL,ChangEtAl2026DisQ}.
Some equivalence checkers explore every interleaving of Clifford protocols without loops and have verified teleportation and non-local CNOT automatically~\cite{ArdeshirLarijaniGayNagarajan2018QEC}.
CDQL automatically verifies loop-free concurrent quantum protocols in a dynamic quantum logic~\cite{DoTakagiOgata2025CDQL}.
Model checkers analyze concrete instances of quantum protocols~\cite{GayNagarajanPapanikolaou2005PRISM}.
BellKAT reasons about which entangled pairs a network can produce~\cite{BellKAT2024}, while PBKAT additionally quantifies their generation probabilities~\cite{PBKAT2025}.
\sysname\ proves input-output properties of the global quantum state for all inputs, including quantitative bounds such as output fidelity, and handles unbounded loops through invariants.

\section{\sysname\ Programs: Syntax and Semantics}
\label{sec:language}

We refer to Nielsen and Chuang~\cite{NielsenChuang2010} for background on quantum computation.
\sysname\ programs extend guarded CSP with local quantum operations.
A program consists of parallel processes, each performing classical and quantum computations on its own variables and communicating through synchronous classical messages.

\paragraph{Alphabet.}
The alphabet of \sysname\ extends that of QHL$^+$~\cite{Ying2026QHLPlus} with channel names and consists of the following sets:
\begin{itemize}
    \item \(\mathit{Var}\) is the set of classical variables, and \(\mathcal F\) and \(\mathcal R\) are the sets of function and relation symbols.
    \item \(\mathit{qVar}\) is a countable set of quantum variables, each representing a qubit, and \(\mathit{qArr}\) is the set of array quantum variables.
    \item \(\mathcal U\) is the set of quantum gate symbols.
    \item \(\mathcal M\) is the set of measurement symbols.
    \item \(\mathit{Chan}\) is the set of classical channel names.
\end{itemize}
A fixed classical structure interprets the function and relation symbols over the set \(\mathit{Val}\) of classical values, which includes Boolean, integer, and real values.
A classical state \(\sigma\) assigns a value in \(\mathit{Val}\) of the appropriate classical type to each variable in \(\mathit{Var}\), and \(\llbracket e\rrbracket\sigma\) denotes the value of an expression \(e\) in \(\sigma\).
The set of classical states is denoted \(\mathit{cStates}\).
Let \(\hs_2\) be the two-dimensional Hilbert space of one qubit and let $\hs_{\mathit{all}}\triangleq\bigotimes_{q\in\mathit{qVar}}\hs_2$ be the Hilbert space of all quantum variables, an infinite tensor product in the sense of von Neumann~\cite{vonNeumann1939} when $\mathit{qVar}$ is infinite.
A quantum state is a partial density operator \(\rho\) on \(\hs_{\mathit{all}}\), i.e. a positive operator with \(\tr(\rho)\le 1\).
The set of quantum states is denoted \(\mathit{qStates}\).

A cq-state is a pair $(\sigma,\rho)\in\mathit{cStates}\times\mathit{qStates}$.
Each \(n\)-qubit gate symbol \(U\in\mathcal U\) has classical parameter types \(T_1,\ldots,T_k\) and is interpreted as a family of unitary operators \(U(v_1,\ldots,v_k)\) on \(\hs_2^{\otimes n}\), one for each correctly typed parameter tuple.
For classical expressions \(t=(t_1,\ldots,t_k)\) of these types, the command \(U(t)[\overline q]\) uses the operator \(U_\sigma\triangleq U(\llbracket t_1\rrbracket\sigma,\ldots,\llbracket t_k\rrbracket\sigma)\) evaluated in the current classical state \(\sigma\).
For \(k=0\), we omit the parameter list and write \(U[\overline q]\).
Each \(n\)-qubit measurement symbol \(M\in\mathcal M\) is interpreted as a finite-outcome measurement \(\{M_m\}_{m\in T_M}\) satisfying $\sum_{m\in T_M}M_m^\dagger M_m=I$.
The registers of a command are required to be distinct in every state, and quantum operations are implicitly tensored with the identity on all other registers.

\paragraph{Quantum arrays.}
A register $q$ in a command is either a simple quantum variable $u$ or a subscripted quantum variable $a[e]$ of an array $a$, where $e$ is a classical integer expression.
Each array $a$ has distinct cells $a[k]\in\mathit{qVar}$ indexed by integers $k$.
In a state $\sigma$, the register $a[e]$ denotes the cell $a[\llbracket e\rrbracket\sigma]$.

Figure~\ref{fig:language-syntax-overview} presents the grammar of \sysname.
Figure~\ref{fig:language-semantics-overview} gives the operational rules.

\begin{figure}[!htp]
\centering
\small
\setlength{\tabcolsep}{2.5pt}
\renewcommand{\arraystretch}{1.12}
\begin{tabular}{@{}l@{\hspace{0.45em}}r@{\hspace{0.35em}}c@{\hspace{0.45em}}L{0.60\linewidth}@{}}
\multicolumn{4}{@{}L{0.98\linewidth}@{}}{\textcolor{locckey}{\bfseries Metavariables, Expressions, and Conditions}}\\[-0.1em]
\multicolumn{4}{@{}L{0.98\linewidth}@{}}{(\textit{metavariables})\quad
$v\in\mathit{Val}\enspace
x\in\mathit{Var}\enspace
u\in\mathit{qVar}\enspace
a\in\mathit{qArr}\enspace
c\in\mathit{Chan}\enspace
f\in\mathcal{F}\enspace
R\in\mathcal{R}\enspace
U\in\mathcal{U}\enspace
M\in\mathcal{M}$}\\
(\textit{expression}) & $e,t_i$ & $::=$ &
$v \mid x \mid f(e_1,\ldots,e_k)$\\
(\textit{Boolean condition}) & $b$ & $::=$ &
$\top \mid \bot \mid R(e_1,\ldots,e_k) \mid \neg b \mid b_1\wedge b_2 \mid b_1\vee b_2$\\
(\textit{register}) & $q$ & $::=$ & $u \mid a[e]$\\[0.35em]
\multicolumn{4}{@{}L{0.98\linewidth}@{}}{\textcolor{locckey}{\bfseries Sequential Quantum Programs}}\\[-0.1em]
(\textit{sequential quantum program}) & $L$ & $::=$ &
$\mathbf{skip} \mid x:=e \mid q:=|0\rangle
\mid U(t)[q_1,\ldots,q_n] \mid x:=M[q_1,\ldots,q_n]$\\
& & $\mid$ &
$L_1;L_2
\mid \mathbf{if}\ b\ \mathbf{then}\ L_1\ \mathbf{else}\ L_0\ \mathbf{fi}$\\[0.35em]
\multicolumn{4}{@{}L{0.98\linewidth}@{}}{\textcolor{locckey}{\bfseries Sequential Quantum Processes and Distributed Programs}}\\[-0.1em]
(\textit{communication action}) & $\alpha$ & $::=$ & $c!e \mid c?x$\\
(\textit{generalized guard}) & $g$ & $::=$ & $b;\alpha$\\
(\textit{sequential quantum process}) & $S$ & $::=$ &
$L_0;\mathbf{do}\ \mathop{\Box}_{j=1}^{m}\ g_j\to L_j\ \mathbf{od}\quad(m\ge 0)$\\
(\textit{distributed quantum program}) & $P$ & $::=$ & $S_1\parallel\cdots\parallel S_N\quad(N\ge 1)$.
\end{tabular}
\vspace{-0.4em}
\caption{Syntax of \sysname.}
\Description{A grammar table for expressions, sequential quantum programs, communication actions, sequential quantum processes, and distributed quantum programs.}
\label{fig:language-syntax-overview}
\end{figure}

The symbol $\Box$ denotes guarded choice.
Each iteration selects a branch whose Boolean guard holds and whose communication action has a ready matching partner, performs the rendezvous, executes its branch body, and returns to the loop.
A process exits its loop only when all Boolean guards are false.
If some Boolean guard is true but no branch can rendezvous, the process blocks.
For $m=0$ the loop has no branches, and we identify the process with its initialization $L_0$.
In particular, every sequential quantum program is a well-formed \sysname\ program with one process.

\paragraph{Communication effect.}
Actions match when they refer to the same channel, one is an input and the other an output, and they carry the same type~\cite[Definition~11.1]{Apt09}.
For matching actions, define $\mathit{Eff}(c!e,c?x)\equiv\mathit{Eff}(c?x,c!e)\equiv x:=e$.

\begin{figure}[!htp]
\centering
\footnotesize
\setlength{\abovedisplayskip}{0.25em}
\setlength{\belowdisplayskip}{0.25em}
\setlength{\jot}{0.35em}
\renewcommand{\arraystretch}{1.12}

\vspace{-0.35em}
\begin{subfigure}[t]{0.99\linewidth}
\caption*{\textcolor{locckey}{\textbf{(a) Sequential computation steps.}}}
\vspace{-0.15em}\raggedright\noindent
\begin{tabular}{@{}l@{\hspace{2em}}l@{}}
\(\hypertarget{sem:skip}{(\textsc{Skip})}\;
(\mathbf{skip},\mathbb{E})\longrightarrow_{\ell}
(\downarrow,\mathbb{E})\)
&
\(\hypertarget{sem:unitary}{(\textsc{Unitary})}\;
(U(t)[\overline q],\mathbb{E})\longrightarrow_{\ell}
(\downarrow,\{|(\sigma,U_\sigma\rho U_\sigma^\dagger)
\mid(\sigma,\rho)\in\mathbb{E}|\})\)\\[0.2em]
\multicolumn{2}{@{}l@{}}{\(\hypertarget{sem:assign}{(\textsc{Assign})}\;
(x:=e,\mathbb{E})\longrightarrow_{\ell}
(\downarrow,\{|(\sigma[x\mapsto\llbracket e\rrbracket\sigma],\rho)
\mid(\sigma,\rho)\in\mathbb{E}|\})\)}\\[0.2em]
\multicolumn{2}{@{}l@{}}{\(\hypertarget{sem:init}{(\textsc{Init})}\;
(q:=|0\rangle,\mathbb{E})\longrightarrow_{\ell}
(\downarrow,\{|(\sigma,
|0\rangle_q\langle0|\rho|0\rangle_q\langle0|
+|0\rangle_q\langle1|\rho|1\rangle_q\langle0|)
\mid(\sigma,\rho)\in\mathbb{E}|\})\)}\\[0.2em]
\multicolumn{2}{@{}l@{}}{\(\hypertarget{sem:meas}{(\textsc{Meas})}\;
(x:=M[\overline q],\mathbb{E})\longrightarrow_{\ell}
(\downarrow,\{|(\sigma[x\mapsto m],M_m\rho M_m^\dagger)
\mid(\sigma,\rho)\in\mathbb{E},\ m\in T_M|\})\)}
\end{tabular}
\par\vspace{0.3em}\noindent
\begin{tabular}{@{}l@{\hspace{2em}}l@{}}
\(\hypertarget{sem:seq}{(\textsc{Seq})}\;
\dfrac{(L_1,\mathbb{E})\longrightarrow_{\ell}
\biguplus_{r}(L'_{1,r},\mathbb{E}_r)}
{(L_1;L_2,\mathbb{E})\longrightarrow_{\ell}
\biguplus_{r}(L'_{1,r};L_2,\mathbb{E}_r)}\)
&
\(\hypertarget{sem:cond}{(\textsc{Cond})}\;
(\mathbf{if}\ b\ \mathbf{then}\ L_1\ \mathbf{else}\ L_0\ \mathbf{fi},\mathbb{E})
\longrightarrow_{\ell}
(L_1,\mathbb{E}\!\upharpoonright b)\uplus
(L_0,\mathbb{E}\!\upharpoonright\neg b)\)
\end{tabular}
\par\smallskip
\end{subfigure}

\vspace{-0.35em}
\begin{subfigure}[t]{0.99\linewidth}
\caption*{\textcolor{locckey}{\textbf{(b) Distributed steps.}}}
\vspace{-0.15em}\raggedright\noindent
\makebox[\linewidth][l]{\(
\begin{array}{@{}ll@{}}
\hypertarget{sem:interleave}{(\textsc{Interleave})}&
\dfrac{
(S_i,\{|(\sigma,\rho)|\})\longrightarrow_{\ell}
\biguplus_{r}(S'_r,\mathbb E_r)
}{
\bigl(S_1\parallel\cdots\parallel S_i\parallel\cdots\parallel S_N,
 \ \{|(\sigma,\rho)|\}\bigr)\rightsquigarrow\biguplus_{r}
 \bigl(S_1\parallel\cdots\parallel S'_r\parallel\cdots\parallel S_N,
 \ \mathbb E_r\bigr)
}
\\[0.8em]
\hypertarget{sem:communicate}{(\textsc{Communicate})}&
\bigl(S_1\parallel\cdots\parallel S_N,\ \{|(\sigma,\rho)|\}\bigr)\rightsquigarrow
 \bigl(S'_1\parallel\cdots\parallel S'_N,\ \{|(\tau,\rho)|\}\bigr)
\\[0.8em]
\hypertarget{sem:loop-exit}{(\textsc{Loop-Exit})}&
\bigl(S_1\parallel\cdots\parallel S_i\parallel\cdots\parallel S_N,
 \ \{|(\sigma,\rho)|\}\bigr)\rightsquigarrow
 \bigl(S_1\parallel\cdots\parallel\downarrow\parallel\cdots\parallel S_N,
 \ \{|(\sigma,\rho)|\}\bigr)
\\[0.8em]
\hypertarget{sem:occurrence}{(\textsc{Occurrence})}&
\dfrac{(D,\{|(\sigma,\rho)|\})\rightsquigarrow\biguplus_{r}(D'_r,\mathbb E_r)}
{\mathcal G\uplus(D,\{|(\sigma,\rho)|\})\rightsquigarrow\mathcal G\uplus\biguplus_{r}(D'_r,\mathbb E_r)}
\end{array}
\)}
\par\smallskip
where, in \textsc{Communicate} and \textsc{Loop-Exit}, selected processes have the form
\[
S_i\equiv\mathbf{do}\ \mathop{\Box}_{a=1}^{m_i}
b_{i,a};\alpha_{i,a}\to L_{i,a}\ \mathbf{od}.
\]
In \textsc{Communicate}, $i\ne j$, $1\le a\le m_i$, $1\le b\le m_j$, the actions match, and
\[
\begin{gathered}
\sigma\models b_{i,a}\wedge b_{j,b},\qquad
\tau=\sigma[x\mapsto\llbracket e\rrbracket\sigma]
\ \text{for}\ \mathit{Eff}(\alpha_{i,a},\alpha_{j,b})\equiv x:=e,\\
S'_i=L_{i,a};S_i,\qquad S'_j=L_{j,b};S_j,\qquad
S'_k=S_k\quad(k\notin\{i,j\}).
\end{gathered}
\]
In \textsc{Loop-Exit}, $\sigma\models\bigwedge_{a=1}^{m_i}\neg b_{i,a}$.
In \textsc{Occurrence}, the premise is a step of one of the three preceding rules on a single occurrence, and $\mathcal G$ is any mixed configuration.
\end{subfigure}

\vspace{-0.25em}
\caption{Sequential ensemble computation and distributed component steps.
Here $\mathbb E$ is a finite cq-ensemble, $\downarrow$ denotes termination, and $\mathcal G$ is a mixed configuration, a finite multiset of residual/cq-state pairs defined in Section~\ref{subsec:distributed-actions}.}
\Description{Sequential rules, process interleaving, communication by Eff, loop exit when all Boolean guards are false, and lifting of a single-occurrence step to a mixed configuration.}
\label{fig:language-semantics-overview}
\end{figure}

\subsection{Sequential Quantum Programs and Ensembles}
\label{sec-nondqp}

A sequential quantum program contains the computation that a single party can perform without communicating.
It is the second part of Figure~\ref{fig:language-syntax-overview}, the loop-free fragment of the language of QHL$^+$~\cite{Ying2026QHLPlus}.
Measurements and communication inputs store their results in classical variables $x$.

As in QHL$^+$~\cite{Ying2026QHLPlus}, $\{|\cdot|\}$ denotes a multiset, and $\biguplus_r A_r$ denotes multiset union over a finite family.
For a finite index set $\mathcal J$, the display $\{|a_r|\,r\in\mathcal J|\}$ contains one element $a_r$ for each index $r$, so the multiplicity of $z$ is the number of indices $r\in\mathcal J$ with $a_r=z$.
The semantic object used in this section is a cq-ensemble, namely a finite multiset of cq-states $\mathbb{E}=\{|(\sigma_r,\rho_r)|\,r\in\mathcal J|\}$.
We require $\sum_{r\in\mathcal J}\tr(\rho_r)\le 1$, allowing ensembles to represent subnormalized branches.
A cq-state is identified with the singleton ensemble $\{|(\sigma,\rho)|\}$.
For a Boolean condition $b$, filtering is defined by $\mathbb{E}\!\upharpoonright b\triangleq\{|(\sigma_r,\rho_r)\mid r\in\mathcal J,\ \sigma_r\models b|\}$.

Figure~\ref{fig:language-semantics-overview}(a) maps a configuration $(L,\mathbb E)$, which pairs a sequential quantum program or $\downarrow$ with a cq-ensemble, to a finite multiset of configurations.
A measurement yields one configuration that keeps all its outcomes in the ensemble.
A conditional yields two configurations, one for each value of its Boolean condition.

\subsection{Distributed Actions and Programs}
\label{subsec:distributed-actions}

A \sysname\ program is a parallel composition of the sequential quantum processes in Figure~\ref{fig:language-syntax-overview}.

\paragraph{Classical communication.}

No quantum register is transmitted, and a rendezvous leaves the quantum state unchanged.
If several matching pairs are enabled, the scheduler chooses which pair communicates.

\paragraph{Well-formed programs.}
For a program phrase $P$, we use the following notation.
\begin{itemize}
\item $\mathit{cv}(P)$ for the set of classical variables occurring in $P$.
\item $\mathit{qv}(P)$ for the set of quantum variables occurring in $P$.
\item $\mathit{change}(P)$ for the set of classical variables assigned by ordinary assignment, measurement, or input commands in $P$.
\item $\mathit{read}(P)$ for the set of classical variables read by expressions, Boolean conditions in guards and conditionals, quantum-gate parameters, or register indices in $P$.
For an expression or Boolean condition $t$, $\mathit{read}(t)$ is the set of classical variables in $t$, and $\mathit{cv}(P)=\mathit{read}(P)\cup\mathit{change}(P)$.
\item $\mathit{channel}(P)$ for the set of channels occurring in $P$.
\end{itemize}
In particular, $\mathit{read}(U(t)[\overline q])=\bigcup_{j=1}^{k}\mathit{read}(t_j)\cup\mathit{cv}(\overline q)$, $\mathit{read}(x:=M[\overline q])=\mathit{cv}(\overline q)$, and $\mathit{read}(q:=|0\rangle)=\mathit{cv}(q)$.
Here $\mathit{cv}(\overline q)$ is the set of classical variables in the indices of the registers $\overline q$.
The set $\mathit{qv}(P)$ contains every cell of every array named in $P$.
For a \sysname\ program $P\equiv S_1\parallel\cdots\parallel S_N$ and a channel $c$, write $\mathit{parties}_P(c)\triangleq\{\,i\mid c\in\mathit{channel}(S_i)\,\}$.

\begin{definition}[Well-formed \sysname\ program]\label{def:distributed-program}\label{def:guarded-program}
A \sysname\ program $P\equiv S_1\parallel\cdots\parallel S_N$ is well formed when the following two conditions hold.
\begin{enumerate}
\item \emph{Ownership.}
For any $i\ne j$, we require $\mathit{change}(S_i)\cap\mathit{cv}(S_j)=\emptyset$ and $\mathit{qv}(S_i)\cap\mathit{qv}(S_j)=\emptyset$.
\item \emph{Point-to-point channels.}
Every channel occurs in at most two processes, that is, $|\mathit{parties}_P(c)|\le 2$ for every $c\in\mathit{channel}(P)$.
\end{enumerate}
\end{definition}

Thus, each array used by a well-formed program belongs to one process.
A channel may occur in several guards and may be used repeatedly as a loop iterates.
Initialization and branch bodies are loop-free communication-free sequential quantum programs, and the number of loop iterations may be unbounded.

\begin{lemma}[Disjoint sequential quantum programs]
\label{thm:wf-implies-disjmp}
Let \(P\equiv S_1\parallel\cdots\parallel S_N\) be well formed and let \(L_i\) be a sequential quantum program occurring in \(S_i\), or \(\mathbf{skip}\), for each \(i\).
Then for all \(i\ne j\), \(L_i\) and \(L_j\) change disjoint classical variables, neither changes a variable the other reads, and they act on disjoint quantum registers.
\end{lemma}

The proof is in Appendix~\ref{app:sec5-wf-disjmp}.
From this point on, \sysname\ programs are assumed to be well formed unless stated otherwise.

The global quantum state may be entangled across parties even when their registers are syntactically disjoint.
Pre-shared entanglement, such as a Bell pair with one qubit at each party, is a property of the global quantum state.
Entanglement is generated and distributed by the quantum network~\cite{WehnerElkoussHanson2018QuantumInternet}, and \sysname\ verifies the LOCC protocols that consume it, with the shared pairs specified in the precondition.

\paragraph{Distributed semantics and mixed configurations.}

Figure~\ref{fig:language-semantics-overview}(b) combines local interleaving with atomic rendezvous.
The selected branch bodies execute afterwards by interleaving.

A process residual is a guarded loop, a sequential quantum program followed by its loop, or $\downarrow$.
A distributed residual $D$ is either $\downarrow$ or a finite parallel composition of such residuals.
We use the structural congruences $\downarrow;L\equiv L$, $\downarrow;\mathbf{do}\ldots\mathbf{od}\equiv\mathbf{do}\ldots\mathbf{od}$, $\downarrow\parallel S\equiv S$, and $S\parallel\downarrow\equiv S$.
Rule \textsc{Seq} also applies when a guarded loop takes the place of $L_2$, so a process residual first runs the sequential quantum program in front of its loop.

A \emph{mixed configuration} is a finite multiset of pairs $(D,(\sigma,\rho))$ of a distributed residual and a cq-state with $\tr(\rho)>0$, whose total trace $\sum\tr(\rho)$ is at most $1$.
Each element is an \emph{occurrence}.
Grouping the occurrences with a common residual gives $\mathcal G=\biguplus_{r}(D_r,\mathbb{E}_r)$, with finitely many distinct residuals $D_r$ and a cq-ensemble $\mathbb E_r$ under each.
Listing occurrences one by one gives $\mathcal G=\biguplus_{r\in\mathcal J}(D_r,\{|(\sigma_r,\rho_r)|\})$.
A pair $(D,\mathbb E)$ with a single residual is a mixed configuration in its own right, and occurrences with $\tr(\rho)=0$ are omitted.
A mixed configuration $\mathcal G=\biguplus_r(D_r,\mathbb E_r)$ is terminal when every $D_r$ is $\downarrow$, and then $\biguplus_r\mathbb E_r$ is its terminal ensemble.

A \emph{component step} $(D,\{|(\sigma,\rho)|\})\rightsquigarrow\biguplus_{r}(D'_r,\mathbb E_r)$ moves a single occurrence by \textsc{Interleave}, \textsc{Communicate}, or \textsc{Loop-Exit} in Figure~\ref{fig:language-semantics-overview}(b).
The operational semantics $\rightsquigarrow$ on mixed configurations is generated by the component steps and \textsc{Occurrence}.
Every component step preserves the total trace of a mixed configuration, and the sequential computation steps of Figure~\ref{fig:language-semantics-overview}(a) act on each cq-state of an ensemble independently.

The semantics records two levels of outcomes, as do classical semantics that separate probabilistic choice from nondeterminism~\cite{McIverMorgan2005ProbBook}.
Measurement outcomes produced during a fixed execution are accumulated inside cq-ensembles.
The scheduler chooses which process takes the next local step or which ready rendezvous fires, independently at each occurrence.
For an input cq-state $(\sigma,\rho)$, the denotational semantics of a \sysname\ program $P$ is
\[
\llbracket P\rrbracket(\sigma,\rho)
\triangleq
\{\,\biguplus_{r}\mathbb{E}_r\mid
(P,\{|(\sigma,\rho)|\})\rightsquigarrow^*\biguplus_{r}(\downarrow,\mathbb{E}_r)\,\}.
\]
This set may be empty, for instance when every schedule deadlocks or iterates a loop forever, and it may have several elements when enabled communication choices lead to different terminal ensembles.

\subsection{Running Example: Teleportation Program}
\label{subsec:language-example}

The program $\mathit{TeleProgram}$ in Figure~\ref{fig:language-teleport} implements the circuit in Figure~\ref{fig:teleport-overview} and permits two classical messages to rendezvous in either order.
Alice owns $A_1,A_2$ and Bob owns $B$.
Initially $A_1$ contains $\ket\psi$, and $A_2,B$ share the Bell state $\ket{\Phi^+}_{A_2B}$, where $\ket{\Phi^+}_{qq'}\triangleq\frac1{\sqrt2}(\ket{00}+\ket{11})$.
Alice's initialization performs the Bell measurement and records its outcomes as $m_1,m_2$.
In this program and in the case studies, $M$ denotes the computational-basis measurement, with $M_0=\ket0\!\bra0$ and $M_1=\ket1\!\bra1$.
The Boolean variables $d_{Az},d_{Ax},d_{Bz},d_{Bx}$ record the two sends and receives.
The variables $p_A,p_B$ record completion of each process's two branch bodies.
Such flags control the guarded loop in the style of CSP~\cite{Hoare1978CSP}.
They leave the order of the messages free and make Bob apply the corrections in the order of the circuit once both bits have arrived.

\begin{figure}[!tp]
\centering
\begin{subfigure}[c]{0.245\linewidth}
\centering
\begingroup
\scriptsize
\[
\Qcircuit @C=0.36em @R=0.5em {
\lstick{\overset{\ket{\psi}}{A_1}} & \ctrl{1} & \gate{H} & \meter & \cw & \cw   &        \\
\lstick{A_2}             & \targ    & \qw      & \meter & \cw &        &        \\
\lstick{B}               & \qw      & \qw      & \qw    & \gate{X^{m_2}}\cwx[-1] & \gate{Z^{m_1}}\cwx[-2] & \rstick{\ket{\psi}}\qw
}
\]
\endgroup
\caption{Quantum circuit.}
\label{fig:teleport-overview}
\end{subfigure}\hfill
\begin{subfigure}[c]{0.745\linewidth}
\CSDisplay{\CSTele}
\caption{\sysname\ program.}
\label{fig:language-teleport}
\end{subfigure}
\caption{Quantum circuit and \sysname\ program $\mathit{TeleProgram}$ for teleportation using the shared Bell state $\ket{\Phi^+}_{A_2B}$.}
\Description{Left, the teleportation circuit with a Bell measurement on Alice's two qubits followed by Bob's classically controlled X and Z corrections.
Right, the program TeleProgram with Alice and Bob in parallel, where Alice sends two measurement outcomes and Bob applies both corrections after the second receive.}
\end{figure}

\section{Specifying Correctness of LOCC Protocols}
\label{sec:spec}

Validity is defined by trace inequalities over the computations defined below, in the sense of partial or of total correctness.

\subsection{Assertions and Their Semantics}
\label{subsec:assertions}

We adopt the cq-assertion language of QHL$^+$~\cite{Ying2026QHLPlus}.
A cq-assertion is a pair $(\varphi, A)$ where $\varphi$ is a classical first-order formula and $A$ is a quantum predicate formula (parameterized by classical variables).
The classical formula may mention any classical variable interpreted by the current state, including variables assigned by measurements and communication inputs.
For each classical state $\sigma$, the interpretation $\sigma(A)$ evaluates the classical parameters of $A$ in $\sigma$~\cite[Definition~4.4]{Ying2026QHLPlus}.
When $\sigma(A)$ is well-defined, it is an effect, i.e. an operator with $0\le\sigma(A)\le I$ on the Hilbert space of the quantum registers mentioned by $A$~\cite[Lemma~4.1]{Ying2026QHLPlus}.

Programs manipulate a global quantum state $\rho$ over all quantum registers.
When $\sigma(A)$ acts only on a subsystem $Q$, it is lifted to the global Hilbert space by
$
\llbracket A \rrbracket_\sigma \;\triangleq\; \sigma(A)\ \otimes\ I_{\overline{Q}}.
$
The proof rules of Section~\ref{sec:proof-system} also use quantum predicate formulas built from Kraus operators, as in QHL$^+$~\cite{Ying2026QHLPlus}.
For example, for a unitary gate $U$ the formula $F_U(t)[\overline q](A)$ is interpreted as $U_\sigma^\dagger\llbracket A\rrbracket_\sigma U_\sigma$.
The formulas $F_{\mathit{init}}[q](A)$ and $F_M(y)[\overline q](A)$ are interpreted in the same way by the Kraus operators of initialization and by the measurement operator $M_{\sigma(y)}$.
A finite sum $\sum_iA_i$ of quantum predicate formulas is again a quantum predicate formula when $\sum_i\llbracket A_i\rrbracket_\sigma\le I$ in every state $\sigma$ in which all $A_i$ are well-defined.
It is well-defined in $\sigma$ exactly when every $A_i$ is, and then $\llbracket\sum_iA_i\rrbracket_\sigma\triangleq\sum_i\llbracket A_i\rrbracket_\sigma$.

\paragraph{Ket notation.}
Throughout the paper, a normalized ket $\ket\varphi_Q$ on registers $Q$ also denotes the projector $\ket\varphi\!\bra\varphi_Q$, whether it is used as a state or as a quantum predicate.
A product of kets on disjoint registers denotes the tensor product of these projectors.
We use this convention to keep states and predicates short and readable.
Predicates may be non-local despite syntactically disjoint qubit ownership.
For example, the Bell state $\ket{\Phi^+}_{AB}$, read as a projector, specifies entanglement across parties.

An assertion $\Gamma=(\varphi,A)$ is interpreted quantitatively by its expectation
\[
V_\Gamma(\sigma,\rho)\triangleq
\begin{cases}
\tr(\llbracket A\rrbracket_\sigma\rho),
 &\sigma\models\varphi\text{ and }\sigma(A)\text{ well-defined},\\
0,&\text{otherwise}.
\end{cases}
\]
We call two cq-assertions quantitatively equivalent, written $\Gamma\equiv_V\Delta$, when $V_\Gamma(\sigma,\rho)=V_\Delta(\sigma,\rho)$ for all $\sigma$ and $\rho$.

We write $(\varphi,A)\models(\psi,B)$ iff $\varphi\models\psi$ and $\varphi\models A\le B$, where $\varphi\models A\le B$ means that for every state $\sigma\models\varphi$ the interpretations $\sigma(A)$ and $\sigma(B)$ are either both undefined or both defined with $\llbracket A\rrbracket_\sigma\le\llbracket B\rrbracket_\sigma$~\cite[Definitions~4.5 and~4.8]{Ying2026QHLPlus}.

\subsection{Correctness Formulas}

Partial and total correctness must also account for the probability mass that never terminates, because of a deadlock or of an unbounded sequence of rendezvous.
We consider computations in which every enabled occurrence takes a step at each stage.

\paragraph{Computations.}
As in Section~\ref{subsec:distributed-actions}, write $\mathcal G=\biguplus_{r\in\mathcal J}(D_r,\{|(\sigma_r,\rho_r)|\})$ with one summand per occurrence.
An occurrence $r$ is \emph{enabled} if $(D_r,\{|(\sigma_r,\rho_r)|\})\rightsquigarrow\mathcal H$ for some $\mathcal H$.
Otherwise it is terminated, with $D_r=\downarrow$, or blocked.
The relation $\Longrightarrow$ advances every enabled occurrence by one component step and leaves every other occurrence unchanged, that is,
\[
\mathcal G\Longrightarrow\mathcal G'
\quad\text{iff}\quad
\mathcal G'=\biguplus_{r\in\mathcal J}\mathcal H_r,
\qquad
\begin{cases}
(D_r,\{|(\sigma_r,\rho_r)|\})\rightsquigarrow\mathcal H_r,
 & r\ \text{enabled},\\
\mathcal H_r=(D_r,\{|(\sigma_r,\rho_r)|\}),
 & \text{otherwise}.
\end{cases}
\]
For a sequential quantum program, $\rightsquigarrow$ is replaced by $\longrightarrow_\ell$.
A \emph{computation} of $P$ from $(\sigma,\rho)$ is an infinite sequence $\pi=(\mathcal G_n)_{n\in\mathbb N}$ with $\mathcal G_0=(P,\{|(\sigma,\rho)|\})$ and $\mathcal G_n\Longrightarrow\mathcal G_{n+1}$ for every $n$.
We write $\mathit{Comp}(P,\sigma,\rho)$ for the set of computations.
Since the scheduler of Section~\ref{subsec:distributed-actions} chooses independently at each occurrence, $\mathit{Comp}(P,\sigma,\rho)$ contains the computations of every scheduler, with no fairness assumption.
Distinct occurrences are probabilistic branches, so $\Longrightarrow$ advances all of them together.

\paragraph{Termination.}
For $\mathcal G=\biguplus_{r\in\mathcal J}(D_r,\mathbb E_r)$, the terminated part is
$ \mathit{term}(\mathcal G)\triangleq\biguplus_{r\in\mathcal J,\ D_r=\downarrow}\mathbb E_r . $
A terminated occurrence is never changed again, so along a computation $\mathit{term}(\mathcal G_n)$ is an increasing sequence of multisets.
For a cq-assertion $\Delta$ and a cq-ensemble $\mathbb E$, let
\[
\mathit{Post}_\Delta(\mathbb E)\triangleq\sum_{(\sigma',\rho')\in\mathbb E}V_\Delta(\sigma',\rho'),
\qquad
\mathit{Post}_\Delta(\pi)\triangleq\lim_{n\to\infty}\mathit{Post}_\Delta(\mathit{term}(\mathcal G_n)).
\]
The limit exists because the sequence is nondecreasing and bounded by $\tr(\rho)$.
Every component step preserves the total trace of a mixed configuration (Section~\ref{sec:language}).
Hence $\sum_{r}\tr(\rho_r)=\tr(\rho)$ at every stage, and the probability that $\pi$ does not terminate is
\[
\mathit{NT}(\pi)\triangleq\tr(\rho)-\lim_{n\to\infty}\tr\bigl(\mathit{term}(\mathcal G_n)\bigr),
\]
where $\tr(\mathbb E)$ is the total trace of an ensemble.
This mass belongs to occurrences that are blocked forever or perform infinitely many rendezvous.

\begin{definition}[Partial and total correctness]\label{def:correctness}
Let $P$ be a well-formed \sysname\ program and let $\Gamma=(\varphi,A)$ and $\Delta=(\psi,B)$ be cq-assertions.
\begin{enumerate}
\item The triple $\{\Gamma\}\ P\ \{\Delta\}$ is valid in the sense of total correctness, written $\models_{\mathit{tot}}\{\Gamma\}\ P\ \{\Delta\}$, if for every input cq-state $(\sigma,\rho)$ with $\sigma\models\varphi$ and $\sigma(A)$ well-defined, every computation $\pi\in\mathit{Comp}(P,\sigma,\rho)$ satisfies
\begin{equation}\label{eq:validity-tot}
\tr(\llbracket A\rrbracket_\sigma\,\rho)\ \le\ \mathit{Post}_\Delta(\pi).
\end{equation}
\item The triple is valid in the sense of partial correctness, written $\models_{\mathit{par}}\{\Gamma\}\ P\ \{\Delta\}$, if under the same hypotheses every computation satisfies
\begin{equation}\label{eq:validity-par}
\tr(\llbracket A\rrbracket_\sigma\,\rho)\ \le\ \mathit{Post}_\Delta(\pi)+\mathit{NT}(\pi).
\end{equation}
\end{enumerate}
\end{definition}

These are the quantitative counterparts of the classical notions of partial and total correctness~\cite{Ying2026QHLPlus,FengLiYing2022DQP}.
Total correctness guarantees that every scheduler produces a postcondition mass at least as large as the precondition mass.
Partial correctness credits the mass that never terminates.
Nondeterminism is handled by the universal quantifier over computations, and measurement branching by the sum in $\mathit{Post}_\Delta$.

\paragraph{Terminating computations.}
A computation terminates when some $\mathcal G_n$ is terminal.
Then $\mathit{term}(\mathcal G_n)=\biguplus_r\mathbb E_r$ for $\mathcal G_n=\biguplus_r(\downarrow,\mathbb E_r)$, $\mathit{NT}(\pi)=0$, and $\mathit{Post}_\Delta(\pi)=\mathit{Post}_\Delta(\mathit{term}(\mathcal G_n))$.
Steps on distinct occurrences commute, so the terminal ensembles of terminating computations are exactly the elements of $\llbracket P\rrbracket(\sigma,\rho)$ from Section~\ref{sec:language}.
For such a computation both inequalities reduce to
\begin{equation}\label{eq:validity}
\tr(\llbracket A\rrbracket_\sigma\,\rho)\ \le\
\sum_{\substack{(\sigma',\rho') \in \mathbb E\\ \sigma' \models \psi\\ \sigma'(B)\ \text{well-defined}}}
\tr(\llbracket B\rrbracket_{\sigma'}\,\rho'),
\qquad \mathbb E\in\llbracket P\rrbracket(\sigma,\rho).
\end{equation}
Total correctness implies partial correctness.
When every computation of $P$ terminates, the two notions coincide and are equivalent to Eq.~\eqref{eq:validity} for every $\mathbb E\in\llbracket P\rrbracket(\sigma,\rho)$.

\subsection{Running Example: Teleportation Triple}
\label{subsec:semantic-validity-example}

For an arbitrary normalized state $\ket\psi$, the program $\mathit{TeleProgram}$ of Section~\ref{subsec:language-example} satisfies the intended specification
\[
\models_{\mathit{tot}}\ \{(\mathit{true},\ket{\psi}_{A_1}\ket{\Phi^+}_{A_2B})\}\
\mathit{TeleProgram}\
\{(\mathit{true},\ket{\psi}_B)\}.
\]
The input quantum state is $\rho_{\mathit{init}}\triangleq\ket{\psi}_{A_1}\ket{\Phi^+}_{A_2B}$, the projector denoted by the precondition.
Every computation terminates after two rendezvous and finitely many local steps, so partial and total correctness coincide and Eq.~\eqref{eq:validity} is the condition to check.
Alice's Bell measurement yields two classical outcomes $u,v\in\{0,1\}$.
Either rendezvous may occur first, and both orders produce the same terminal ensemble for this program.
Thus every terminal ensemble has the following form.
\[
\mathbb E
=
\Bigl\{|
\bigl(\sigma_{uv},\ \rho_{uv}\bigr)
\ \Bigm|\ u,v\in\{0,1\}
\Bigr|\},
\qquad
\rho_{uv}\triangleq\tfrac14\,\ket{uv}_{A_1A_2}\ket{\psi}_B,
\]
where $\sigma_{uv}(m_1)=\sigma_{uv}(i)=u$ and $\sigma_{uv}(m_2)=\sigma_{uv}(j)=v$ for Bob's received variables $i,j$.
Consequently, for this input Eq.~\eqref{eq:validity} becomes
\[
\tr\bigl(\llbracket\ket{\psi}_{A_1}\ket{\Phi^+}_{A_2B}\rrbracket\,\rho_{\mathit{init}}\bigr)
=1
\le
\sum_{u,v\in\{0,1\}}
\tr\bigl(\llbracket\ket{\psi}_B\rrbracket\,\rho_{uv}\bigr)
=1.
\]
Terminal ensembles are checked universally, and the four Bell-measurement outcomes remain probabilistic branches inside each of them.
The formal derivation of the displayed Hoare triple is given in Section~\ref{subsec:teleport}.

\section{Proof System for LOCC Protocols}
\label{sec:proof-system}

The proof system verifies the well-formed \sysname\ programs of Section~\ref{sec:language} using global cq-assertions.

We write $\vdash\{(\varphi,A)\}\ P\ \{(\psi,B)\}$ when a triple can be derived using the proof rules, and $\vdash_{\mathit{tot}}$ when it can be derived in the system in which \RuleRef{Distributed-tot} replaces \RuleRef{Distributed} and every other rule is read with $\vdash_{\mathit{tot}}$ in place of $\vdash$.
Throughout this section, $\Gamma$ and $\Delta$ denote cq-assertions.

We use the following notation.
\begin{itemize}
\item $\mathit{free}(\varphi)$ is the set of free classical variables in $\varphi$.
\item $\mathit{cv}(P)$, $\mathit{qv}(P)$, $\mathit{read}(P)$, $\mathit{change}(P)$, and $\mathit{cv}(\overline q)$ are defined in Section~\ref{sec:language}.
\item $\mathit{cv}(A)$ and $\mathit{qv}(A)$ are the classical and quantum variables occurring in a quantum predicate formula $A$.
\item $\Gamma[e/x]=(\varphi[e/x],A[e/x])$ substitutes $e$ for $x$ in both parts of $\Gamma=(\varphi,A)$.
\item $I$ is the identity predicate, interpreted by the identity operator in every state.
\end{itemize}
We use the substitution lemmas of classical first-order logic~\cite[Lemma~2.4]{Apt09} and of quantum predicate formulas~\cite[Lemma~4.2]{Ying2026QHLPlus}.

\begin{figure*}[!tp]
\centering
\scriptsize
\setlength{\arraycolsep}{2pt}
\setlength{\abovedisplayskip}{2pt}
\setlength{\belowdisplayskip}{2pt}
\setlength{\abovedisplayshortskip}{2pt}
\setlength{\belowdisplayshortskip}{2pt}
\setlength{\jot}{0pt}
\renewcommand{\arraystretch}{1}
\begin{minipage}{\textwidth}
\textcolor{locckey}{\bfseries Sequential rules}\par\smallskip
\par\noindent\makebox[\textwidth][l]{\(
\begin{array}{@{}l@{\;} >{\displaystyle}c@{\quad}l@{\;} >{\displaystyle}c@{}}
\RuleTarget{Assign} &
\frac{}
{\vdash\ \{(\varphi[e/x],A[e/x])\}\ x:=e\ \{(\varphi,A)\}}
&
\RuleTarget{Unitary} &
\frac{}
{\vdash\ \{(\varphi,F_U(t)[\overline q](A))\}\ U(t)[\overline q]\ \{(\varphi,A)\}}
\\[0.75em]
\RuleTarget{Meas} &
\frac{
y\notin\mathit{free}(\varphi)\cup\mathit{cv}(A)\cup\{x\}
}{
\begin{array}{c}
\vdash\ \{(\varphi[y/x],F_M(y)[\overline q](A[y/x]))\}\
x:=M[\overline q]\\[-0.1ex]
\{(\varphi\wedge x=y,A)\}
\end{array}
}
&
\RuleTarget{Init} &
\frac{}
{\vdash\ \{(\varphi,F_{\mathit{init}}[q](A))\}\ q:=|0\rangle\ \{(\varphi,A)\}}
\\[0.9em]
\RuleTarget{Skip} &
\frac{}{\vdash\ \{(\varphi,A)\}\ \mathbf{skip}\ \{(\varphi,A)\}}
& & \\[0.9em]
\RuleTarget{Seq} &
\frac{
\vdash\ \{(\varphi,A)\}\ L_1\ \{(\psi,B)\}
\quad
\vdash\ \{(\psi,B)\}\ L_2\ \{(\theta,C)\}
}{
\vdash\ \{(\varphi,A)\}\ L_1;L_2\ \{(\theta,C)\}
}
&
\RuleTarget{If} &
\frac{
\begin{array}{c}
\vdash\ \{(\varphi\wedge b,A)\}\ L_1\ \{(\psi,B)\}\\[-0.1ex]
\vdash\ \{(\varphi\wedge\neg b,A)\}\ L_0\ \{(\psi,B)\}
\end{array}
}{
\vdash\ \{(\varphi,A)\}\ \mathbf{if}\ b\ \mathbf{then}\ L_1\ \mathbf{else}\ L_0\ \mathbf{fi}\ \{(\psi,B)\}
}
\end{array}
\)}\par
\medskip
\textcolor{locckey}{\bfseries Distributed rule}
\[
P\equiv S_1\parallel\cdots\parallel S_N,
\qquad
S_i\equiv L_{i,0};\mathbf{do}\ \mathop{\Box}_{a=1}^{m_i}
b_{i,a};\alpha_{i,a}\to L_{i,a}\ \mathbf{od}.
\]
\[
\begin{array}{@{}l@{\quad}c@{}}
\RuleTarget{Distributed}&
\dfrac{
\begin{gathered}
\vdash\ \{\Gamma\}\ L_{1,0};\cdots;L_{N,0}\ \{(\theta,C)\}\\[0.4em]
\vdash\ \{(\theta\wedge b_{i,a}\wedge b_{j,b},C)\}\
\mathit{Eff}(\alpha_{i,a},\alpha_{j,b});L_{i,a};L_{j,b}\ \{(\theta,C)\}
\end{gathered}
}{
\vdash\ \{\Gamma\}\ P\ \{(\theta\wedge\mathit{TERM},C)\}
}
\\[0.9em]
\RuleTarget{Distributed-tot}&
\dfrac{
\begin{gathered}
\vdash\ \{\Gamma\}\ L_{1,0};\cdots;L_{N,0}\ \{(\theta,C)\}
\qquad\theta\to t\ge0
\qquad\theta\wedge\bigwedge\neg(b_{i,a}\wedge b_{j,b})\to\mathit{TERM}\\[0.4em]
\vdash\ \{(\theta\wedge b_{i,a}\wedge b_{j,b},C)\}\
\mathit{Eff}(\alpha_{i,a},\alpha_{j,b});L_{i,a};L_{j,b}\ \{(\theta,C)\}\\[0.4em]
\vdash\ \{(\theta\wedge b_{i,a}\wedge b_{j,b}\wedge t=\xi,\ I)\}\
\mathit{Eff}(\alpha_{i,a},\alpha_{j,b});L_{i,a};L_{j,b}\ \{(t<\xi,\ I)\}
\end{gathered}
}{
\vdash_{\mathit{tot}}\ \{\Gamma\}\ P\ \{(\theta\wedge\mathit{TERM},C)\}
}
\end{array}
\]
The communication premises range over all pairs of branches $(i,a)$, $(j,b)$ with $i<j$ and matching $\alpha_{i,a},\alpha_{j,b}$, and so does the conjunction $\bigwedge\neg(b_{i,a}\wedge b_{j,b})$.
$\mathit{TERM}\equiv\bigwedge_{i=1}^{N}\bigwedge_{a=1}^{m_i}\neg b_{i,a}$ states that every Boolean guard is false.
In \RuleRef{Distributed-tot}, $t$ is an integer expression, $\xi$ is an integer variable with $\xi\notin\mathit{free}(\theta)\cup\mathit{read}(t)\cup\mathit{cv}(P)$, and the two implications must be valid.
All triple premises concern sequential quantum programs, for which $\vdash$ and $\vdash_{\mathit{tot}}$ coincide.

\medskip
\textcolor{locckey}{\bfseries Other useful rules}\par\smallskip
\par\noindent\makebox[\textwidth][l]{\(
\begin{array}{@{}l@{\;} >{\displaystyle}c@{\qquad}l@{\;} >{\displaystyle}c@{}}
\RuleTarget{Branch-Accum} &
\frac{
\begin{array}{c}
\vdash\ \{(\varphi,A_i)\}\ L\ \{(\psi_i,B)\}\quad
\models\neg(\psi_i\wedge\psi_j)\ \text{for every}\ i\neq j
\\[-0.1ex]
\textstyle\sum_{i\in J}A_i\ \text{a quantum predicate formula}
\end{array}
}{
\vdash\ \{(\varphi,\ \textstyle\sum_{i\in J}A_i)\}\ L\
\{(\textstyle\bigvee_{i\in J}\psi_i,\ B)\}
}
&
\RuleTarget{Assert-Eq} &
\frac{
\begin{array}{c}
\vdash\ \{\Gamma\}\ P\ \{\Delta\}
\\[-0.1ex]
\Gamma\equiv_V\Gamma'
\qquad \Delta\equiv_V\Delta'
\end{array}
}{
\vdash\ \{\Gamma'\}\ P\ \{\Delta'\}
}
\\[1.2em]
\RuleTarget{Conseq} &
\frac{
\begin{array}{c}
(\varphi',A')\models(\varphi,A)\quad
\vdash\ \{(\varphi,A)\}P\{(\psi,B)\}
\\[-0.1ex]
(\psi,B)\models(\psi',B')
\end{array}
}{
\vdash\ \{(\varphi',A')\}P\{(\psi',B')\}
}
&
\RuleTarget{Aux-Subst} &
\frac{
\begin{array}{c}
\vdash\ \{\Gamma\}\ P\ \{\Delta\}
\\[-0.1ex]
y\notin\mathit{read}(P)\cup\mathit{change}(P)
\end{array}
}{
\vdash\ \{\Gamma[v/y]\}\ P\ \{\Delta[v/y]\}
}
\end{array}
\)}\par
\end{minipage}
\caption{Sequential, distributed, and other useful proof rules.}
\Description{Sequential computation, a global distributed invariant and its total-correctness variant with a bound function, consequence, quantitative assertion equivalence, measurement branch accumulation, and logical variable substitution.}
\label{fig:proof-rule-overview}
\label{fig:guarded-rule}
\label{fig:auxiliary-rules}
\end{figure*}

\subsection{Sequential Rules}

The sequential rules in Figure~\ref{fig:proof-rule-overview} are taken from QHL$^+$~\cite{Ying2026QHLPlus}.
\RuleRef{Meas} uses a fresh logical variable $y$ to name a measurement outcome and records $x=y$ in the postcondition.
Logical outcome variables are used in assertions and are kept fresh from the program variables.

\subsection{The Distributed Rule}

\RuleRef{Distributed} in Figure~\ref{fig:proof-rule-overview} proves a \sysname\ program using a global cq-invariant $(\theta,C)$ and generalizes the distributed programs rule of Apt et al.~\cite[Rule~34]{Apt09} to entangled cq-assertions.
Feng et al.~\cite[Table~2]{FengLiYing2022DQP} also adopt this rule, but unlike \sysname, they require the Boolean guards of each process to be mutually exclusive.
The first premise establishes the invariant after the initializations.
Their order in the premise is immaterial, since by Lemmas~\ref{thm:wf-implies-disjmp} and~\ref{lem:app-separated-blocks} they commute.
The second premise preserves the invariant across every matching pair of communication branches whose Boolean guards hold.
In it, the communication effect $\mathit{Eff}(\alpha_{i,a},\alpha_{j,b})$ of Section~\ref{sec:language} is followed by the two branch bodies.
Their order is again immaterial by Lemmas~\ref{thm:wf-implies-disjmp} and~\ref{lem:app-separated-blocks}, so one order per pair suffices and we fix $i<j$.
These premises are proved with the sequential rules and the rules of Section~\ref{subsec:other-rules}.
The invariant holds after initialization and after each complete communication with its two bodies.
The bodies themselves may break it temporarily.
At termination all Boolean guards are false, so the conclusion combines the invariant with $\mathit{TERM}$, and \RuleRef{Conseq} gives the desired postcondition.

\RuleRef{Distributed-tot} adds to the premises of \RuleRef{Distributed} a bound function, namely an integer expression $t$ that is nonnegative under the invariant and that every matching communication with its two bodies decreases on every outcome branch.
The premise $\theta\wedge\bigwedge\neg(b_{i,a}\wedge b_{j,b})\to\mathit{TERM}$ excludes deadlock.
When no matching pair is enabled under the invariant, it forces every guard to be false, so every process exits.
The rule thus bounds the number of rendezvous on every outcome branch that satisfies the invariant after each complete communication.

\subsection{Other Useful Rules}
\label{subsec:other-rules}

\RuleRef{Branch-Accum} combines a finite family of triples for the same sequential quantum program $L$ with a common classical precondition $\varphi$, a common quantum postcondition $B$, and mutually exclusive classical postconditions $\psi_i$.
It adds the quantum preconditions and joins the classical postconditions by disjunction.
Each premise bounds the mass of its precondition by the postcondition mass in the branches satisfying $\psi_i$.
These groups of branches are disjoint, so the inequalities add.
In a distributed proof it turns the separate proofs for the measurement outcomes of a sequential quantum program into one proof, inside the premises of \RuleRef{Distributed}.

\RuleRef{Assert-Eq} replaces a precondition or a postcondition by a quantitatively equivalent cq-assertion.
Unlike entailment in \RuleRef{Conseq}, quantitative equivalence does not require the classical parts to imply each other or the predicates to be well-defined in the same states.
For example, for a classical variable $z\in\{0,1\}$ and a predicate $A(z)$ interpreted as $zI$, we have $(\mathit{true},A(z))\equiv_V(z=1,I)$.
Both assertions have value zero at $z=0$ and value $\tr(\rho)$ at $z=1$.

\RuleRef{Aux-Subst} is the substitution rule of Apt et al.~\cite[Section~3.8]{Apt09} for cq-assertions, which replaces a logical variable $y$ by a value $v$ when $P$ neither reads nor changes $y$.
After \RuleRef{Meas} records $x=y$, this rule gives the concrete outcome triple used in \RuleRef{Branch-Accum}.

\subsection{Soundness}

\begin{theorem}[Soundness]\label{thm:soundness}
For every well-formed \sysname\ program $P$ and cq-assertions $\Gamma,\Delta$, the following hold.
\begin{enumerate}
\item If $\vdash\{\Gamma\}\ P\ \{\Delta\}$ then $\models_{\mathit{par}}\{\Gamma\}\ P\ \{\Delta\}$.
\item If $\vdash_{\mathit{tot}}\{\Gamma\}\ P\ \{\Delta\}$ then $\models_{\mathit{tot}}\{\Gamma\}\ P\ \{\Delta\}$.
\end{enumerate}
\end{theorem}

The proof, in Appendix~\ref{app:sec5-proofs}, is by induction on the derivation.
On each cq-state of an ensemble a sequential quantum program has the semantics of a loop-free program of QHL$^+$, so the sequential rules are sound by the soundness theorem of QHL$^+$~\cite[Theorem~6.1]{Ying2026QHLPlus}.
The rules of Section~\ref{subsec:other-rules} are proved directly.
For \RuleRef{Distributed}, Appendix~\ref{app:sec5-distributed} uses the ownership clause of Definition~\ref{def:distributed-program} to extend each finite computation prefix with local steps and reorder it into initialization followed by matching communications with their two bodies.
The trace bounds of the premises then compose along the resulting tree.
The limiting mass of nonterminated occurrences is credited as nonterminating.
For \RuleRef{Distributed-tot}, the bound function limits the number of complete communications on every branch that keeps the invariant.
Deadlock freedom ensures that such a branch is never blocked, so the mass that satisfies the invariant terminates within a bounded number of rounds.

\subsection{Relative Completeness}
\label{subsec:completeness}

We prove relative completeness for programs whose branches satisfy a compatibility condition and for triples over a fixed finite set of registers.
Under the first condition the terminated outcomes of a program do not depend on the scheduler, so the weakest liberal precondition of the remaining computation is well-defined and serves as the invariant.
Under the second it is a quantum predicate on finitely many registers.

For a branch $(i,a)$ of $P$ with action $\alpha_{i,a}$ and body $L_{i,a}$, write $\mathit{rv}(i,a)\triangleq\mathit{change}(\alpha_{i,a})$ for the set of variables received by $\alpha_{i,a}$.
Let $\mathit{cv}(i,a)\triangleq\mathit{cv}(\alpha_{i,a})\cup\mathit{cv}(L_{i,a})$ and $\mathit{change}(i,a)\triangleq\mathit{change}(\alpha_{i,a})\cup\mathit{change}(L_{i,a})$.

\begin{definition}[Compatible branches]\label{def:compatible}
Let $a\ne a'$ be two branches of a process $S_i$ of $P$.
\begin{enumerate}
\item They are \emph{exclusive} if $\models\neg(b_{i,a}\wedge b_{i,a'})$.
\item They are \emph{independent} if $\mathit{channel}(\alpha_{i,a})\ne\mathit{channel}(\alpha_{i,a'})$, $\mathit{cv}(i,a)\cap\mathit{cv}(i,a')=\emptyset$, $\mathit{qv}(L_{i,a})\cap\mathit{qv}(L_{i,a'})=\emptyset$, $\mathit{change}(i,a)\cap\mathit{read}(b_{i,a'})=\emptyset$, and $\mathit{change}(i,a')\cap\mathit{read}(b_{i,a})=\emptyset$.
\item They are \emph{joined} if $\mathit{channel}(\alpha_{i,a})\ne\mathit{channel}(\alpha_{i,a'})$, $\mathit{rv}(i,a)\cap\mathit{rv}(i,a')=\emptyset$, and there are distinct Boolean variables $f_a,f_{a'}\notin\mathit{rv}(i,a)\cup\mathit{rv}(i,a')$, a Boolean condition $b_{\mathit{join}}$, and a sequential quantum program $L_{\mathit{join}}$ such that
\[
 L_{i,a}\equiv f_a:=\mathit{true};\mathbf{if}\ b_{\mathit{join}}\ \mathbf{then}\ L_{\mathit{join}}\ \mathbf{else}\ \mathbf{skip}\ \mathbf{fi},
 \qquad
 L_{i,a'}\equiv f_{a'}:=\mathit{true};\mathbf{if}\ b_{\mathit{join}}\ \mathbf{then}\ L_{\mathit{join}}\ \mathbf{else}\ \mathbf{skip}\ \mathbf{fi},
\]
$b_{\mathit{join}}$ is a conjunction with $f_a$ and $f_{a'}$ among its conjuncts, $\neg f_a$ is a conjunct of $b_{i,a}$ and $\neg f_{a'}$ a conjunct of $b_{i,a'}$, and the variables in $\{f_a,f_{a'}\}\cup\mathit{rv}(i,a)\cup\mathit{rv}(i,a')$ have no other occurrence in $b_{\mathit{join}}$, $b_{i,a}$, $b_{i,a'}$, or the expressions sent by $\alpha_{i,a}$ and $\alpha_{i,a'}$.
\end{enumerate}
$P$ has \emph{compatible branches} if every two distinct branches of every process of $P$ are exclusive, independent, or joined.
\end{definition}

In a program with compatible branches, two branches of a process can be enabled at the same state only if they are independent or joined.
Independent branches use disjoint variables and leave each other's guards unchanged, so a rendezvous on one leaves a rendezvous on the other enabled and the two commute.
Joined branches share the conditional $\mathbf{if}\ b_{\mathit{join}}\ \mathbf{then}\ L_{\mathit{join}}\ \mathbf{else}\ \mathbf{skip}\ \mathbf{fi}$.
In the body of the rendezvous that fires first, its test fails because only one flag is set.
In the body of the second rendezvous, the test is evaluated in a state that does not depend on the order.
Exclusive branches are the only ones admitted by the distributed logic of Feng et al.~\cite{FengLiYing2022DQP}.

\begin{lemma}[Scheduler independence]\label{lem:compatible}
Let $P$ have compatible branches.
All computations from the same input cq-state $(\sigma,\rho)$ have the same terminated part $\bigcup_n\mathit{term}(\mathcal G_n)$.
The same holds for computations that start with classical state $\tau$, quantum state $\eta$, and every process at the start of its $\mathbf{do}\ldots\mathbf{od}$ loop.
\end{lemma}

The proof is in Appendix~\ref{app:completeness}.
For such a program $\mathit{Post}_\Delta(\pi)$ and $\mathit{NT}(\pi)$ do not depend on $\pi$.

The completeness proof builds its preconditions and invariants as cq-assertions, so it assumes that the cq-assertion language can express them.
We call the cq-assertion language \emph{expressive} if it satisfies the following three conditions:
\begin{enumerate}[label=(\roman*)]
\item\label{exp:wlp} \emph{Weakest liberal preconditions.} For every sequential quantum program $L$ and cq-assertion $\Delta$ there is a quantum predicate formula $W$, well-defined in every state, such that $V_{(\mathit{true},W)}(\sigma,\rho)$ is $\mathit{Post}_\Delta$ of the terminal ensemble of $L$ from $(\sigma,\rho)$, for all $(\sigma,\rho)$.
We write $\mathit{wlp}(L,\Delta)=(\mathit{true},W)$.
\item\label{exp:inv} \emph{Invariants.} For every $P$ with compatible branches and cq-assertion $\Delta$, with $P$ and $\Delta$ over a finite register set, there is a cq-assertion $\mathit{Inv}(P,\Delta)=(\mathit{true},C)$ with $C$ well-defined in every state such that the following holds.
For all $\tau$ and $\eta$, every computation $\pi$ that starts with classical state $\tau$, quantum state $\eta$, and every process at the start of its $\mathbf{do}\ldots\mathbf{od}$ loop satisfies $V_{(\mathit{true},C)}(\tau,\eta)=\mathit{Post}_\Delta(\pi)+\mathit{NT}(\pi)$.
\item\label{exp:closure} \emph{Auxiliary formulas.} For every classical formula $\varphi$ and quantum predicate formula $B$ there is a quantum predicate formula $[\varphi]\cdot B$, well-defined in every state, whose value is $\llbracket B\rrbracket_\sigma$ when $\sigma\models\varphi$ and $\sigma(B)$ is well-defined, and $0$ otherwise.
For every quantum predicate formula $A$ there is a classical formula $\delta_A$ satisfied exactly by the states in which $\sigma(A)$ is well-defined.
\end{enumerate}
Condition~\ref{exp:inv} is where Lemma~\ref{lem:compatible} enters.
By that lemma the right-hand side does not depend on $\pi$, so it is a function of $\tau$ and $\eta$ alone.

\begin{theorem}[Relative completeness]\label{thm:completeness}
Assume that the cq-assertion language is expressive.
For every well-formed \sysname\ program $P$ with compatible branches and cq-assertions $\Gamma,\Delta$, with $P$, $\Gamma$, and $\Delta$ over a fixed finite set of registers,
\[
\models_{\mathit{par}}\{\Gamma\}\ P\ \{\Delta\}\ \Longrightarrow\ \vdash\{\Gamma\}\ P\ \{\Delta\}.
\]
\end{theorem}

The proof is in Appendix~\ref{app:completeness}.
It takes $\mathit{Inv}(P,\Delta)$ as the invariant of \RuleRef{Distributed}.
Lemma~\ref{lem:compatible} makes the initialization and communication premises valid.
They are derivable by the completeness of the sequential rules (Lemma~\ref{lem:app-comp-local}), by induction on $L$ with $\mathit{wlp}$ as precondition, where \RuleRef{Branch-Accum} sums the outcome branches of a measurement.
At states satisfying $\mathit{TERM}$, the invariant and the postcondition have the same quantitative value.

\begin{remark}
Compatible branches are sufficient but not necessary, since the proof uses them only through Lemma~\ref{lem:compatible}.
Every case study whose messages are measurement outcomes has compatible branches.
The condition is therefore well suited to LOCC protocols.
\end{remark}

\section{Case Studies}
\label{sec:case-study}

This section verifies teleportation, entanglement swapping, and entanglement distillation.
Appendix~\ref{app:additional-case-studies} verifies non-local CNOT, remote state preparation, and phase choice.
In each protocol the invariant is a cq-assertion whose classical part is built from a formula $\mathit{Sync}$ that expresses synchronization and whose quantum part is a predicate named after the protocol.

\subsection{Quantum Teleportation}
\label{subsec:teleport}

Teleportation transfers an unknown qubit state from Alice to Bob using a shared Bell pair and two classical messages~\cite{Bennett1993Teleportation}.
We verify the program $\mathit{TeleProgram}$ of Figure~\ref{fig:language-teleport}, in which either message may rendezvous first.
For an arbitrary normalized input $\ket\psi$, the outcomes $m_1,m_2$ leave Bob in $X^{m_2}Z^{m_1}\ket\psi$, and the corrections $X^{m_2}$ and then $Z^{m_1}$ restore $\ket{\psi}_B$.

\begin{theorem}[Correctness of teleportation]\label{thm:teleport}
\[
\vdash_{\mathit{tot}}\ \{(\mathit{true},\ket{\psi}_{A_1}\ket{\Phi^+}_{A_2B})\}\
\mathit{TeleProgram}\
\{(\mathit{true},\ket{\psi}_B)\}.
\]
\end{theorem}

\begin{figure}[!t]
\centering
\includegraphics[page=1,trim=0.165in 4.88in 0.165in 0.165in,clip,width=0.94\linewidth,height=0.70\textheight,keepaspectratio]{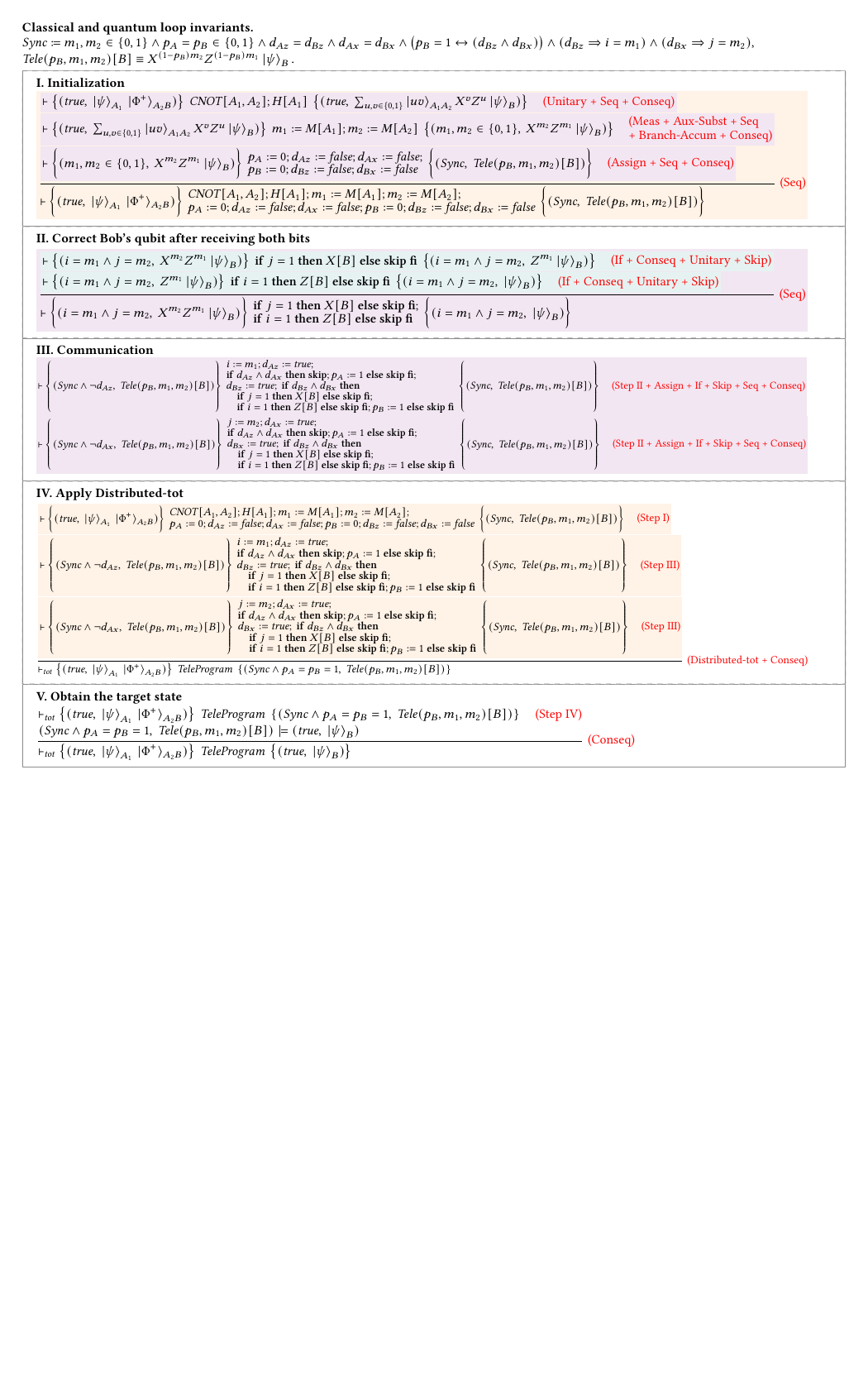}
\caption{Derivation for teleportation.}
\Description{Initialization, communication preservation, and the Distributed-tot rule for the teleportation program.}
\label{fig:teleport-proof}
\end{figure}

Figure~\ref{fig:teleport-proof} gives the derivation with the invariant $(\mathit{Sync},\mathit{Tele}(p_B,m_1,m_2)[B])$.
Its quantum part records the pending corrections when $p_B=0$ and reduces to $\ket\psi_B$ when $p_B=1$.
Appendix~\ref{app:case-study:teleport} proves the initialization, communication, and termination premises.
The bound function is $2-d_{Az}-d_{Ax}$, where $\mathit{true}$ counts as $1$ and $\mathit{false}$ as $0$.

\subsection{Entanglement Swapping}
\label{sec:swap}

Entanglement swapping converts two Bell pairs into one shared between parties that did not initially share a pair~\cite{Zukowski1993EntanglementSwapping}.
Charlie owns $C_A,C_B$, while Alice and Bob own $A$ and $B$.
Charlie measures his two qubits in the Bell basis and sends $m_1$ to Alice and $m_2$ to Bob.
Charlie's two branches allow either communication order.
Each receiver applies its correction immediately after receiving its bit.

\begin{figure}[!htp]
\centering
\begin{subfigure}[c]{0.24\linewidth}
\centering
\begingroup
\scriptsize
\[
\Qcircuit @C=0.36em @R=0.5em {
\lstick{A}   & \qw      & \qw      & \qw    & \gate{Z^{m_1}}\cwx[1] & \rstick{\ket{\Phi^+}}\qw \\
\lstick{C_A} & \ctrl{1} & \gate{H} & \meter & \cw                   &                         \\
\lstick{C_B} & \targ    & \qw      & \meter & \cw                   &                         \\
\lstick{B}   & \qw      & \qw      & \qw    & \gate{X^{m_2}}\cwx[-1] & \rstick{\ket{\Phi^+}}\qw
}
\]
\endgroup
\caption*{\textbf{(a)} Quantum circuit.}
\end{subfigure}\hfill
\begin{subfigure}[c]{0.75\linewidth}
\CSDisplay{\CSSwap}
\caption*{\textbf{(b)} \sysname\ program.}
\end{subfigure}
\caption{Quantum circuit and \sysname\ program $\mathit{SwapProgram}$ for entanglement swapping.}
\Description{The entanglement swapping circuit and three parallel processes.
Charlie sends his two Bell measurement outcomes to Alice and Bob, who apply the corresponding local corrections.}
\label{fig:swap-overview}
\end{figure}

\begin{theorem}[Correctness of entanglement swapping]\label{thm:swap}
\[
\vdash_{\mathit{tot}}\ \{(\mathit{true},\ket{\Phi^+}_{AC_A}\ket{\Phi^+}_{BC_B})\}\
\mathit{SwapProgram}\
\{(\mathit{true},\ket{\Phi^+}_{AB})\}.
\]
\end{theorem}

Figure~\ref{fig:swap-proof} in Appendix~\ref{app:case-study:swap} gives the derivation with the invariant $(\mathit{Sync},\mathit{Swap}(p_A,p_B,m_1,m_2)[AB])$.
Its quantum part records Alice's pending correction while $p_A=0$ and Bob's while $p_B=0$, and reduces to $\ket{\Phi^+}_{AB}$ when $p_A=p_B=1$.
Appendix~\ref{app:case-study:swap} also proves the initialization, communication, and termination premises.

\subsection{Entanglement Distillation}
\label{subsec:distill}

The BBPSSW-style protocol repeats a bilateral test on fresh candidate pairs until the first success~\cite{Bennett1996EntanglementPurification}.
Attempt $k\ge0$ uses the control pair $a_c[k],b_c[k]$ and the target pair $a_t[k],b_t[k]$.
Alice and Bob apply local CNOTs from control to target, measure the targets in the computational basis, and exchange the results.
They accept exactly when the results agree, in which case the control pair $a_c[k],b_c[k]$ is retained.
Otherwise both advance to attempt $k+1$.

The program $\mathit{DistillProgram}$ in Figure~\ref{fig:distill-overview} uses quantum arrays $a_c,a_t,b_c,b_t$ indexed by the classical attempt counters $k_A,k_B$.
Alice owns every $a_c[k],a_t[k]$ and Bob owns every $b_c[k],b_t[k]$.
Each party keeps its current outcome $m$, the received outcome $r$, the flags $\mathit{sent}$ and $\mathit{recv}$ for the current attempt, and $\mathit{done}$.
Once both messages of the attempt have been exchanged, the body compares the outcomes.
Equal outcomes set $\mathit{done}$, and unequal outcomes advance the counter, test the next pair, and clear both flags.
The loop is left when $\mathit{done}$ holds, since both guards then fail.
The two guards of each party are enabled simultaneously, so the send and the receive of an attempt may occur in either order.

Figure~\ref{fig:distill-overview}(b) summarizes the long program of Figure~\ref{fig:distill-overview}(c) as pseudocode.
Matching text colors relate the two, and each local variable in (b) corresponds to its subscripted version in (c).
The send and receive of the pseudocode abbreviate the two synchronous communication guards.
The comparison and retry appear in both bodies of the program because either communication may complete second.

\begin{figure}[!htp]
\centering
\input{distillation_pseudocode_parts.tex}
\renewcommand{\CSDInit}[1]{\textcolor{distInit}{#1}}
\renewcommand{\CSDExchange}[1]{\textcolor{distExchange}{#1}}
\renewcommand{\CSDAccept}[1]{\textcolor{distAccept}{#1}}
\renewcommand{\CSDRetry}[1]{\textcolor{distRetry}{#1}}
\newcommand{\DistillCodeFont}{\fontsize{6}{7.2}\selectfont}%
\newcommand{\DistillSketch}[2]{%
\begin{tabular}[t]{@{}l@{}}
\multicolumn{1}{c}{\textbf{#1}}\\[2pt]
\(\DPSketchInit{}\)\\
\(\DPSketchTest{}{#2}\)\\
\DPSketchText{do}\\
\(\quad\DPSketchExchange{}\)\\
\(\quad\DPSketchCompare{}\)\\
\(\quad\DPSketchIf{}\)\\
\(\qquad\DPSketchAdvance{}{#2}\)\\
\(\qquad\DPSketchMeasure{}{#2}\)\\
\DPSketchText{while not done}
\end{tabular}}
\begin{subfigure}[c]{0.17\linewidth}
\centering
\begingroup
\scriptsize
\scalebox{0.85}{$
\Qcircuit @C=0.68em @R=0.64em {
\lstick{a_c[k]} & \ctrl{1} & \qw    & \qw & \rstick{\mathit{keep}}\qw \\
\lstick{a_t[k]} & \targ    & \meter & \cw & \rstick{m_A}\cw \\
\lstick{b_c[k]} & \ctrl{1} & \qw    & \qw & \rstick{\mathit{keep}}\qw \\
\lstick{b_t[k]} & \targ    & \meter & \cw & \rstick{m_B}\cw
}
$}
\endgroup
\caption*{\textbf{(a)} Circuit.}
\end{subfigure}\hspace{1em}
\begin{subfigure}[c]{0.72\linewidth}
\centering
\begingroup
\DistillCodeFont
\begin{tabular}{@{}l@{\hspace{0.6em}}c@{\hspace{0.6em}}l@{}}
\DistillSketch{Alice}{a} & $\parallel$ & \DistillSketch{Bob}{b}
\end{tabular}
\endgroup
\caption*{\textbf{(b)} Pseudocode.}
\end{subfigure}
\par\smallskip
\begin{subfigure}{\linewidth}
\renewcommand{\CSFont}{\DistillCodeFont}%
\CSDisplay{\CSDistill}
\caption*{\textbf{(c)} \sysname\ program.}
\end{subfigure}
\caption{BBPSSW distillation with circuit, pseudocode, and \sysname\ program $\mathit{DistillProgram}$.}
\Description{A one-attempt bilateral test circuit, pseudocode for Alice and Bob with synchronous communication in either order, and the corresponding two sequential quantum processes.
Alice and Bob exchange the outcomes of each bilateral test, stop at the first agreement, and otherwise advance to the next candidate pair.}
\label{fig:distill-overview}
\end{figure}

Write the Bell states as
\[
\ket{\beta_{xz}}=\frac{\ket{0x}+(-1)^z\ket{1(1\oplus x)}}{\sqrt2},
\qquad x,z\in\{0,1\},
\]
so that $\ket{\beta_{00}}=\ket{\Phi^+}$.
Recall from Section~\ref{subsec:assertions} that a ket in a predicate denotes the projector onto that state, and that a product of kets on disjoint registers denotes the tensor product of these projectors.
For attempt $k$, let $I_k$ be the identity on its four registers and define
\[
\begin{aligned}
\mathit{Pass}_k&=\sum_{x,z,z'}\ket{\beta_{xz}}_{a_c[k]b_c[k]}\,\ket{\beta_{xz'}}_{a_t[k]b_t[k]},
\qquad
\mathit{Rej}_k=I_k-\mathit{Pass}_k,\\
\mathit{Good}_k&=\sum_{z}\ket{\beta_{0z}}_{a_c[k]b_c[k]}\,\ket{\beta_{0z}}_{a_t[k]b_t[k]}.
\end{aligned}
\]
All Bell indices range over $\{0,1\}$, and operators are extended by identities on unmentioned registers.
$\mathit{Pass}_k$ projects onto the inputs of attempt $k$ that are accepted, and $\mathit{Good}_k$ onto those accepted inputs whose retained control pair is $\ket{\beta_{00}}$.
For a proof parameter $n\ge1$, the first-acceptance effects
\[
E_n^{\mathit{pass}}=\sum_{k=0}^{n-1}\Bigl(\bigotimes_{j=0}^{k-1}\mathit{Rej}_j\Bigr)\otimes\mathit{Pass}_k,
\qquad
E_n^{\mathit{good}}=\sum_{k=0}^{n-1}\Bigl(\bigotimes_{j=0}^{k-1}\mathit{Rej}_j\Bigr)\otimes\mathit{Good}_k
\]
describe the inputs whose first acceptance occurs at some attempt below $n$, and those among them whose retained pair is $\ket{\beta_{00}}$.
The empty tensor product is $1$.
The accepting classical condition is
\[
\mathit{Acc}_n\equiv\mathit{done}_A\wedge\mathit{done}_B\wedge k_A=k_B\wedge k_A<n .
\]

\begin{theorem}[Correctness of distillation]\label{thm:distill-func}
For every $n\ge1$,
\[
\begin{aligned}
\vdash_{\mathit{tot}}\ &\{(\mathit{true},E_n^{\mathit{pass}})\}\ \mathit{DistillProgram}\ \{(\mathit{Acc}_n,\ I)\},\\
\vdash_{\mathit{tot}}\ &\{(\mathit{true},E_n^{\mathit{good}})\}\ \mathit{DistillProgram}\ \{(\mathit{Acc}_n,\ \ket{\beta_{00}}_{a_c[k_A]b_c[k_B]})\}.
\end{aligned}
\]
\end{theorem}

The first triple states that the input mass of $E_n^{\mathit{pass}}$ is found, at termination, in branches where both parties accept the same attempt below $n$.
The second triple states that the input mass of $E_n^{\mathit{good}}$ is found in such branches with the retained pair in the Bell state.

Figure~\ref{fig:distill-proof} derives the first triple with \RuleRef{Distributed-tot}.
Its bound function, given in Appendix~\ref{app:case-study:distill:term}, decreases by one at every complete rendezvous.
The derivation of the second triple replaces $\mathit{Distill}$ by its variant $\mathit{Distill}^{\mathit{good}}$, and Appendix~\ref{app:case-study:distill} gives both derivations.

The single classical formula $\mathit{Sync}$ uses the existing counters, Boolean flags, outcomes, and receive variables.
It relates equal-counter states through the matching send and receive flags, and requires a party that has advanced to wait with cleared flags while its peer completes the rejected attempt.
The invariant has the classical part $\mathit{Sync}\wedge k_A<n\wedge(\mathit{sent}_A\leftrightarrow\mathit{recv}_B)\wedge(\mathit{sent}_B\leftrightarrow\mathit{recv}_A)$.
Initialization and each complete rendezvous establish this classical part.
The sequential proof between the two branch bodies instead records its intermediate flag and counter conditions together with $\mathit{Sync}$.

The quantum part of the invariant is the predicate symbol $\mathit{Distill}(k_A,k_B,m_A,m_B)[\overline q]$ defined in Figure~\ref{fig:distill-proof} over the registers $\overline q$ of attempts $0,\ldots,n$.
The definitions of $\mathit{Sync}$ and $\mathit{Distill}$ are fixed throughout the derivation.
Along the derivation only the arguments of $\mathit{Distill}$ and the conditions conjoined with $\mathit{Sync}$ change.
At the start of the loops $\mathit{Distill}$ is the identity when the current outcomes agree and the first-acceptance effect of attempts $k_A+1,\ldots,n-1$ when they disagree.
During a retry, after Alice has tested the next attempt, $\mathit{Distill}$ is the weakest liberal precondition of Bob's pending test.
This symbolic representation lets us reason about all $n$ attempts without expanding an effect matrix over the $4n$ qubits.
At initialization, \RuleRef{Branch-Accum} sums the four outcome branches of the bilateral test and recovers $E_n^{\mathit{pass}}$.

\begin{figure}[!t]
\centering
\includegraphics[page=4,trim=0.165in 2.90in 0.165in 0.27in,clip,width=0.86\linewidth,height=0.92\textheight,keepaspectratio]{locqhl_all_examples_proof_figures.pdf}
\caption{Derivation for distillation.
The program is shown in Figure~\ref{fig:distill-overview}.}
\Description{The derivation for distillation.
The invariant pairs Sync with the quantum predicate Distill.
The derivation proves the initialization and communication premises and applies Distributed-tot.}
\label{fig:distill-proof}
\end{figure}

\paragraph{Fidelity improvement.}
Fix a finite $n\ge1$ and a normalized input $\rho$ whose reduced state on the $2n$ pairs of the first $n$ attempts is $\rho_F^{\otimes 2n}$ for the Werner state $\rho_F=F\ket{\beta_{00}}+\tfrac{1-F}{3}\sum_{(x,z)\ne(0,0)}\ket{\beta_{xz}}$ with $\tfrac12<F<1$, and put
\[
p=F^2+\frac{2F(1-F)}3+\frac{5(1-F)^2}9,
\qquad
g=F^2+\frac{(1-F)^2}9 .
\]
Then $\tr(E_n^{\mathit{pass}}\rho)=1-(1-p)^n$ and $\tr(E_n^{\mathit{good}}\rho)=\tfrac gp(1-(1-p)^n)$.
Appendix~\ref{app:case-study:distill:output} shows that for every scheduler the accepted output state $\rho_{\mathit{out}}$ on the retained pair satisfies
\[
\tr(\rho_{\mathit{out}})\ge1-(1-p)^n,
\qquad
\bra{\beta_{00}}\rho_{\mathit{out}}\ket{\beta_{00}}\ \ge\ \frac gp\bigl(1-(1-p)^n\bigr).
\]
As $n$ grows, the two bounds tend to $1$ and to $\frac gp=F+\frac{(1-F)(2F-1)(4F-1)}{8F^2-4F+5}>F$.
Hence for $n$ large enough the retained pair has fidelity with $\ket{\beta_{00}}$ strictly above $F$.

\section{Mechanization and Automated Verification}
\label{sec:mechanization}
This section presents the Rocq mechanization of \sysname\ and the automated verifier VeriLocQ.

\subsection{Rocq Mechanization}
\label{subsec:rocq}

We mechanize \sysname\ in the Rocq Prover on top of QuantumLib~\cite{QuantumLib}, a library of matrices and quantum states.
The development follows the paper definition by definition, so each part can be checked against the text.
Programs are a deep embedding of the syntax in Figure~\ref{fig:language-syntax-overview}.
Quantum states are density matrices on an arbitrary number of qubits, and the structure maps each quantum variable to a qubit position.
The operational semantics and the proof rules are inductive relations whose constructors are named after the rules of the paper.
A cq-assertion pairs a classical formula with a quantum predicate whose operators are semantic and whose classical parameters, registers, and Kraus transformers are syntax.
This is the level of syntax that the side conditions of the rules inspect.
Soundness (Theorem~\ref{thm:soundness}), scheduler independence (Lemma~\ref{lem:compatible}), and relative completeness (Theorem~\ref{thm:completeness}) are proved without admitted lemmas.
The development introduces no axioms of its own: these theorems and the theorems of the case studies depend only on functional extensionality, excluded middle, and the two classical axioms of the real numbers of Rocq's standard library.
Each case study derives its triple in the mechanized proof system and obtains its validity from the mechanized soundness theorem.
For distillation, the two triples of Section~\ref{subsec:distill} are mechanized for every proof parameter $n\ge1$ over a structure with $4(n+1)$ qubits, which holds the registers of attempts $0,\ldots,n$.
The mechanization does not relate this family of finite structures to a semantics with an unbounded supply of fresh pairs.
The bounds for Werner inputs in the paragraph on fidelity improvement follow from the two triples by the calculation of Appendix~\ref{app:case-study:distill:output}, which is not mechanized.

The mechanized statements carry a few hypotheses that the paper leaves implicit.
Soundness assumes that the structure interprets $=$, $<$ and $>$ in the standard way and places the quantum variables of distinct processes at distinct qubit positions.
Lemma~\ref{lem:compatible} assumes in addition that two branch bodies of one process with disjoint quantum variables are placed at distinct positions.
Theorem~\ref{thm:completeness} assumes in addition that every measurement symbol has a single set of outcomes and that the quantum parts of $\Gamma$ and $\Delta$ denote effects, and it uses the invariant clause of expressiveness only for the given $P$ and $\Delta$.
The mechanized proofs of the distributed rules (Lemmas~\ref{lem:distributed-sound} and~\ref{lem:distributed-tot-sound}) do not reorder computations as Appendix~\ref{app:sec5-distributed} does.
They assign a potential to the occurrences of a configuration instead, so Lemmas~\ref{lem:app-distributed-source-commute}--\ref{lem:app-distributed-prefix} have no mechanized counterpart.
Table~\ref{tab:rocq-size} lists the size of each part.

\begin{table}[!h]
\caption{Size of the Rocq mechanization in lines, excluding QuantumLib and 1050 lines of definitions common to the case studies and of derived rules.}
\label{tab:rocq-size}
\footnotesize
\begin{tabular}{@{}lr@{\qquad}lr@{}}
\toprule
Logic & Lines & Case study & Lines \\
\midrule
Syntax & 711 & Teleportation & 1640 \\
Semantics & 3152 & Entanglement swapping & 1526 \\
Assertions & 399 & Distillation & 3721 \\
Proof rules & 291 & Non-local CNOT & 1378 \\
Soundness & 2445 & Remote state preparation & 874 \\
Completeness & 4818 & Phase choice & 551 \\
\midrule
Total & 11816 & Total & 9690 \\
\bottomrule
\end{tabular}
\end{table}

\subsection{Automated Verification}
\label{subsec:verilocq}

We implement VeriLocQ, an automated verifier that derives \sysname\ Hoare triples for LOCC protocols.
The user writes a program, its precondition and postcondition, an invariant, and a bound function.
VeriLocQ then automatically generates every premise of the distributed rule in Section~\ref{sec:proof-system} and checks each premise using exact arithmetic.
Z3~\cite{deMoura2008Z3} checks the classical premises and the classical conditions inside the quantum premises, such as which classical states satisfy a precondition.
For a sequential quantum program $L$ with postcondition $\Delta$, VeriLocQ computes $\mathit{wlp}(L,\Delta)$ and checks that the precondition entails it in the L\"owner order at every classical state, with exact symbolic arithmetic in SymPy~\cite{Meurer2017SymPy}.
The real variable $\alpha$ of remote state preparation and the input states of teleportation and non-local CNOT stay symbolic, so one check covers every angle and every pure input state.
For distillation, VeriLocQ represents $E_n^{\mathit{pass}}$, $E_n^{\mathit{good}}$ and the invariant as indexed sums and products over the first $n$ attempts and proves their recurrences and bounds by induction, establishing both triples of Section~\ref{subsec:distill}.
VeriLocQ also automatically exports each derivation, including the two distillation triples for every $n$, as a Rocq proof that the mechanized soundness theorem turns into a proof of validity.

VeriLocQ consists of 8.5k lines of Python.
We run it with Python 3.14.7, Z3 5.3.3 and SymPy 1.14.0 on an Apple M4 Pro with 24\,GB of memory and report medians of three runs.
Table~\ref{tab:verilocq-results} covers the case studies of Section~\ref{sec:case-study} and Appendix~\ref{app:additional-case-studies}, where the annotation consists of the invariant and the bound function.
The times measure the verification by VeriLocQ and exclude exporting the Rocq proofs and compiling them.
\begin{table}[t]
\caption{Verification results of VeriLocQ.}
\label{tab:verilocq-results}
\footnotesize
\begin{tabular}{lrrrrrrr}
\toprule
& \multicolumn{2}{c}{Lines} & & Z3 & \multicolumn{3}{c}{Time (s)} \\
\cmidrule(lr){2-3}\cmidrule(l){6-8}
Protocol & Program & Annot. & Premises & queries & Z3 & SymPy & Total \\
\midrule
Teleportation & 48 & 7 & 9 & 116 & 0.04 & 0.41 & 0.70 \\
Entanglement swapping & 39 & 6 & 9 & 308 & 0.12 & 0.12 & 0.60 \\
Distillation ($E_n^{\mathit{pass}}$) & 81 & 7 & 3 & 2440 & 0.16 & 0.07 & 14.04 \\
Distillation ($E_n^{\mathit{good}}$) & 81 & 7 & 3 & 3125 & 0.19 & 0.11 & 19.62 \\
Non-local CNOT & 35 & 5 & 9 & 297 & 0.12 & 0.35 & 0.79 \\
Remote state preparation & 26 & 2 & 7 & 42 & 0.01 & 0.05 & 0.10 \\
Phase choice & 27 & 2 & 9 & 47 & 0.01 & 0.08 & 0.13 \\
\bottomrule
\end{tabular}
\end{table}
VeriLocQ verifies all six protocols from annotations of at most seven lines.
The five protocols over fixed registers are verified within one second each.
Each distillation triple is verified within 20 seconds by a symbolic proof covering all $n\ge1$.
Z3 and SymPy each take under half a second in every protocol.
For distillation, the remaining time is spent checking the generated derivation over the indexed predicates.
VeriLocQ also rejects nine incorrect variants of the case studies, each missing one classically controlled correction or one local CNOT, within 2.6 seconds.

\section{Conclusion}
\label{sec:conclu}

\sysname\ provides a principled framework for compositional verification of LOCC protocols under nondeterministic communication choices.
The logic is sound for partial and total correctness and relatively complete for programs with compatible branches.
Both theorems are mechanized in Rocq.
Our case studies establish quantitative guarantees for every scheduler, including output-fidelity bounds for unbounded entanglement distillation.
Our automated verifier VeriLocQ derives the triples of all case studies from their annotated programs.

LOCC plays a central role in distributed quantum computing, quantum networking, and quantum cryptography, making its verification essential to the reliability and security of these systems.
Future work will apply \sysname\ to larger network protocols that combine entanglement distribution, distillation, and teleportation.
We also aim to extend its specifications and proof rules to connect the correctness of LOCC components with end-to-end security guarantees for quantum cryptographic protocols.

\section{AI Use}
We used Claude Code to assist with the Rocq mechanization of the semantics, proof rules, metatheory, and case studies, and with the implementation of VeriLocQ.
We used ChatGPT to improve the grammar and sentence structure of the manuscript.
The authors reviewed and validated the AI-assisted formalization and take responsibility for the mechanization and manuscript.

\section{Data-Availability Statement}
We have developed a Rocq artifact and implemented the automated verifier VeriLocQ.
We plan to submit both for Artifact Evaluation.

\bibliographystyle{ACM-Reference-Format}
\bibliography{reference}

\newpage
\appendix
\section{Soundness and Completeness Proofs}
\label{app:sec5-proofs}

We show that the rules of Figure~\ref{fig:proof-rule-overview} are valid under the operational semantics of Section~\ref{sec:language}, and then prove Theorems~\ref{thm:soundness} and~\ref{thm:completeness}.
Every ensemble union and sum in this appendix counts cq-states with multiplicity, and ensembles are taken up to zero-mass elements, which contribute nothing to $\mathit{Post}$ or to the trace.
Throughout this appendix, $\models$ denotes $\models_{\mathit{par}}$.

\subsection{Preliminaries}
\label{app:sec5-aux}

The rules of Figure~\ref{fig:language-semantics-overview}(a) are functions on ensembles, so a sequential quantum program $L$ has exactly one computation and one terminal ensemble from each input $(\sigma,\rho)$, which we write $\llbracket L\rrbracket(\sigma,\rho)$.
Unlike $\llbracket P\rrbracket(\sigma,\rho)$ for a program, it is a single ensemble.
This computation terminates, so for sequential quantum programs
\begin{equation}\label{eq:app-local-validity}
 \models\{\Gamma\}\ L\ \{\Delta\}
 \quad\text{iff}\quad
 V_\Gamma(\sigma,\rho)\le\mathit{Post}_\Delta\bigl(\llbracket L\rrbracket(\sigma,\rho)\bigr)
 \text{ for all }(\sigma,\rho).
\end{equation}
Local steps act on each cq-state of an ensemble independently, so for sequential quantum programs $L_1,L_2$,
\begin{equation}\label{eq:app-local-seq}
 \llbracket L_1;L_2\rrbracket(\sigma,\rho)=\biguplus_{(\sigma',\rho')\in\llbracket L_1\rrbracket(\sigma,\rho)}\llbracket L_2\rrbracket(\sigma',\rho').
\end{equation}

We use the substitution lemmas of classical first-order logic~\cite[Lemma~2.4]{Apt09} and of quantum predicate formulas~\cite[Lemma~4.2]{Ying2026QHLPlus}, which state that for a state $\sigma$, an expression $e$, and a classical variable $u$, with $\sigma_1\triangleq\sigma[u\mapsto\llbracket e\rrbracket\sigma]$,
\begin{equation}\label{eq:app-subst}
 \sigma\models\varphi[e/u]\ \text{iff}\ \sigma_1\models\varphi,
 \qquad
 \sigma(A[e/u])\ \text{is well-defined iff}\ \sigma_1(A)\ \text{is, and then}\ \sigma(A[e/u])=\sigma_1(A).
\end{equation}

\subsection{Disjoint Sequential Quantum Programs}
\label{app:sec5-wf-disjmp}

\begin{proof}[Proof of Lemma~\ref{thm:wf-implies-disjmp}]
Let \(i\ne j\).
The case \(L_i=\mathbf{skip}\) or \(L_j=\mathbf{skip}\) is trivial.
The variable sets are monotone over subprograms, so \(\mathit{change}(L_i)\subseteq\mathit{change}(S_i)\), \(\mathit{change}(L_i)\cup\mathit{read}(L_i)\subseteq\mathit{cv}(S_i)\), and \(\mathit{qv}(L_i)\subseteq\mathit{qv}(S_i)\), and likewise for \(j\).
The three conditions of the lemma then follow from the ownership clause of Definition~\ref{def:distributed-program}, which gives \(\mathit{change}(S_i)\cap\mathit{cv}(S_j)=\mathit{change}(S_j)\cap\mathit{cv}(S_i)=\mathit{qv}(S_i)\cap\mathit{qv}(S_j)=\emptyset\).
\end{proof}

\subsection{Validity of the Sequential Rules}
\label{app:sec5-local}

\begin{lemma}[Validity of the sequential rules]\label{lem:app-local-rules-sound}
The axioms \RuleRef{Skip}, \RuleRef{Assign}, \RuleRef{Init}, \RuleRef{Unitary}, and \RuleRef{Meas} are valid, and \RuleRef{Seq} and \RuleRef{If} preserve validity.
\end{lemma}
\begin{proof}
On a single cq-state, the rules of Figure~\ref{fig:language-semantics-overview}(a) are the transition rules of QHL$^+$~\cite[Table~2]{Ying2026QHLPlus} for loop-free programs.
Their distinctness premise holds because Section~\ref{sec:language} requires the registers of a command to be distinct in every state.
Hence $\llbracket L\rrbracket(\sigma,\rho)$ is the output of $L$ in the sense of~\cite[Definition~3.4]{Ying2026QHLPlus}.
Lifting each predicate to the global quantum state preserves every trace, so~\eqref{eq:app-local-validity} is partial correctness in the sense of~\cite[Definition~5.1]{Ying2026QHLPlus}.
The rules of the lemma are the loop-free axioms and rules of~\cite[Table~3]{Ying2026QHLPlus}, so the lemma follows from the soundness theorem of QHL$^+$~\cite[Theorem~6.1]{Ying2026QHLPlus}.
\end{proof}

\subsection{Validity of the Other Useful Rules}
\label{app:sec5-branch-accum}

\begin{lemma}[Validity of \textsc{Branch-Accum}]
\label{lem:branch-accum-sound}
Let $L$ be a sequential quantum program, let $J$ be finite, and suppose
\[
 \models\{(\varphi,A_i)\}\ L\ \{(\psi_i,B)\}
 \qquad(i\in J).
\]
If $\models\neg(\psi_i\wedge\psi_j)$ for every $i\ne j$ and $\sum_{i\in J}A_i$ is a quantum predicate formula, then
\[
 \models\{(\varphi,\textstyle\sum_{i\in J}A_i)\}\ L\
 \{(\textstyle\bigvee_{i\in J}\psi_i,B)\}.
\]
\end{lemma}
\begin{proof}
By~\eqref{eq:app-local-validity}, it suffices to consider an input $(\sigma,\rho)$ with $\sigma\models\varphi$ and $\sigma(\sum_iA_i)$ well-defined, and we let $\mathbb E=\llbracket L\rrbracket(\sigma,\rho)$.
Then every $\sigma(A_i)$ is well-defined, so the premises and the linearity of the trace give
\[
 \tr\!\left(\llbracket\textstyle\sum_i A_i\rrbracket_\sigma\rho\right)
 \le\sum_i\mathit{Post}_{(\psi_i,B)}(\mathbb E).
\]
Each cq-state of $\mathbb E$ satisfies at most one $\psi_i$, and every summand tests the same $B$, so
\[
 \sum_i\mathit{Post}_{(\psi_i,B)}(\mathbb E)
 =\mathit{Post}_{(\bigvee_i\psi_i,B)}(\mathbb E).
\]
For $J=\emptyset$ both sides are $0$.
\end{proof}

\begin{lemma}[Validity of \textsc{Conseq}]\label{lem:app-conseq-sound}
If $\Gamma'\models\Gamma$, $\models\{\Gamma\}\ P\ \{\Delta\}$, and $\Delta\models\Delta'$, then $\models\{\Gamma'\}\ P\ \{\Delta'\}$.
\end{lemma}
\begin{proof}
Let $\Gamma'=(\varphi',A')$ and $\Gamma=(\varphi,A)$.
By the definition of entailment in Section~\ref{subsec:assertions}, $V_{\Gamma'}\le V_\Gamma$ and $V_\Delta\le V_{\Delta'}$ pointwise.
Indeed, at a state satisfying the classical part of the entailing assertion, either both quantum parts are well-defined and the L\"owner order bounds the trace, or the entailing assertion has value $0$.
Summing $V_\Delta\le V_{\Delta'}$ over the terminated part of each $\mathcal G_n$ and taking limits gives $\mathit{Post}_\Delta(\pi)\le\mathit{Post}_{\Delta'}(\pi)$.
For any input $(\sigma,\rho)$ with $\sigma\models\varphi'$ and $\sigma(A')$ well-defined, the entailment gives $\sigma\models\varphi$ and $\sigma(A)$ well-defined, so every $\pi\in\mathit{Comp}(P,\sigma,\rho)$ satisfies
\[
 V_{\Gamma'}(\sigma,\rho)
 \ \le\ V_\Gamma(\sigma,\rho)
 \ \le\ \mathit{Post}_\Delta(\pi)+\mathit{NT}(\pi)
 \ \le\ \mathit{Post}_{\Delta'}(\pi)+\mathit{NT}(\pi).
\]
\end{proof}

\begin{lemma}[Validity of \textsc{Assert-Eq}]\label{lem:app-assert-eq-sound}
If $\models\{\Gamma\}\ P\ \{\Delta\}$, $\Gamma\equiv_V\Gamma'$, and $\Delta\equiv_V\Delta'$, then $\models\{\Gamma'\}\ P\ \{\Delta'\}$.
\end{lemma}
\begin{proof}
Let $\Gamma'=(\varphi',A')$, consider an input $(\sigma,\rho)$ with $\sigma\models\varphi'$ and $\sigma(A')$ well-defined, and let $\pi\in\mathit{Comp}(P,\sigma,\rho)$.
If $V_{\Gamma'}(\sigma,\rho)=0$, the bound holds since its right-hand side is nonnegative.
Otherwise $V_\Gamma(\sigma,\rho)=V_{\Gamma'}(\sigma,\rho)>0$, so $\sigma$ satisfies the classical part of $\Gamma$ with its quantum part well-defined, and the premise gives
\[
 V_{\Gamma'}(\sigma,\rho)=V_\Gamma(\sigma,\rho)
 \le\mathit{Post}_\Delta(\pi)+\mathit{NT}(\pi)
 =\mathit{Post}_{\Delta'}(\pi)+\mathit{NT}(\pi),
\]
where the last equality holds because $\Delta\equiv_V\Delta'$ gives $\mathit{Post}_\Delta(\pi)=\mathit{Post}_{\Delta'}(\pi)$.
\end{proof}

\begin{lemma}[Validity of \textsc{Aux-Subst}]\label{lem:app-aux-subst-sound}
If $y\notin\mathit{read}(P)\cup\mathit{change}(P)$ and $\models\{\Gamma\}\ P\ \{\Delta\}$, then for every correctly typed value $v$, $\models\{\Gamma[v/y]\}\ P\ \{\Delta[v/y]\}$.
\end{lemma}
\begin{proof}
For a state $\tau$ write $\tau_v=\tau[y\mapsto v]$, and for a configuration or computation let the subscript $v$ denote the result of replacing every state $\tau$ in it by $\tau_v$.
Since $P$ neither reads nor changes $y$, an induction on steps shows that $\pi\in\mathit{Comp}(P,\sigma,\rho)$ implies $\pi_v\in\mathit{Comp}(P,\sigma_v,\rho)$, with the same residuals, selected actions, outcomes, and quantum operators at every stage.
In particular $\mathit{NT}(\pi_v)=\mathit{NT}(\pi)$.
By~\eqref{eq:app-subst},
\begin{equation}\label{eq:app-aux-subst}
 V_{\Gamma[v/y]}(\sigma,\rho)=V_\Gamma(\sigma_v,\rho),\qquad
 \mathit{Post}_{\Delta[v/y]}(\pi)=\mathit{Post}_\Delta(\pi_v).
\end{equation}
Let $\Gamma=(\varphi,A)$ and consider an input $(\sigma,\rho)$ with $\sigma\models\varphi[v/y]$ and $\sigma(A[v/y])$ well-defined.
By~\eqref{eq:app-subst}, $\sigma_v\models\varphi$ and $\sigma_v(A)$ is well-defined, so every $\pi\in\mathit{Comp}(P,\sigma,\rho)$ satisfies
\[
 V_{\Gamma[v/y]}(\sigma,\rho)
 =V_\Gamma(\sigma_v,\rho)
 \le\mathit{Post}_\Delta(\pi_v)+\mathit{NT}(\pi_v)
 =\mathit{Post}_{\Delta[v/y]}(\pi)+\mathit{NT}(\pi)
\]
by~\eqref{eq:app-aux-subst}, the premise applied to $\pi_v$, and~\eqref{eq:app-aux-subst} again.
\end{proof}

\ifdefined\RuleRef
\else
  \def\DistributedSoundnessStandalone{}
  \documentclass[acmsmall,screen,nonacm]{acmart}
  \settopmatter{printacmref=false}
  
  \renewcommand{\RuleRef}[1]{\textsc{#1}}
  \begin{document}
  \pagestyle{plain}
\fi

\ifdefined\DistributedSoundnessStandalone
\section*{Validity of \textsc{Distributed}}
\else
\subsection{Validity of \textsc{Distributed}}
\fi
\label{app:sec5-distributed}

Let $P=S_1\parallel\cdots\parallel S_N$ be a \sysname\ program, with
\[
 S_i=L_{i,0};\mathbf{do}\ \mathop{\Box}_{a=1}^{m_i}
 b_{i,a};\alpha_{i,a}\to L_{i,a}\ \mathbf{od}.
\]
Assume the Ownership clause of Definition~\ref{def:distributed-program}, namely
\begin{equation}\label{eq:app-dist-ownership}
 \mathit{change}(S_i)\cap\mathit{cv}(S_j)=\emptyset,
 \qquad \mathit{qv}(S_i)\cap\mathit{qv}(S_j)=\emptyset
 \quad(i\ne j).
\end{equation}
A matching pair $d=(i,a,j,b)$ with $i<j$ consists of branch $a$ of process $i$ and branch $b$ of process $j$ whose actions match.
For each matching pair $d$ put
\[
\begin{aligned}
 L_{\mathit{init}}&\triangleq L_{1,0};\cdots;L_{N,0},\\
 g_d&\triangleq b_{i,a}\wedge b_{j,b},\\
 B_d&\triangleq\mathit{Eff}(\alpha_{i,a},\alpha_{j,b});L_{i,a};L_{j,b},
\end{aligned}
\]
and $\mathit{TERM}\equiv\bigwedge_i\bigwedge_a\neg b_{i,a}$.

\paragraph{Actions and their variables.}
A component step of an occurrence is labeled by its \emph{action}, which is a local step of process $k$, a loop exit of process $k$, or a rendezvous $d=(i,a,j,b)$.
A local step of process $k$ executes the first command of the sequential quantum program pending in process $k$.
The process set $\mathit{proc}(e)$ of an action $e$ is $\{k\}$, $\{k\}$, or $\{i,j\}$, respectively.
The variable sets $\mathit{change}$, $\mathit{read}$, and $\mathit{qv}$ of Section~\ref{sec:language} extend to actions.
For a local step they are those of the executed command.
For a loop exit of $k$ they are $\emptyset$, the variables of the guards of $k$, and $\emptyset$.
For a rendezvous of $c!t$ with $c?x$ they are $\{x\}$, $\mathit{read}(t)$ together with the variables of both Boolean guards, and $\emptyset$.
By~\eqref{eq:app-dist-ownership}, for any two actions $e,f$ with $\mathit{proc}(e)\cap\mathit{proc}(f)=\emptyset$,
\begin{equation}\label{eq:app-distributed-source-separation}
\begin{gathered}
 \mathit{change}(e)\cap(\mathit{change}(f)\cup\mathit{read}(f))=\emptyset,\\
 \mathit{change}(f)\cap(\mathit{change}(e)\cup\mathit{read}(e))=\emptyset,
 \qquad \mathit{qv}(e)\cap\mathit{qv}(f)=\emptyset,
\end{gathered}
\end{equation}
since
\[
 \mathit{change}(e)\subseteq\bigcup_{k\in\mathit{proc}(e)}\mathit{change}(S_k),\qquad
 \mathit{read}(e)\subseteq\bigcup_{k\in\mathit{proc}(e)}\mathit{cv}(S_k),\qquad
 \mathit{qv}(e)\subseteq\bigcup_{k\in\mathit{proc}(e)}\mathit{qv}(S_k).
\]

For an action $e$ enabled at an occurrence $(D,(\sigma,\rho))$ and an outcome $u$ of $e$ (a measurement outcome, a branch of a conditional, or the single outcome of any other action), the $u$-child of the occurrence is
\begin{equation}\label{eq:app-dist-child}
 \bigl(D_e^u,\ (f_e^u(\sigma),\ \Phi_e^u(\sigma)(\rho))\bigr),
\end{equation}
where $D_e^u$ is the residual after $e$, $f_e^u$ is the classical state update, and $\Phi_e^u(\sigma)$ is the completely positive map of outcome $u$ in classical state $\sigma$.
For a conditional with test $b$ the two outcomes are $\mathit{then}$ and $\mathit{else}$, with $D_e^{\mathit{then}}$ and $D_e^{\mathit{else}}$ the two branch continuations and $\Phi_e^{\mathit{then}}(\sigma)=[\sigma\models b]\cdot\mathit{id}$, $\Phi_e^{\mathit{else}}(\sigma)=[\sigma\not\models b]\cdot\mathit{id}$.
For every other action the residual does not depend on $u$.
Children of zero mass are omitted, and ``every child'' below always means every positive-mass child.

\begin{lemma}[Commutation of independent actions]
\label{lem:app-distributed-source-commute}
Let $e$ and $f$ be actions with $\mathit{proc}(e)\cap\mathit{proc}(f)=\emptyset$, both enabled at an occurrence $(D,(\sigma,\rho))$.
Then the following hold.
\begin{enumerate}
\item $f$ is enabled at every (positive-mass) child of $(D,(\sigma,\rho))$ under $e$, and $e$ at every child under $f$.
\item For all outcomes $u$ of $e$ and $v$ of $f$, the $v$-child under $f$ of the $u$-child under $e$ equals the $u$-child under $e$ of the $v$-child under $f$, that is,
\begin{equation}\label{eq:app-distributed-source-commutation}
 \bigl(D_{ef}^{uv},\ (f_f^v(f_e^u(\sigma)),\ \Phi_f^v(f_e^u(\sigma))(\Phi_e^u(\sigma)(\rho)))\bigr)
 =\bigl(D_{fe}^{vu},\ (f_e^u(f_f^v(\sigma)),\ \Phi_e^u(f_f^v(\sigma))(\Phi_f^v(\sigma)(\rho)))\bigr).
\end{equation}
\item Consequently, executing $e$ then $f$ and executing $f$ then $e$ yield the same multiset of grandchildren, with the $(u,v)$-grandchild of the first matched to the $(v,u)$-grandchild of the second, and a grandchild is omitted on one side exactly when it is omitted on the other.
\end{enumerate}
\end{lemma}

\begin{proof}
(1) The residual of a process is changed only by actions of that process, so the residuals of $\mathit{proc}(f)$ are the same before and after $e$.
The Boolean guards tested by $f$ read variables in $\mathit{read}(f)$, which $e$ does not change by~\eqref{eq:app-distributed-source-separation}.
The quantum state is irrelevant to enabledness.
Symmetrically for $e$ after $f$.

(2) Residuals are updated componentwise, the component of process $k$ after $e$ with outcome $u$ depends only on $u$ when $k\in\mathit{proc}(e)$, and $\mathit{proc}(e)\cap\mathit{proc}(f)=\emptyset$.
So $D_{ef}^{uv}=D_{fe}^{vu}$.
For the states, each of $f_e^u$ and $f_f^v$ has the form $\sigma\mapsto\sigma[x\mapsto g(\sigma)]$ with $x\in\mathit{change}$ and $g$ reading only $\mathit{read}$ of the action, or is the identity.
For $x\ne y$, $x\notin\mathit{read}(h)$, and $y\notin\mathit{read}(g)$,
\begin{equation}\label{eq:app-distributed-classical-commutation}
\begin{aligned}
 \sigma[x\mapsto g(\sigma)][y\mapsto h(\sigma[x\mapsto g(\sigma)])]
 &=\sigma[x\mapsto g(\sigma)][y\mapsto h(\sigma)]
 =\sigma[y\mapsto h(\sigma)][x\mapsto g(\sigma)]\\
 &=\sigma[y\mapsto h(\sigma)][x\mapsto g(\sigma[y\mapsto h(\sigma)])],
\end{aligned}
\end{equation}
which is $f_f^v(f_e^u(\sigma))=f_e^u(f_f^v(\sigma))$ by~\eqref{eq:app-distributed-source-separation}.
For the quantum maps, $\Phi_e^u(\sigma)$ depends on $\sigma$ only through $\mathit{read}(e)$ (the gate parameters, the register indices, the test of a conditional), so
\begin{equation}\label{eq:app-distributed-param-invariance}
 \Phi_e^u(f_f^v(\sigma))=\Phi_e^u(\sigma),\qquad \Phi_f^v(f_e^u(\sigma))=\Phi_f^v(\sigma).
\end{equation}
Write $\Phi_e^u(\sigma)(\rho)=\sum_s E_s\rho E_s^\dagger$ and $\Phi_f^v(\sigma)(\rho)=\sum_t F_t\rho F_t^\dagger$ with Kraus operators on $\mathit{qv}(e)$ and $\mathit{qv}(f)$ respectively (a unitary or a measurement outcome has one Kraus operator, the initialization $q:=\ket0$ has $\ket0\!\bra0_q$ and $\ket0\!\bra1_q$, a branch of a conditional has $I$ when it is taken and $0$ otherwise, and every other action has $I$).
Since $\mathit{qv}(e)\cap\mathit{qv}(f)=\emptyset$, $E_sF_t=F_tE_s$, and therefore
\begin{equation}\label{eq:app-distributed-quantum-commutation}
 \Phi_f^v(\sigma)\bigl(\Phi_e^u(\sigma)(\rho)\bigr)
 =\sum_{s,t}F_tE_s\rho E_s^\dagger F_t^\dagger
 =\sum_{s,t}E_sF_t\rho F_t^\dagger E_s^\dagger
 =\Phi_e^u(\sigma)\bigl(\Phi_f^v(\sigma)(\rho)\bigr).
\end{equation}
Equations~\eqref{eq:app-distributed-classical-commutation} to \eqref{eq:app-distributed-quantum-commutation} give~\eqref{eq:app-distributed-source-commutation}.

(3) follows from (2), since the grandchild for $(u,v)$ has zero mass exactly when the equal grandchild for $(v,u)$ has.
\end{proof}

\paragraph{Execution trees.}
A \emph{finite execution tree} from $(P,\{|(\sigma,\rho)|\})$ is a finite rooted tree of occurrences with root $(P,(\sigma,\rho))$, in which every internal node $c$ is labeled by an action $e$ enabled at $c$ and has as children the children of $c$ under $e$ as in~\eqref{eq:app-dist-child}.
A \emph{run} is a path from the root to a leaf, and it \emph{executes a step of process $k$} if one of its edges is labeled by an action $e$ with $k\in\mathit{proc}(e)$.

By the \textsc{Occurrence} rule, the leaf multiset of a finite execution tree is a configuration reachable from $(P,\{|(\sigma,\rho)|\})$ by $\rightsquigarrow^*$.
Conversely, induction on the number of steps shows that every such configuration is the leaf multiset of a finite execution tree.
Each round $\mathcal G_n\Longrightarrow\mathcal G_{n+1}$ of a computation consists of one component step on each enabled occurrence, so every $\mathcal G_n$ is reachable by $\rightsquigarrow^*$.
A computation $\pi$ thus induces an execution tree, in which each round extends every enabled leaf by the component step it takes, and whose leaves after $n$ rounds form $\mathcal G_n$.

A local step $e$ of process $k$ is \emph{pending} at a node $c$ if the residual of process $k$ at $c$ begins with the command that $e$ executes.
A pending local step is enabled, and it is the only action $e'$ with $k\in\mathit{proc}(e')$ enabled at $c$.

\begin{lemma}[Promotion]\label{lem:app-distributed-local-promotion}
Let $T$ be a finite execution tree and let the local step $e$ of process $k$ be pending at its root.
Then there is a finite execution tree $T'$ with the same root such that
\begin{enumerate}
\item The root of $T'$ executes $e$.
\item Every leaf of $T$ whose run executes a step of process $k$ is a leaf of $T'$, with the same occurrence.
\item Every other leaf $\ell$ of $T$ is replaced in $T'$ by the children of $\ell$ under $e$.
\item Every run of $T'$ carries the multiset of action labels of the run of $T$ to the leaf from which it arises, with $e$ added in case (3).
In particular it is at least as long and carries the same rendezvous labels.
\end{enumerate}
Here every leaf of $T'$ arises from a unique leaf of $T$, namely itself in case (2) and its parent in case (3).
In particular the leaves of $T'$ arise from those of $T$ by executing $e$ on some nonterminated leaves, and the total trace of the leaves is unchanged.
\end{lemma}

\begin{proof}
By induction on the height of $T$.
If $T$ is a single node, let $T'$ consist of the root and its children under $e$.
(1) to (4) hold.
If the root executes $e$, let $T'=T$.

Otherwise the root executes an action $f$ with $k\notin\mathit{proc}(f)$, since $e$ is the only enabled action of process $k$.
Let
\begin{equation}\label{eq:app-promotion-f-first}
 (D,(\sigma_0,\rho_0))\ \xrightarrow{\ f\ }\ \{|c_v|\}_{v},\qquad c_v=(D_v,(\sigma_v,\rho_v)),
\end{equation}
be the root step and $T_v$ the subtree of $T$ below $c_v$.
Since $k\notin\mathit{proc}(f)$, the residual of process $k$ is unchanged by $f$, so $e$ is pending at the root of each $T_v$.
$T_v$ has smaller height than $T$, so by the induction hypothesis there is $T'_v$ with root step
\begin{equation}\label{eq:app-promotion-e-second}
 c_v\ \xrightarrow{\ e\ }\ \{|c_{v,u}|\}_{u},\qquad c_{v,u}=(D_{v,u},(\sigma_{v,u},\rho_{v,u})),
\end{equation}
satisfying (2) to (4) with respect to $T_v$.
Let $T'_{v,u}$ be the subtree of $T'_v$ below $c_{v,u}$.
Define $T'$ as follows.
\begin{enumerate}
\item The root of $T'$ is $(D,(\sigma_0,\rho_0))$ and executes $e$, with children $c'_u=(D'_u,(\sigma'_u,\rho'_u))$ for the outcomes $u$ of $e$ with positive mass.
\item Each $c'_u$ executes $f$, which is enabled by Lemma~\ref{lem:app-distributed-source-commute}(1), with children $c'_{u,v}$ for the outcomes $v$ of $f$ with positive mass.
\item The subtree of $T'$ below $c'_{u,v}$ is $T'_{v,u}$.
\end{enumerate}
Step (3) is well defined because, by Lemma~\ref{lem:app-distributed-source-commute}(2) and (3) applied to~\eqref{eq:app-promotion-f-first} and~\eqref{eq:app-promotion-e-second}, $c'_{u,v}=c_{v,u}$ for all $u,v$, and $c'_{u,v}$ exists (has positive mass) exactly when $c_{v,u}$ does.
The leaves of $T'$ are the leaves of the trees $T'_{v,u}$, i.e.\ of the trees $T'_v$, and the leaves of $T$ are those of the trees $T_v$.
Hence (2) and (3) for $T'$ follow from (2) and (3) for each $T'_v$.
For (4), the run of $T'$ through $c'_{u,v}$ carries the labels $e,f$ followed by those of a run of $T'_{v,u}$, and the corresponding run of $T$ carries $f$ followed by those of a run of $T_v$.
The label multisets agree, up to the added $e$, by the induction hypothesis.
\end{proof}

\begin{lemma}[Checkpoint normal form]\label{lem:app-distributed-prefix}
Let $T$ be a finite execution tree from $(P,\{|(\sigma,\rho)|\})$ with leaf multiset $\mathcal G$.
There is a finite execution tree $\widehat T$ whose leaf multiset $\mathcal G'$ is obtained from $\mathcal G$ by executing finitely many local steps on nonterminated occurrences of $\mathcal G$.
Some nodes of $\widehat T$ are called checkpoints, and every run of $\widehat T$ has the form
\begin{equation}\label{eq:app-dist-run-shape}
 \underbrace{\text{local steps of }L_{1,0},\ldots,L_{N,0}}_{L_{\mathit{init}}}\ \cdot\ v_0\ \cdot\
 \prod_{r=1}^{s}\Bigl(\,d_{v_{r-1}}\ \cdot\ \underbrace{\text{local steps of }L_{i,a}\text{, then of }L_{j,b}}_{B_{d_{v_{r-1}}}}\ \cdot\ v_r\Bigr)\ \cdot\ \text{exit chain},
\end{equation}
where $s\ge0$, $v_0,\ldots,v_s$ are the checkpoints on the run, $d_{v}=(i,a,j,b)$ is the rendezvous executed at checkpoint $v$, and the exit chain is a possibly empty sequence of loop exits.
Moreover, the following hold.
\begin{enumerate}
\item At every checkpoint every process is at the start of its loop, and $d_v$ satisfies $\tau_v\models g_{d_v}$ for the state $\tau_v$ of $v$.
\item The cq-states of the checkpoints $v_0$ of all runs form the terminal ensemble $\mathbb E_{\mathit{init}}=\llbracket L_{\mathit{init}}\rrbracket(\sigma,\rho)$.
\item For every checkpoint $v$ with cq-state $(\tau_v,\eta_v)$ that executes $d_v$, the cq-states of the next checkpoints below $v$ form the terminal ensemble $\mathbb E_v=\llbracket B_{d_v}\rrbracket(\tau_v,\eta_v)$.
\item Loop exits do not change the cq-state, so a leaf has the cq-state of the last checkpoint on its run, and if a leaf is terminated then the state of that checkpoint satisfies $\mathit{TERM}$.
\item $\mathit{term}(\mathcal G')=\mathit{term}(\mathcal G)$ and $\tr(\mathcal G')=\tr(\mathcal G)$.
\item Every leaf of $\widehat T$ arises from a leaf of $T$, and its run is at least as long as the run of that leaf.
\end{enumerate}
\end{lemma}

\begin{proof}
Construct $\widehat T$ in four steps.

\emph{Step 1.}
Delete every loop-exit edge of $T$, contracting it, and record at each leaf $\ell$ the set $X(\ell)$ of processes whose exits were deleted on its run.
The result is a finite execution tree, because (a) a loop exit of process $k$ changes neither classical state nor quantum state, (b) no later action on the run involves $k$, and (c) the enabledness of an action of another process does not depend on whether $k$ is at the start of its loop with all guards false or at $\downarrow$.
Its leaves are those of $\mathcal G$ with the processes in $X(\ell)$ at the start of their loops instead of $\downarrow$, and every edge is a local step or a rendezvous.

\emph{Step 2.}
For a node $c$ and a sequential quantum program $L$ pending in process $k$ at $c$, let $\mathit{Promote}(c,L)$ do nothing if $L$ is complete at $c$, and otherwise apply Lemma~\ref{lem:app-distributed-local-promotion} below $c$ to the local step $e$ that executes the first command of $L$ and then $\mathit{Promote}(c',L_{c'})$ at every child $c'$ of $c$, where $L_{c'}$ is the sequential quantum program pending in process $k$ at $c'$, i.e.\ the continuation of $L$ after $e$, which for a conditional depends on the branch taken.
This terminates because $L$ is loop-free and $|L_{c'}|<|L|$.
Apply $\mathit{Promote}(\mathit{root},L_{1,0})$, then $\mathit{Promote}(c,L_{2,0})$ at every node $c$ at which $L_{1,0}$ has just completed, and so on up to $L_{N,0}$.
Afterwards every run begins with the local steps of $L_{1,0},\ldots,L_{N,0}$ in this order.
Declare the node at which $L_{N,0}$ completes to be the checkpoint $v_0$ of the run.
Every process is at the start of its loop at $v_0$, and the multiset of their cq-states is $\llbracket L_{\mathit{init}}\rrbracket(\sigma,\rho)$, because the subtree above them is an execution of $L_{\mathit{init}}$ from the root.

\emph{Step 3.}
For a node $v$ let
\begin{equation}\label{eq:app-N-def}
\begin{gathered}
 \mathit{rdv}(v)\triangleq\max\{\text{number of rendezvous edges on a run below }v\},\\
 \mu\triangleq\max\{\mathit{rdv}(v)\mid v\text{ a checkpoint with no checkpoint below it}\}.
\end{gathered}
\end{equation}
By Lemma~\ref{lem:app-distributed-local-promotion}(4), $\mu$ is at most the maximum number of rendezvous edges on a run of $T$, and promotion does not increase it.
If $\mu=0$, go to Step~4.
Otherwise take a checkpoint $v$ with no checkpoint below it and a rendezvous below it.
Every process at $v$ is at the start of its loop and every edge is a local step or a rendezvous, so the edge below $v$ is a rendezvous $d_v=(i,a,j,b)$, enabled at $v$, whence $\tau_v\models g_{d_v}$.
After it, $L_{i,a}$ is pending in process $i$ and $L_{j,b}$ in process $j$.
Apply $\mathit{Promote}(c,L_{i,a})$ at the child $c$ of $v$, then $\mathit{Promote}(c',L_{j,b})$ at every node $c'$ at which $L_{i,a}$ has just completed.
Declare the nodes at which $L_{j,b}$ completes to be checkpoints.
Every process is again at the start of its loop there, and their cq-states form $\llbracket B_{d_v}\rrbracket(\tau_v,\eta_v)$.
Each new checkpoint $c$ satisfies $\mathit{rdv}(c)\le \mathit{rdv}(v)-1$, so the multiset of the values $\mathit{rdv}(v)$ over the checkpoints with no checkpoint below them decreases in the multiset ordering, and after finitely many repetitions $\mu=0$.

\emph{Step 4.}
Below every leaf $\ell$ append a chain of loop-exit edges, one for each process in $X(\ell)$, in any order.
Each is enabled, since the guards of these processes were false at the deleted exit and are unchanged by later actions by~\eqref{eq:app-dist-ownership}.

Every run now has the form~\eqref{eq:app-dist-run-shape}, and (1) to (3) were established in Steps 2 and 3.
For (4), exits change no cq-state.
The leaf is terminated only if every process has exited, which requires all guards to be false at the last checkpoint, i.e.\ its state satisfies $\mathit{TERM}$.
By Lemma~\ref{lem:app-distributed-local-promotion}(2) and (3) and Step~1, the leaves of $\widehat T$ arise from those of $T$ by executing finitely many local steps on nonterminated leaves and re-executing the deleted exits.
Their multiset is $\mathcal G'$.
Local steps never produce $\downarrow$ and the re-executed exits are exactly those of $\mathcal G$, so the terminated occurrences of $\mathcal G'$ are those of $\mathcal G$, and local steps preserve the trace.
This is (5).
For (6), Step~1 removes the $|X(\ell)|$ exit edges of a run and Step~4 re-adds as many, and by Lemma~\ref{lem:app-distributed-local-promotion}(4) promotion never shortens a run.
\end{proof}

\ifdefined\DistributedSoundnessStandalone
\clearpage
\fi
A run of $\widehat T$ is a \emph{$\theta$-run} if the state of every checkpoint on it satisfies $\theta$.
Below, $c\in\mathbb E_v$ ranges over the next checkpoints below $v$, and $v\in\mathbb E_{\mathit{init}}$ over the checkpoints $v_0$.

\begin{lemma}[Validity of \textnormal{\textsc{Distributed}}]
\label{lem:distributed-sound}
Let $P$ be a \sysname\ program satisfying~\eqref{eq:app-dist-ownership}, $\Gamma=(\varphi,A)$, and $\Theta=(\theta,C)$.
Assume
\begin{align}
 &\models_{\mathit{par}}\ \{\Gamma\}\ L_{\mathit{init}}\ \{\Theta\},\label{eq:app-dist-assume-init}\\
 &\models_{\mathit{par}}\ \{(\theta\wedge g_d,C)\}\ B_d\ \{\Theta\}
 \quad\text{for every matching pair }d=(i,a,j,b),\ i<j.\label{eq:app-dist-assume-body}
\end{align}
Then for every configuration $\mathcal G$ reachable from $(P,\{|(\sigma,\rho)|\})$ with $\sigma\models\varphi$ and $\sigma(A)$ well-defined, and every $\mathcal G'$ and $\widehat T$ given by Lemma~\ref{lem:app-distributed-prefix} for $\mathcal G$,
\begin{equation}\label{eq:app-distributed-checkpoint-bound}
\begin{aligned}
 \tr(\llbracket A\rrbracket_\sigma\rho)
 &\le\mathit{Post}_{(\theta\wedge\mathit{TERM},C)}(\mathit{term}(\mathcal G'))\\
 &\quad+\sum_{\ell\ \text{nonterminated leaf of a $\theta$-run}}V_\Theta(\ell),
\end{aligned}
\end{equation}
\begin{equation}\label{eq:app-distributed-prefix-bound}
\begin{aligned}
 \tr(\llbracket A\rrbracket_\sigma\rho)
 &\le\mathit{Post}_{(\theta\wedge\mathit{TERM},C)}(\mathit{term}(\mathcal G))\\
 &\quad+\tr(\mathcal G)-\tr(\mathit{term}(\mathcal G)),
\end{aligned}
\end{equation}
and consequently
\begin{equation}\label{eq:app-dist-goal}
 \models_{\mathit{par}}\ \{\Gamma\}\ P\ \{(\theta\wedge\mathit{TERM},C)\}.
\end{equation}
\end{lemma}

\begin{proof}
By~\eqref{eq:app-local-validity}, assumptions~\eqref{eq:app-dist-assume-init} and~\eqref{eq:app-dist-assume-body} give
\begin{align}
 \tr(\llbracket A\rrbracket_\sigma\rho)&\le\mathit{Post}_\Theta\bigl(\llbracket L_{\mathit{init}}\rrbracket(\sigma,\rho)\bigr),\label{eq:app-distributed-init-bound}\\
 V_\Theta(\tau,\eta)&\le\mathit{Post}_\Theta\bigl(\llbracket B_d\rrbracket(\tau,\eta)\bigr)
 \qquad\text{whenever }\tau\models g_d,\label{eq:app-distributed-step-bound}
\end{align}
where~\eqref{eq:app-distributed-step-bound} uses $V_\Theta(\tau,\eta)=V_{(\theta\wedge g_d,C)}(\tau,\eta)$ for $\tau\models g_d$.

Fix a reachable $\mathcal G$ and let $\widehat T$ and $\mathcal G'$ be given by Lemma~\ref{lem:app-distributed-prefix}.
For a leaf $\ell$ with cq-state $(\tau,\eta)$ define
\begin{equation}\label{eq:app-dist-weight}
 w(\ell)=
 \begin{cases}
 V_{(\theta\wedge\mathit{TERM},C)}(\tau,\eta) & \text{if $\ell$ is terminated},\\
 V_\Theta(\tau,\eta) & \text{otherwise},
 \end{cases}
\end{equation}
and for a checkpoint $v$ let $W(v)$ be the sum of $w$ over the leaves $\ell$ below $v$ such that every checkpoint on the run from $v$ to $\ell$, including $v$, satisfies $\theta$.
So $W(v)=0$ if $\tau_v\not\models\theta$.
For a leaf $\ell$ with cq-state $(\tau,\eta)$ whose last checkpoint satisfies $\theta$, Lemma~\ref{lem:app-distributed-prefix}(4) gives $\tau\models\theta\wedge\mathit{TERM}$ when $\ell$ is terminated, so in both cases
\begin{equation}\label{eq:app-dist-weight-bound}
 V_\Theta(\tau,\eta)=w(\ell).
\end{equation}

We prove, by induction on $\mathit{rdv}(v)$ of~\eqref{eq:app-N-def}, that for every checkpoint $v$ with cq-state $(\tau_v,\eta_v)$,
\begin{equation}\label{eq:app-dist-induction}
 V_\Theta(\tau_v,\eta_v)\le W(v).
\end{equation}
If $\tau_v\not\models\theta$, both sides are $0$.
If $\mathit{rdv}(v)=0$, then by~\eqref{eq:app-dist-run-shape} the only edges below $v$ form an exit chain ending at a leaf $\ell$ with the cq-state of $v$, and~\eqref{eq:app-dist-induction} is~\eqref{eq:app-dist-weight-bound}.
Otherwise $v$ executes $d_v$ and the cq-states of the next checkpoints below $v$ form $\mathbb E_v=\llbracket B_{d_v}\rrbracket(\tau_v,\eta_v)$ by Lemma~\ref{lem:app-distributed-prefix}(3).
Each $c\in\mathbb E_v$ has $\mathit{rdv}(c)\le \mathit{rdv}(v)-1$, and
\begin{equation}\label{eq:app-dist-chain}
 V_\Theta(\tau_v,\eta_v)
 \ \le\ \mathit{Post}_\Theta(\mathbb E_v)
 \ =\ \sum_{c\in\mathbb E_v}V_\Theta(c)
 \ \le\ \sum_{c\in\mathbb E_v}W(c)
 \ =\ W(v),
\end{equation}
by~\eqref{eq:app-distributed-step-bound}, the definition of $\mathit{Post}$, the induction hypothesis, and the fact that every leaf below $v$ lies below exactly one $c\in\mathbb E_v$ and is counted in $W(v)$ exactly when it is counted in $W(c)$, since $\tau_v\models\theta$.
Likewise, by~\eqref{eq:app-distributed-init-bound}, Lemma~\ref{lem:app-distributed-prefix}(2), and~\eqref{eq:app-dist-induction},
\begin{equation}\label{eq:app-dist-root}
 \tr(\llbracket A\rrbracket_\sigma\rho)
 \ \le\ \mathit{Post}_\Theta(\mathbb E_{\mathit{init}})
 \ =\ \sum_{v\in\mathbb E_{\mathit{init}}}V_\Theta(v)
 \ \le\ \sum_{v\in\mathbb E_{\mathit{init}}}W(v)
 \ =\ \sum_{\ell\ \text{leaf of a $\theta$-run}}w(\ell),
\end{equation}
which gives~\eqref{eq:app-distributed-checkpoint-bound}, since the terminated leaves of $\theta$-runs are among those of $\mathcal G'$.

For~\eqref{eq:app-distributed-prefix-bound}, bound the second sum of~\eqref{eq:app-distributed-checkpoint-bound} by $V_\Theta\le\tr$, which gives
\[
 \tr(\llbracket A\rrbracket_\sigma\rho)
 \le\mathit{Post}_{(\theta\wedge\mathit{TERM},C)}(\mathit{term}(\mathcal G'))+\tr(\mathcal G')-\tr(\mathit{term}(\mathcal G')).
\]
By Lemma~\ref{lem:app-distributed-prefix}(5) this is~\eqref{eq:app-distributed-prefix-bound}.

For~\eqref{eq:app-dist-goal}, let $\pi=(\mathcal G_n)$ be a computation from $(\sigma,\rho)$.
Each $\mathcal G_n$ is reachable by $\rightsquigarrow^*$, so~\eqref{eq:app-distributed-prefix-bound} applies to it.
As $n\to\infty$, $\mathit{Post}_{(\theta\wedge\mathit{TERM},C)}(\mathit{term}(\mathcal G_n))\to\mathit{Post}_{(\theta\wedge\mathit{TERM},C)}(\pi)$ and $\tr(\mathcal G_n)-\tr(\mathit{term}(\mathcal G_n))\to\mathit{NT}(\pi)$, since $\tr(\mathcal G_n)=\tr(\rho)$ for all $n$.
This is the inequality of Definition~\ref{def:correctness}.
\end{proof}

\begin{lemma}[Validity of \textnormal{\textsc{Distributed-tot}}]
\label{lem:distributed-tot-sound}
Let $P$, $\Gamma$, and $\Theta$ be as in Lemma~\ref{lem:distributed-sound}, let $t$ be an integer expression and $\xi$ an integer variable with $\xi\notin\mathit{free}(\theta)\cup\mathit{read}(t)\cup\mathit{cv}(P)$.
Assume~\eqref{eq:app-dist-assume-init}, \eqref{eq:app-dist-assume-body}, and
\begin{align}
 &\models\ \{(\theta\wedge g_d\wedge t=\xi,\ I)\}\ B_d\ \{(t<\xi,\ I)\}
 \quad\text{for every matching pair }d,\label{eq:app-dist-assume-rank}\\
 &\theta\to t\ge0,\qquad\theta\wedge\bigwedge\nolimits_d\neg g_d\to\mathit{TERM}.\label{eq:app-dist-assume-dlf}
\end{align}
Then $\models_{\mathit{tot}}\{\Gamma\}\ P\ \{(\theta\wedge\mathit{TERM},C)\}$.
\end{lemma}

\begin{proof}
Fix $(\sigma,\rho)$ with $\sigma\models\varphi$ and $\sigma(A)$ well-defined, and a computation $\pi=(\mathcal G_n)_n$ from it.
Let $h$ be the number of commands of $L_{\mathit{init}}$, $b_{\max}\triangleq\max\bigl(\{0\}\cup\{|L_{i,a}|\mid 1\le i\le N,\ 1\le a\le m_i\}\bigr)$ the largest number of commands of a branch body, and $t_{\max}$ the largest value of $t$ at a state of $\llbracket L_{\mathit{init}}\rrbracket(\sigma,\rho)$ satisfying $\theta$, or $0$ if there is none.
$t_{\max}$ is finite because the ensemble is.

Let $\widehat T$ be given by Lemma~\ref{lem:app-distributed-prefix} for the execution tree induced by the first $n$ rounds of $\pi$, for some $n$, and let $v$ be a checkpoint of a $\theta$-run that executes $d_v$, with cq-state $(\tau_v,\eta_v)$.
Since $B_{d_v}$ neither reads nor changes $\xi$, \eqref{eq:app-dist-assume-rank} applied at $\tau_v[\xi\mapsto t(\tau_v)]$ and Eq.~\eqref{eq:app-local-validity} give $\tr(\eta_v)\le\sum\{\tr(\eta_c)\mid c\in\mathbb E_v,\ \tau_c\models t<t(\tau_v)\}$.
As $B_{d_v}$ preserves the trace, $\sum_{c\in\mathbb E_v}\tr(\eta_c)=\tr(\eta_v)$, so every checkpoint $c\in\mathbb E_v$ has $t(\tau_c)<t(\tau_v)$.
With $t\ge0$ under $\theta$, a $\theta$-run thus has at most $t_{\max}+1$ checkpoints, and by~\eqref{eq:app-dist-run-shape} at most $n_{\max}\triangleq h+t_{\max}(1+2b_{\max})+N$ edges.

Now let $n>n_{\max}$ and suppose that $\widehat T$ for $\mathcal G_n$ has a nonterminated leaf $\ell$ on a $\theta$-run, arising from the occurrence $r$ of $\mathcal G_n$.
If $r$ and its ancestors were enabled at every round, the run of $r$ in the induced tree has $n$ edges, so by Lemma~\ref{lem:app-distributed-prefix}(6) the run of $\ell$ has at least $n>n_{\max}$ edges, a contradiction.
Otherwise some ancestor of $r$ was not enabled.
A nonterminated occurrence that is not enabled is blocked and is never changed again by $\Longrightarrow$, so $r$ itself is blocked.
No process of $r$ has a pending sequential quantum program, so no local step was executed on $r$ and, by Lemma~\ref{lem:app-distributed-prefix}(4), the state of $r$ is the state of the last checkpoint of its run and satisfies $\theta$.
No rendezvous is enabled, and the guards of a process that has exited are false and are changed by no later action by~\eqref{eq:app-dist-ownership}, so the state of $r$ satisfies $\bigwedge_d\neg g_d$.
Some process is at the start of its loop with a true guard, since otherwise it would exit, so $\mathit{TERM}$ fails, contradicting~\eqref{eq:app-dist-assume-dlf}.
Hence for $n>n_{\max}$ the second sum of~\eqref{eq:app-distributed-checkpoint-bound} is empty, and by Lemma~\ref{lem:app-distributed-prefix}(5)
\[
 \tr(\llbracket A\rrbracket_\sigma\rho)
 \le\mathit{Post}_{(\theta\wedge\mathit{TERM},C)}(\mathit{term}(\mathcal G_n))
 \le\mathit{Post}_{(\theta\wedge\mathit{TERM},C)}(\pi),
\]
which is Eq.~\eqref{eq:validity-tot}.
\end{proof}

\ifdefined\DistributedSoundnessStandalone
  \let\DistributedSoundnessEnd\enddocument
\else
  \let\DistributedSoundnessEnd\relax
\fi
\DistributedSoundnessEnd

\subsection{Proof of the Soundness Theorem}
\label{app:other-rules-soundness}

\begin{proof}[Proof of Theorem~\ref{thm:soundness}]
By induction on the derivation.
For (1), Lemma~\ref{lem:app-local-rules-sound} proves the sequential rules, Lemmas~\ref{lem:branch-accum-sound} to \ref{lem:app-aux-subst-sound} the rules of Section~\ref{subsec:other-rules}, and Lemma~\ref{lem:distributed-sound} \RuleRef{Distributed}, in each case from the validity of the premises given by the induction hypothesis.
For (2), the sequential rules and \RuleRef{Branch-Accum} concern sequential quantum programs, for which $\models_{\mathit{par}}$ and $\models_{\mathit{tot}}$ coincide.
The proofs of Lemmas~\ref{lem:app-conseq-sound} to \ref{lem:app-aux-subst-sound} apply verbatim with the terms $\mathit{NT}(\pi)$ omitted.
Lemma~\ref{lem:distributed-tot-sound} proves \RuleRef{Distributed-tot}, whose premises are triples for sequential quantum programs and hence valid in both senses.
\end{proof}

\subsection{Relative Completeness}
\label{app:completeness}

Throughout this subsection the cq-assertion language is expressive in the sense of Section~\ref{subsec:completeness}.
For a classical formula $\varphi$ and quantum predicate formulas $A,B$, the formulas $[\varphi]\cdot B$ and $\delta_A$ of condition~\ref{exp:closure} satisfy, by definition,
\begin{equation}\label{eq:app-comp-bracket}
 (\varphi,B)\equiv_V(\mathit{true},[\varphi]\cdot B),
 \qquad
 (\varphi,A)\equiv_V(\varphi\wedge\delta_A,A).
\end{equation}

Throughout this subsection we use the notation $L_{\mathit{init}}$, $g_d$, $B_d$, $N$, and $\mathit{TERM}$ of Appendix~\ref{app:sec5-distributed}.
We also write $(\tau,\eta)$ for the configuration with classical state $\tau$, quantum state $\eta$, and every process at the start of its $\mathbf{do}\ldots\mathbf{od}$ loop.

\paragraph{Scheduler independence.}
A matching pair $d$ is \emph{enabled} at such a configuration $(\tau,\eta)$ if $\tau\models g_d$.
Executing $B_d$ returns every process to that loop position.
For an ensemble $\mathbb E$ of such configurations at each of which $d$ is enabled, write $\llbracket B_d\rrbracket(\mathbb E)\triangleq\biguplus_{(\tau,\eta)\in\mathbb E}\llbracket B_d\rrbracket(\tau,\eta)$.

Two sequential quantum programs $L,L'$ are \emph{disjoint} if $\mathit{change}(L)\cap(\mathit{change}(L')\cup\mathit{read}(L'))=\emptyset$, $\mathit{change}(L')\cap(\mathit{change}(L)\cup\mathit{read}(L))=\emptyset$, and $\mathit{qv}(L)\cap\mathit{qv}(L')=\emptyset$.

\begin{lemma}[Commutation of disjoint programs]\label{lem:app-separated-blocks}
If $L$ and $L'$ are disjoint, then for every cq-state $(\sigma,\rho)$,
\[
 \llbracket L;L'\rrbracket(\sigma,\rho)
 =\llbracket L';L\rrbracket(\sigma,\rho).
\]
\end{lemma}
\begin{proof}
For this proof put $\llbracket\downarrow\rrbracket(o)=\{|o|\}$ and $|\downarrow|=0$.
Let $|L|$ count the atomic commands and conditional tests in the syntax of $L$, with $|L_1;L_2|=|L_1|+|L_2|$ and $|\mathbf{if}\ b\ \mathbf{then}\ L_1\ \mathbf{else}\ L_0\ \mathbf{fi}|=1+|L_1|+|L_0|$.
We use strong induction on $|L|+|L'|$, simultaneously for all disjoint $L,L'$ and all cq-states $o$.
If either program is $\downarrow$, the claim follows from~\eqref{eq:app-local-seq}.
Otherwise let $e,f$ be their first local steps.
Write $L_u,L'_v$ for the residual programs and $o_e^u,o_f^v$ for the cq-states after outcomes $u,v$, as in~\eqref{eq:app-dist-child}.
The test is the first local step of a conditional, so its residual depends on its outcome.
Disjointness is inherited by residuals and gives~\eqref{eq:app-distributed-source-separation} for $e,f$.
Equations~\eqref{eq:app-distributed-classical-commutation} to \eqref{eq:app-distributed-quantum-commutation} therefore give
\[
 o_{ef}^{uv}=o_{fe}^{vu},
 \qquad |L_u|<|L|,
 \qquad |L'_v|<|L'|.
\]
The equal cq-states have positive mass on exactly the same outcome pairs.
Expanding the first steps and using the induction hypothesis gives
\[
\begin{aligned}
 \llbracket L;L'\rrbracket(o)
 &=\biguplus_u\llbracket L_u;L'\rrbracket(o_e^u)
 =\biguplus_u\llbracket L';L_u\rrbracket(o_e^u)\\
 &=\biguplus_{u,v}\llbracket L'_v;L_u\rrbracket(o_{ef}^{uv})
 =\biguplus_{v,u}\llbracket L_u;L'_v\rrbracket(o_{fe}^{vu})\\
 &=\biguplus_v\llbracket L;L'_v\rrbracket(o_f^v)
 =\biguplus_v\llbracket L'_v;L\rrbracket(o_f^v)\\
 &=\llbracket L';L\rrbracket(o).
\end{aligned}
\]
The three uses of the induction hypothesis concern $(L_u,L')$, $(L'_v,L_u)$, and $(L,L'_v)$, each with smaller total size.
\end{proof}

By~\eqref{eq:app-dist-ownership}, sequential quantum programs of different processes are disjoint, and so are a sequential quantum program of a process $k$ and an assignment $x:=v$ of a value $v$ to a variable $x$ of a process other than $k$.

\begin{lemma}[Commutation of enabled rendezvous]\label{lem:app-rendezvous-commute}
Let $P$ have compatible branches, and let $(\tau,\eta)$ be a configuration in which every process is at the start of its $\mathbf{do}\ldots\mathbf{od}$ loop.
Let $d_1\ne d_2$ be matching pairs enabled there.
Then $d_2$ is enabled at every configuration of $\llbracket B_{d_1}\rrbracket(\tau,\eta)$, $d_1$ at every configuration of $\llbracket B_{d_2}\rrbracket(\tau,\eta)$, and
\begin{equation}\label{eq:app-rendezvous-diamond}
 \llbracket B_{d_2}\rrbracket\bigl(\llbracket B_{d_1}\rrbracket(\tau,\eta)\bigr)
 =\llbracket B_{d_1}\rrbracket\bigl(\llbracket B_{d_2}\rrbracket(\tau,\eta)\bigr).
\end{equation}
\end{lemma}
\begin{proof}
Let $d_1=(i,a,j,b)$ and $d_2=(i',a',j',b')$, and for $l\in\{1,2\}$ let $e_l$ be the expression sent and $x_l$ the variable received in $d_l$, so that $\mathit{Eff}(d_l)\equiv x_l:=e_l$, and let $v_l\triangleq\llbracket e_l\rrbracket\tau$.
A process in $\{i,j\}\cap\{i',j'\}$ is \emph{shared}.

\emph{Branches of a shared process.}
Let $k$ be shared, with branch $a_1$ in $d_1$ and $a_2$ in $d_2$.
If $a_1=a_2$, then by point-to-point channels the partner of $k$ in both pairs is the same process, with two distinct branches on the channel of $\alpha_{k,a_1}$.
Independent and joined branches have distinct channels, so these two branches are exclusive by Definition~\ref{def:compatible}, contradicting that both pairs are enabled at $\tau$.
So $a_1\ne a_2$, and since $\tau\models b_{k,a_1}\wedge b_{k,a_2}$, the branches $a_1,a_2$ are independent or joined.
If they are joined, with flags $f,f'$ for $a_1,a_2$ and test $b_{\mathit{join}}$, then the conjunct $\neg f'$ of $b_{k,a_2}$ holds at $\tau$, and neither $\mathit{Eff}(d_1)$ nor $f:=\mathit{true}$ changes $f'$, so the test $b_{\mathit{join}}$ in $L_{k,a_1}$ fails and the part of $B_{d_1}$ executed by $k$ changes only $f$ and, if $k$ receives in $d_1$, $x_1$.
Symmetrically, the part of $B_{d_2}$ executed by $k$ changes only $f'$ and $x_2$.

\emph{The received values.}
We show that $e_2$ has the value $v_2$ at every state of $\llbracket B_{d_1}\rrbracket(\tau,\eta)$, and symmetrically for $e_1$ and $B_{d_2}$.
Let $m$ be the sender of $d_2$, so $\mathit{read}(e_2)\subseteq\mathit{cv}(S_m)$.
$B_{d_1}$ changes variables of $i$ and $j$ only, so the claim holds if $m$ is not shared.
If $m$ is shared with independent branches, $\mathit{read}(e_2)\subseteq\mathit{cv}(m,a_2)$ and $\mathit{change}(m,a_1)\cap\mathit{cv}(m,a_2)=\emptyset$.
If $m$ is shared with joined branches, the part of $B_{d_1}$ executed by $m$ changes only $f$ and $x_1$, neither of which occurs in $e_2$.
Hence, writing $B^{v}_{d_l}$ for $B_{d_l}$ with $\mathit{Eff}(d_l)$ replaced by $x_l:=v$, both sides of~\eqref{eq:app-rendezvous-diamond} are, by~\eqref{eq:app-local-seq},
\begin{equation}\label{eq:app-rendezvous-values}
 \llbracket B^{v_1}_{d_1};B^{v_2}_{d_2}\rrbracket(\tau,\eta)
 \qquad\text{and}\qquad
 \llbracket B^{v_2}_{d_2};B^{v_1}_{d_1}\rrbracket(\tau,\eta).
\end{equation}

\emph{Commutation.}
Every command of $B^{v_1}_{d_1};B^{v_2}_{d_2}$ is a command of one process in $Q\triangleq\{i,j,i',j'\}$, with $x_l:=v_l$ a command of the receiver of $d_l$, and commands of different processes are disjoint.
For $k\in Q$ let $s_k$ be the sequence of the commands of $k$ in $B^{v_1}_{d_1};B^{v_2}_{d_2}$, in this order, and $s'_k$ their sequence in $B^{v_2}_{d_2};B^{v_1}_{d_1}$.
By Lemma~\ref{lem:app-separated-blocks} the two ensembles in~\eqref{eq:app-rendezvous-values} are $\llbracket s_{k_1};\cdots;s_{k_r}\rrbracket(\tau,\eta)$ and $\llbracket s'_{k_1};\cdots;s'_{k_r}\rrbracket(\tau,\eta)$ for any enumeration $k_1,\ldots,k_r$ of $Q$.
Each $s_{k'}$ changes variables of $k'$ only, so it suffices to show $\llbracket s_k\rrbracket=\llbracket s'_k\rrbracket$ for every $k\in Q$ on every cq-state whose classical state agrees with $\tau$ on the variables of $k$.
If $k$ is not shared, $s_k=s'_k$.
If $k$ is shared with independent branches $a_1,a_2$, then $s_k$ consists of the part of $k$ in $B^{v_1}_{d_1}$ followed by its part in $B^{v_2}_{d_2}$, which are disjoint, since $\mathit{cv}(k,a_1)\cap\mathit{cv}(k,a_2)=\emptyset$ and $\mathit{qv}(L_{k,a_1})\cap\mathit{qv}(L_{k,a_2})=\emptyset$, and $s'_k$ is the same two parts in the other order, so Lemma~\ref{lem:app-separated-blocks} applies.
If $k$ is shared with joined branches, with flags $f,f'$, test $b_{\mathit{join}}$, and program $L_{\mathit{join}}$, then
\[
\begin{aligned}
 s_k\equiv{}&[x_1:=v_1];\ f:=\mathit{true};\ \mathbf{if}\ b_{\mathit{join}}\ \mathbf{then}\ L_{\mathit{join}}\ \mathbf{else}\ \mathbf{skip}\ \mathbf{fi};\\
 &[x_2:=v_2];\ f':=\mathit{true};\ \mathbf{if}\ b_{\mathit{join}}\ \mathbf{then}\ L_{\mathit{join}}\ \mathbf{else}\ \mathbf{skip}\ \mathbf{fi},
\end{aligned}
\]
where the bracketed assignments are present when $k$ receives in the respective pair, and $s'_k$ is the same with the two halves exchanged.
On a state agreeing with $\tau$ on the variables of $k$, $\neg f\wedge\neg f'$ holds by the guards, so the first test fails in $s_k$ and in $s'_k$.
The flags satisfy $f\ne f'$ and are not received variables, and $x_1\ne x_2$ when both are received by $k$.
Thus the assignments write distinct variables.
For any input $(\zeta,\omega)$ agreeing with $\tau$ on the classical variables of $k$, let $\zeta^*$ be obtained from $\zeta$ by setting both flags to $\mathit{true}$ and each variable received by $k$ in $d_l$ to $v_l$.
Before the second test both orders reach $(\zeta^*,\omega)$.
Writing $J_k\equiv\mathbf{if}\ b_{\mathit{join}}\ \mathbf{then}\ L_{\mathit{join}}\ \mathbf{else}\ \mathbf{skip}\ \mathbf{fi}$, we obtain
\[
 \llbracket s_k\rrbracket(\zeta,\omega)
 =\llbracket J_k\rrbracket(\zeta^*,\omega)
 =\llbracket s'_k\rrbracket(\zeta,\omega).
\]

\emph{Enabledness.}
$g_{d_2}$ reads variables of $i'$ and $j'$ only.
For a non-shared process these are unchanged by $B_{d_1}$.
For a shared $k$ with independent branches, $\mathit{change}(k,a_1)\cap\mathit{read}(b_{k,a_2})=\emptyset$.
For a shared $k$ with joined branches, the part of $k$ in $B_{d_1}$ changes only $f$ and $x_1$, which do not occur in $b_{k,a_2}$.
So $g_{d_2}$ holds at every state of $\llbracket B_{d_1}\rrbracket(\tau,\eta)$, and symmetrically for $g_{d_1}$.
\end{proof}

\paragraph{Rendezvous schedulers.}
A \emph{rendezvous tree} from $o$ is a finitely branching tree with root $o$.
At every node, every process is at the start of its $\mathbf{do}\ldots\mathbf{od}$ loop.
A node $o'$ with an enabled matching pair is labeled by one such pair $d_{o'}$ and has the configurations of $\llbracket B_{d_{o'}}\rrbracket(o')$ as children.
Every other node is a leaf.
A \emph{rendezvous scheduler} $\mathcal S$ from $o$ is a rendezvous tree from $o$, viewed as the choice of the pair fired at each of its nodes.
A node is \emph{final} if its state satisfies $\mathit{TERM}$, in which case no pair is enabled at it.
For $k\ge0$ let $\mathit{term}^{\le k}_{\mathcal S}(o)$ be the multiset of the cq-states of the final nodes of $\mathcal S$ at depth at most $k$, and $\mathit{term}_{\mathcal S}(o)\triangleq\bigcup_{k\ge0}\mathit{term}^{\le k}_{\mathcal S}(o)$.
If $\mathcal S$ fires $d$ at $o$, then $\mathit{term}^{\le k}_{\mathcal S}(o)=\biguplus_{c\in\llbracket B_d\rrbracket(o)}\mathit{term}^{\le k-1}_{\mathcal S_c}(c)$ for $k\ge1$, where $\mathcal S_c$ is the subtree of $\mathcal S$ at $c$.

\begin{lemma}[Rendezvous schedulers]\label{lem:app-rendezvous-schedulers}
Let $P$ have compatible branches and let $o$ be a configuration in which every process is at the start of its $\mathbf{do}\ldots\mathbf{od}$ loop.
Then $\mathit{term}^{\le k}_{\mathcal S}(o)=\mathit{term}^{\le k}_{\mathcal S'}(o)$ for every $k\ge0$ and all rendezvous schedulers $\mathcal S,\mathcal S'$ from $o$.
\end{lemma}
\begin{proof}
We prove the following statement by strong induction on $k$,
\[
 \forall o\ \forall\mathcal S,\mathcal S'\text{ from }o,
 \qquad
 \mathit{term}^{\le k}_{\mathcal S}(o)
 =\mathit{term}^{\le k}_{\mathcal S'}(o).
\]
The induction hypothesis provides this equality for every depth $j<k$ and every initial configuration.
For $k=0$ both sides are $\{|o|\}$ if $o$ is final and empty otherwise.
Let $k\ge1$.
If no pair is enabled at $o$, both sides are as for $k=0$.
Otherwise let $\mathcal S$ fire $d_1$ and $\mathcal S'$ fire $d_2$ at $o$.
If $d_1=d_2$, the claim follows from the induction hypothesis at every $c\in\llbracket B_{d_1}\rrbracket(o)$.
Let $d_1\ne d_2$.
By Lemma~\ref{lem:app-rendezvous-commute}, $d_2$ is enabled at every $c\in\llbracket B_{d_1}\rrbracket(o)$ and $d_1$ at every $c'\in\llbracket B_{d_2}\rrbracket(o)$, so no such $c$ or $c'$ is final.
For $k=1$ both sides are therefore empty, so let $k\ge2$.
Moreover,~\eqref{eq:app-rendezvous-diamond} gives a bijection between the multisets $\llbracket B_{d_2}\rrbracket(\llbracket B_{d_1}\rrbracket(o))$ and $\llbracket B_{d_1}\rrbracket(\llbracket B_{d_2}\rrbracket(o))$ that preserves cq-states.
Fix a rendezvous scheduler $\mathcal S^\circ_g$ from each configuration $g$ of the first multiset, and use it from the matched configuration of the second.
Let $\mathcal S^\dagger_c$ be the scheduler from $c$ that fires $d_2$ and continues with $\mathcal S^\circ_g$ at each child $g$, and $\mathcal S^\ddagger_{c'}$ the scheduler from $c'$ that fires $d_1$ and continues with $\mathcal S^\circ_g$ at each child $g$.
Then, by the induction hypothesis at depth $k-1$ at each $c$ and each $c'$, the bijection, and the induction hypothesis once more,
\[
\begin{aligned}
 \mathit{term}^{\le k}_{\mathcal S}(o)
 &=\biguplus_{c}\mathit{term}^{\le k-1}_{\mathcal S_c}(c)
 =\biguplus_{c}\mathit{term}^{\le k-1}_{\mathcal S^\dagger_c}(c)
 =\biguplus_{c}\ \biguplus_{g\in\llbracket B_{d_2}\rrbracket(c)}\mathit{term}^{\le k-2}_{\mathcal S^\circ_g}(g)\\
 &=\biguplus_{c'}\ \biguplus_{g\in\llbracket B_{d_1}\rrbracket(c')}\mathit{term}^{\le k-2}_{\mathcal S^\circ_g}(g)
 =\biguplus_{c'}\mathit{term}^{\le k-1}_{\mathcal S^\ddagger_{c'}}(c')
 =\biguplus_{c'}\mathit{term}^{\le k-1}_{\mathcal S'_{c'}}(c')
 =\mathit{term}^{\le k}_{\mathcal S'}(o).
\end{aligned}
\]
\end{proof}

\begin{proof}[Proof of Lemma~\ref{lem:compatible}]
We first consider a computation $\pi=(\mathcal G_n)_n$ from a configuration $o$ in which every process is at the start of its $\mathbf{do}\ldots\mathbf{od}$ loop, and show
\begin{equation}\label{eq:app-sched-goal}
 \bigcup_{n\ge0}\mathit{term}(\mathcal G_n)=\mathit{term}_{\mathcal S}(o)
 \qquad\text{for every rendezvous scheduler $\mathcal S$ from $o$}.
\end{equation}
The right-hand side does not depend on $\pi$, so all such computations have the same terminated part.

\emph{Construction.}
Let $b_{\max}\triangleq\max\bigl(\{0\}\cup\{|L_{i,a}|\mid 1\le i\le N,\ 1\le a\le m_i\}\bigr)$ be the largest number of commands of a branch body, and let $c_j\triangleq j(1+2b_{\max})+N$.
Lemma~\ref{lem:app-distributed-prefix} applies verbatim to an execution tree starting with every process at this loop position, with $L_{\mathit{init}}$ empty, Step~2 of its proof vacuous, and $v_0$ the root.
For $n\ge0$ let $\widehat T_n$ be the tree it gives for the execution tree induced by the first $n$ rounds of $\pi$.
Let $P_n$ be the tree formed by the checkpoints of $\widehat T_n$, in which a checkpoint $v$ that executes $d_v$ is labeled $d_v$.
By Lemma~\ref{lem:app-distributed-prefix}(1) and (3), every process is at the start of its loop at every node of $P_n$, and every labeled node $v$ has the configurations of $\llbracket B_{d_v}\rrbracket(v)$ as children.
An unlabeled node of $P_n$ is \emph{open} if some pair is enabled at it.
Extending $P_n$ below its open nodes by arbitrary enabled pairs gives a rendezvous scheduler $\mathcal S_n$ from $o$.
A node of $\widehat T_n$ executes one action and loop exits do not branch, so every unlabeled checkpoint $v$ has exactly one leaf $\ell_v$ below it.
By Lemma~\ref{lem:app-distributed-prefix}(4) and~\eqref{eq:app-dist-run-shape}, $\ell_v$ has the cq-state of $v$, and its run has at most $c_j$ edges when $v$ has depth $j$.

\emph{Claim 1.}
Write $T_n$ for the execution tree of the first $n$ rounds of $\pi$, and $|\mathit{run}_T(v)|$ for the number of edges from the root of $T$ to $v$.
For a leaf $\ell$ of $\widehat T_n$ arising from an occurrence $r$ of $\mathcal G_n$,
\[
 |\mathit{run}_{\widehat T_n}(\ell)|<n
 \quad\Longrightarrow\quad
 r\text{ is terminated or blocked}.
\]
In this case $\ell$ has the cq-state of $r$, and every process with a true guard at the last checkpoint of $\ell$ is at the start of its loop in $r$.

If $r$ and its ancestors were enabled at every round, Lemma~\ref{lem:app-distributed-prefix}(6) would give the contradiction
\[
 n=|\mathit{run}_{T_n}(r)|
 \le |\mathit{run}_{\widehat T_n}(\ell)|<n.
\]
So some ancestor of $r$ was not enabled.
A nonterminated occurrence that is not enabled is blocked and is never changed again by $\Longrightarrow$, so $r$ is terminated or blocked.
No process of $r$ then has a pending sequential quantum program, so the construction of $\widehat T_n$ executes no local step on $r$ and $\ell$ has the cq-state of $r$.
A process with a true guard has not exited, since an exit requires all guards of the process to be false and guards are unchanged by the steps of other processes.

\emph{Claim 2.}
For every node $v$ of $P_n$ at depth $j$,
\[
 v\text{ open}\quad\Longrightarrow\quad n\le c_j.
\]

Suppose $n>c_j$.
Then the run of $\ell_v$ has fewer than $n$ edges, so by Claim~1 its occurrence $r$ is terminated or blocked with the cq-state of $v$.
If $r$ were terminated, Lemma~\ref{lem:app-distributed-prefix}(4) would give $v\models\mathit{TERM}$, and no pair would be enabled at $v$.
If $r$ is blocked, a pair enabled at $v$ has both participants at the start of their loops in $r$ with true guards, so it is enabled at $r$.
Both cases contradict that $v$ is open.

\emph{Claim 3.}
For all $n,k\ge0$,
\begin{equation}\label{eq:app-sched-final}
 \mathit{term}(\mathcal G_n)\subseteq\mathit{term}_{\mathcal S_n}(o),
 \qquad
 \mathit{term}^{\le k}_{\mathcal S_n}(o)\subseteq\mathit{term}(\mathcal G_n)\ \text{ if } n>c_k .
\end{equation}

By Lemma~\ref{lem:app-distributed-prefix}(4) and (5), each terminated occurrence of $\mathcal G_n$ is a terminated leaf $\ell_v$ below a final checkpoint $v$ with the same cq-state, and distinct leaves have distinct checkpoints.
This gives the first inclusion.
For the second, let $n>c_k$.
By Claim~2, every open node of $P_n$ has depth greater than $k$, so every node of $\mathcal S_n$ of depth at most $k$ is a node of $P_n$.
Let $v$ be a final node of depth at most $k$.
By Claim~1, the occurrence $r$ of $\ell_v$ is terminated or blocked with the cq-state of $v$.
A blocked $r$ is impossible, since $v\models\mathit{TERM}$ lets every process of $r$ that has not exited take its loop exit.
So $r$ is a terminated occurrence of $\mathcal G_n$ with the cq-state of $v$, and distinct nodes $v$ give distinct occurrences $r$.

\emph{Conclusion.}
Let $\mathcal S$ be a rendezvous scheduler from $o$.
Lemma~\ref{lem:app-rendezvous-schedulers} gives $\mathit{term}^{\le k}_{\mathcal S}(o)=\mathit{term}^{\le k}_{\mathcal S_n}(o)$ for all $k$ and $n$, so~\eqref{eq:app-sched-final} gives
\[
 \mathit{term}(\mathcal G_n)\subseteq\mathit{term}_{\mathcal S}(o)\quad\text{for all }n,
 \qquad
 \mathit{term}^{\le k}_{\mathcal S}(o)\subseteq\mathit{term}(\mathcal G_n)\quad\text{for all }n>c_k .
\]
Since $\mathit{term}(\mathcal G_n)$ increases with $n$, the two inclusions yield
\[
 \bigcup_n\mathit{term}(\mathcal G_n)
 \subseteq\mathit{term}_{\mathcal S}(o)
 =\bigcup_k\mathit{term}^{\le k}_{\mathcal S}(o)
 \subseteq\bigcup_n\mathit{term}(\mathcal G_n).
\]
This proves~\eqref{eq:app-sched-goal}.

For a computation from a cq-state $(\sigma,\rho)$, the same argument applies with $L_{\mathit{init}}$ in~\eqref{eq:app-dist-run-shape} and $c_j$ replaced by $h+c_j$, where $h$ is the number of commands of $L_{\mathit{init}}$.
By Lemma~\ref{lem:app-distributed-prefix}(2) the cq-states of the checkpoints $v_0$ form $\llbracket L_{\mathit{init}}\rrbracket(\sigma,\rho)$, and
\[
 \bigcup_{n\ge0}\mathit{term}(\mathcal G_n)=\biguplus_{v_0}\mathit{term}_{\mathcal S_{v_0}}(v_0)
\]
for any rendezvous scheduler $\mathcal S_{v_0}$ from each $v_0$.
\end{proof}

\begin{lemma}[Entailment from expectations]\label{lem:app-comp-ent}
Let $\Gamma=(\varphi,A)$ with $\sigma(A)$ well-defined in every state satisfying $\varphi$, and let $W$ be well-defined in every state.
If $V_\Gamma\le V_{(\mathit{true},W)}$ pointwise, then $\Gamma\models(\mathit{true},W)$.
\end{lemma}
\begin{proof}
The classical part of $\Gamma$ entails $\mathit{true}$.
Fix $\sigma\models\varphi$ and a unit vector $\xi$ in the global Hilbert space.
Both predicates are well-defined at $\sigma$, so the hypothesis applied to $\rho=\ket\xi\!\bra\xi$ gives
\[
 \langle\xi|\bigl(\llbracket W\rrbracket_\sigma-\llbracket A\rrbracket_\sigma\bigr)|\xi\rangle
 =V_{(\mathit{true},W)}(\sigma,\ket\xi\!\bra\xi)
 -V_\Gamma(\sigma,\ket\xi\!\bra\xi)\ge0.
\]
Thus $\llbracket A\rrbracket_\sigma\le\llbracket W\rrbracket_\sigma$ and $\varphi\models A\le W$.
\end{proof}

\begin{lemma}[Completeness for sequential quantum programs]\label{lem:app-comp-local}
For every sequential quantum program $L$ and cq-assertion $\Delta$, $\vdash\{\mathit{wlp}(L,\Delta)\}\ L\ \{\Delta\}$.
Consequently, $\models_{\mathit{par}}\{\Gamma\}\ L\ \{\Delta\}$ implies $\vdash\{\Gamma\}\ L\ \{\Delta\}$ for every cq-assertion $\Gamma$.
\end{lemma}
\begin{proof}
Let $\Delta=(\psi,B)$ and $\mathit{wlp}(L,\Delta)=(\mathit{true},W)$, so that $V_{(\mathit{true},W)}(\sigma,\rho)=\mathit{Post}_\Delta(\llbracket L\rrbracket(\sigma,\rho))$ for all $(\sigma,\rho)$.
We prove by structural induction on $L$ the statement
\[
 \mathcal C(L)\quad\equiv\quad
 \forall\Delta\quad
 \vdash\{\mathit{wlp}(L,\Delta)\}\ L\ \{\Delta\}.
\]
Thus the induction hypothesis applies to every proper subprogram and every cq-postcondition.
In each case we construct a derivable triple with precondition $\Gamma$ satisfying
\begin{equation}\label{eq:app-comp-local-target}
 V_\Gamma(\sigma,\rho)
 =\mathit{Post}_\Delta\bigl(\llbracket L\rrbracket(\sigma,\rho)\bigr)
 =V_{\mathit{wlp}(L,\Delta)}(\sigma,\rho).
\end{equation}
Then $\Gamma\equiv_V\mathit{wlp}(L,\Delta)$ and \RuleRef{Assert-Eq} gives $\mathcal C(L)$.

\emph{Case $\mathbf{skip}$.}
\RuleRef{Skip} gives $\vdash\{\Delta\}\ \mathbf{skip}\ \{\Delta\}$, and
\[
 V_\Delta(\sigma,\rho)
 =\mathit{Post}_\Delta(\{|(\sigma,\rho)|\})
 =\mathit{Post}_\Delta\bigl(\llbracket\mathbf{skip}\rrbracket(\sigma,\rho)\bigr).
\]

\emph{Case $x:=e$.}
\RuleRef{Assign} gives $\vdash\{\Delta[e/x]\}\ x:=e\ \{\Delta\}$.
By~\eqref{eq:app-subst},
\[
\begin{aligned}
 V_{\Delta[e/x]}(\sigma,\rho)
 &=V_\Delta(\sigma[x\mapsto\llbracket e\rrbracket\sigma],\rho)\\
 &=\mathit{Post}_\Delta\bigl(\llbracket x:=e\rrbracket(\sigma,\rho)\bigr).
\end{aligned}
\]

\emph{Cases $q:=|0\rangle$ and $U(t)[\overline q]$.}
$\Gamma=(\psi,F_{\mathit{init}}[q](B))$ by \RuleRef{Init}, respectively $\Gamma=(\psi,F_U(t)[\overline q](B))$ by \RuleRef{Unitary}.
Both predicates are well-defined exactly where $B$ is.
Let $\mathcal K$ be the Kraus operators of the command at $\sigma$, so $\rho'=\sum_{K\in\mathcal K}K\rho K^\dagger$ is its output state.
If $\sigma\models\psi$ and $\sigma(B)$ is well-defined, cyclicity of the trace gives
\[
\begin{aligned}
 V_\Gamma(\sigma,\rho)
 &=\sum_{K\in\mathcal K}\tr\bigl(K^\dagger\llbracket B\rrbracket_\sigma K\rho\bigr)\\
 &=\tr\bigl(\llbracket B\rrbracket_\sigma\rho'\bigr)
 =V_\Delta(\sigma,\rho')
 =\mathit{Post}_\Delta\bigl(\llbracket L\rrbracket(\sigma,\rho)\bigr).
\end{aligned}
\]
Otherwise both expectations are zero, which also gives~\eqref{eq:app-comp-local-target}.

\emph{Case $x:=M[\overline q]$.}
For each outcome $m\in T_M$, \RuleRef{Meas} with a fresh $y$ and \RuleRef{Aux-Subst} with $v=m$ give
\[
 \vdash\{(\psi[m/x],F_M(m)[\overline q](B[m/x]))\}\ x:=M[\overline q]\ \{(\psi\wedge x=m,B)\},
\]
and \RuleRef{Assert-Eq} with~\eqref{eq:app-comp-bracket} turns the precondition into $(\mathit{true},W_m)$, where
\[
 W_m=[\psi[m/x]]\cdot F_M(m)[\overline q](B[m/x]).
\]
The postconditions $\psi\wedge x=m$ are mutually exclusive, and $\sum_mW_m$ is well-defined in every state with value at most $\sum_mM_m^\dagger M_m=I$, so \RuleRef{Branch-Accum} gives
\[
 \vdash\{(\mathit{true},\textstyle\sum_mW_m)\}\ x:=M[\overline q]\ \{(\bigvee_m(\psi\wedge x=m),B)\},
\]
and \RuleRef{Conseq} weakens the postcondition to $\Delta$.
By~\eqref{eq:app-subst}, $V_{(\mathit{true},W_m)}(\sigma,\rho)=V_\Delta(\sigma[x\mapsto m],M_m\rho M_m^\dagger)$, so
\[
 V_{(\mathit{true},\sum_mW_m)}(\sigma,\rho)=\mathit{Post}_\Delta\bigl(\llbracket x:=M[\overline q]\rrbracket(\sigma,\rho)\bigr).
\]

\emph{Case $L_1;L_2$.}
By the induction hypothesis,
\[
 \vdash\{\mathit{wlp}(L_2,\Delta)\}\ L_2\ \{\Delta\}
 \quad\text{and}\quad
 \vdash\{\mathit{wlp}(L_1,\mathit{wlp}(L_2,\Delta))\}\ L_1\ \{\mathit{wlp}(L_2,\Delta)\},
\]
and \RuleRef{Seq} joins them.
By~\eqref{eq:app-local-seq},
\[
 V_{\mathit{wlp}(L_1,\mathit{wlp}(L_2,\Delta))}(\sigma,\rho)
 =\sum_{(\sigma',\rho')\in\llbracket L_1\rrbracket(\sigma,\rho)}\mathit{Post}_\Delta\bigl(\llbracket L_2\rrbracket(\sigma',\rho')\bigr)
 =\mathit{Post}_\Delta\bigl(\llbracket L_1;L_2\rrbracket(\sigma,\rho)\bigr).
\]

\emph{Case $\mathbf{if}\ b\ \mathbf{then}\ L_1\ \mathbf{else}\ L_0\ \mathbf{fi}$.}
Let $\mathit{wlp}(L_l,\Delta)=(\mathit{true},W_l)$ for $l\in\{0,1\}$.
The semantics of the conditional and the definition of $\mathit{wlp}$ give
\[
 \llbracket W\rrbracket_\sigma=
 \begin{cases}
 \llbracket W_1\rrbracket_\sigma,&\sigma\models b,\\
 \llbracket W_0\rrbracket_\sigma,&\sigma\models\neg b.
 \end{cases}
\]
Indeed the corresponding expectations are equal for every $\rho$, so the operators agree by the rank-one argument of Lemma~\ref{lem:app-comp-ent}.
Consequently,
\[
 (b,W)\models(\mathit{true},W_1),
 \qquad(\neg b,W)\models(\mathit{true},W_0).
\]
The induction hypothesis and \RuleRef{Conseq} give the two premises of \RuleRef{If}, hence
\[
 \frac{
 \vdash\{(b,W)\}\ L_1\ \{\Delta\}
 \qquad
 \vdash\{(\neg b,W)\}\ L_0\ \{\Delta\}
 }{\vdash\{(\mathit{true},W)\}\ L\ \{\Delta\}}.
\]

For the second claim, let $\models\{\Gamma\}\ L\ \{\Delta\}$ with $\Gamma=(\varphi,A)$, and put $\Gamma^\delta=(\varphi\wedge\delta_A,A)$, so that $\Gamma\equiv_V\Gamma^\delta$ by~\eqref{eq:app-comp-bracket} and $\sigma(A)$ is well-defined in every state satisfying $\varphi\wedge\delta_A$.
By~\eqref{eq:app-local-validity}, $V_{\Gamma^\delta}=V_\Gamma\le V_{\mathit{wlp}(L,\Delta)}$ pointwise, so $\Gamma^\delta\models\mathit{wlp}(L,\Delta)$ by Lemma~\ref{lem:app-comp-ent}.
\RuleRef{Conseq} with the first claim gives $\vdash\{\Gamma^\delta\}\ L\ \{\Delta\}$, and \RuleRef{Assert-Eq} gives $\vdash\{\Gamma\}\ L\ \{\Delta\}$.
\end{proof}

\begin{proof}[Proof of Theorem~\ref{thm:completeness}]
Let $P$ be well formed with compatible branches, and let $\Gamma=(\varphi,A)$ and $\Delta=(\psi,B)$, with $P$, $\Gamma$, and $\Delta$ over a fixed finite set of registers.
Assume $\models\{\Gamma\}\ P\ \{\Delta\}$.
Let $\Theta=\mathit{Inv}(P,\Delta)=(\mathit{true},C)$.
By condition~\ref{exp:inv}, whose right-hand side is independent of the computation by Lemma~\ref{lem:compatible}, for every $\tau$ and every $\eta$,
\begin{equation}\label{eq:app-comp-inv}
 V_\Theta(\tau,\eta)=\mathit{Post}_\Delta(\pi)+\mathit{NT}(\pi)
 \qquad\text{for every computation $\pi$ from }(\tau,\eta).
\end{equation}
We use the following fact about computations.

\emph{Fact.}
Execute $L_{\mathit{init}}$, or an enabled rendezvous $d$ followed by $L_{i,a}$ and $L_{j,b}$, on every occurrence from a configuration $o$.
This gives a finite execution tree with leaf ensemble $\mathbb E=\{|(\tau_r,\eta_r)|\,r\in J|\}$.
For each leaf $r$ choose a computation $\pi_r=(\mathcal G^{(r)}_j)_{j\ge0}$ from $(\tau_r,\eta_r)$.
Graft its execution tree at leaf $r$ and advance every enabled occurrence once per round.
This defines a computation $\pi=(\mathcal G_n)_{n\ge0}$ because the scheduler chooses independently at every occurrence.
If $h_r$ is the depth of leaf $r$ in the finite prefix and $H=\max(\{0\}\cup\{h_r\mid r\in J\})$, then
\begin{equation}\label{eq:app-comp-compose-rounds}
 \mathcal G_n=\biguplus_{r\in J}\mathcal G^{(r)}_{n-h_r}
 \qquad(n\ge H).
\end{equation}
Taking terminated parts and their limits gives
\begin{equation}\label{eq:app-comp-compose}
\begin{aligned}
 \mathit{Post}_\Delta(\pi)
 &=\lim_{n\to\infty}\sum_{r\in J}
 \mathit{Post}_\Delta\bigl(\mathit{term}(\mathcal G^{(r)}_{n-h_r})\bigr)
 =\sum_{r\in J}\mathit{Post}_\Delta(\pi_r),\\
 \mathit{NT}(\pi)
 &=\sum_{r\in J}\left(\tr(\eta_r)-\lim_{j\to\infty}
 \tr\bigl(\mathit{term}(\mathcal G^{(r)}_j)\bigr)\right)
 =\sum_{r\in J}\mathit{NT}(\pi_r).
\end{aligned}
\end{equation}
Here $J$ is finite and the prefix preserves trace, so the limits commute with the sums and $\sum_{r\in J}\tr(\eta_r)$ is the input trace.
We also write $\pi_{\tau_r,\eta_r}$ for the chosen computation at leaf $r$, retaining multiplicity when cq-states coincide.

\emph{Initialization premise.}
We show $\models\{\Gamma\}\ L_{\mathit{init}}\ \{\Theta\}$.
Fix $(\sigma,\rho)$ with $\sigma\models\varphi$ and $\sigma(A)$ well-defined, and let $\mathbb E_{\mathit{init}}=\llbracket L_{\mathit{init}}\rrbracket(\sigma,\rho)$.
Let $\pi$ be the computation of the fact above from $(P,(\sigma,\rho))$ for $\mathbb E_{\mathit{init}}$.
The validity of $\{\Gamma\}\ P\ \{\Delta\}$, \eqref{eq:app-comp-compose}, and~\eqref{eq:app-comp-inv} give
\[
\begin{aligned}
 \tr(\llbracket A\rrbracket_\sigma\rho)
 &\le\mathit{Post}_\Delta(\pi)+\mathit{NT}(\pi)\\
 &=\sum_{(\tau,\eta)\in\mathbb E_{\mathit{init}}}\bigl(\mathit{Post}_\Delta(\pi_{\tau,\eta})+\mathit{NT}(\pi_{\tau,\eta})\bigr)\\
 &=\sum_{(\tau,\eta)\in\mathbb E_{\mathit{init}}}V_\Theta(\tau,\eta)
 =\mathit{Post}_\Theta(\mathbb E_{\mathit{init}}),
\end{aligned}
\]
which is~\eqref{eq:app-local-validity} for $\{\Gamma\}\ L_{\mathit{init}}\ \{\Theta\}$.

\emph{Communication premises.}
Fix a matching pair $d=(i,a,j,b)$ with $i<j$.
We show $\models\{(\mathit{true}\wedge g_d,C)\}\ B_d\ \{\Theta\}$.
Fix $(\tau,\eta)$ with $\tau\models g_d$, and let $\mathbb E=\llbracket B_d\rrbracket(\tau,\eta)$.
The pair $d$ is enabled at $(\tau,\eta)$ since $\tau\models g_d$.
Let $\pi$ be the computation of the fact above from $(\tau,\eta)$ for $\mathbb E$, which fires $d$ first.
Then~\eqref{eq:app-comp-inv} at $(\tau,\eta)$, \eqref{eq:app-comp-compose}, and~\eqref{eq:app-comp-inv} at each $(\tau',\eta')$ give
\[
\begin{aligned}
 V_{(\mathit{true}\wedge g_d,C)}(\tau,\eta)
 &=V_\Theta(\tau,\eta)
 =\mathit{Post}_\Delta(\pi)+\mathit{NT}(\pi)\\
 &=\sum_{(\tau',\eta')\in\mathbb E}\bigl(\mathit{Post}_\Delta(\pi_{\tau',\eta'})+\mathit{NT}(\pi_{\tau',\eta'})\bigr)\\
 &=\sum_{(\tau',\eta')\in\mathbb E}V_\Theta(\tau',\eta')=\mathit{Post}_\Theta(\mathbb E).
\end{aligned}
\]

\emph{Derivation.}
$L_{\mathit{init}}$ and every $B_d$ are sequential quantum programs, so their valid triples are derivable by Lemma~\ref{lem:app-comp-local}.
Applying \RuleRef{Distributed} gives
\[
 \frac{
 \begin{gathered}
 \vdash\{\Gamma\}\ L_{\mathit{init}}\ \{\Theta\}\\
 \vdash\{(\mathit{true}\wedge g_d,C)\}\ B_d\ \{\Theta\}
 \quad\text{for every matching pair }d
 \end{gathered}
 }{\vdash\{\Gamma\}\ P\ \{(\mathit{true}\wedge\mathit{TERM},C)\}}.
\]
Let $\tau\models\mathit{TERM}$.
From $(\tau,\eta)$ the only enabled actions are loop exits, which change no cq-state.
Every computation therefore terminates within $N$ rounds with the single terminated occurrence $(\downarrow,(\tau,\eta))$.
Equation~\eqref{eq:app-comp-inv} gives
\[
\begin{gathered}
 \tr(\llbracket C\rrbracket_\tau\eta)=V_\Delta(\tau,\eta)
 \quad\text{for every }\eta,\\[0.4em]
 \llbracket C\rrbracket_\tau=
 \begin{cases}
 \llbracket B\rrbracket_\tau,&\tau\models\psi\text{ and }\tau(B)\text{ well-defined},\\
 0,&\text{otherwise}.
 \end{cases}
\end{gathered}
\]
The operator equality follows by testing the expectation equality on rank-one states.
Put $\Lambda=(\mathit{true}\wedge\mathit{TERM},C)$ and $\Lambda_\Delta=(\mathit{TERM}\wedge\psi,B)$.
The preceding equality and the zero values outside $\mathit{TERM}$ imply
\[
 \Lambda\equiv_V\Lambda_\Delta,
 \qquad \Lambda_\Delta\models\Delta.
\]
The required derivation is completed by \RuleRef{Assert-Eq} and \RuleRef{Conseq},
\[
 \frac{
 \displaystyle\frac{
 \vdash\{\Gamma\}\ P\ \{\Lambda\}
 \qquad\Lambda\equiv_V\Lambda_\Delta
 }{\vdash\{\Gamma\}\ P\ \{\Lambda_\Delta\}}
 \qquad\Lambda_\Delta\models\Delta
 }{\vdash\{\Gamma\}\ P\ \{\Delta\}}.
\]
\end{proof}

\section{Proofs for the Case Studies}
\label{app:case-study}

This appendix proves the premises of \RuleRef{Distributed-tot} for the programs of Figures~\ref{fig:language-teleport}, \ref{fig:swap-overview}, and~\ref{fig:distill-overview}, and the output bounds of distillation.
In bound functions a Boolean flag counts as $1$ when true and $0$ when false.
The attempt counters $k_A,k_B$ of distillation range over $\mathbb N$, and its outcomes $m_A,m_B$ range over $\{0,1\}$.
In the displayed derivations, assertions are interleaved with commands, and each assertion follows from the one before it by the rule named on the right.
Consecutive steps are composed by \RuleRef{Seq}.
A step labeled by a rule may also strengthen its precondition by a valid entailment, that is, by \RuleRef{Conseq}.

\subsection{Teleportation}
\label{app:case-study:teleport}

Let $U=H[A_1]\,\mathit{CNOT}[A_1,A_2]$.
The input vector obeys
\[
U\bigl(\ket\psi_{A_1}\ket{\Phi^+}_{A_2B}\bigr)
=\frac12\sum_{u,v\in\{0,1\}}\ket{uv}_{A_1A_2}\,X^vZ^u\ket\psi_B.
\]
Let
\[
\Pi\triangleq\sum_{u,v\in\{0,1\}}\ket{uv}_{A_1A_2}\,X^vZ^u\ket\psi_B.
\]
It is a sum of mutually orthogonal projectors, so $0\le \Pi\le I$.
The unit vector $U(\ket\psi_{A_1}\ket{\Phi^+}_{A_2B})$ lies in the range of $\Pi$, so
\begin{equation}\label{eq:app-tele-R}
\ket\psi_{A_1}\ket{\Phi^+}_{A_2B}\ \le\ U^\dagger \Pi U.
\end{equation}

\paragraph{Invariant.}
The invariant of Figure~\ref{fig:teleport-proof} is $(\mathit{Sync},\mathit{Tele}(p_B,m_1,m_2)[B])$, where
\begin{flalign*}
&\begin{array}{@{}l@{}}
\mathit{Sync}\equiv m_1,m_2\in\{0,1\}\wedge p_A=p_B\in\{0,1\}\wedge d_{Az}=d_{Bz}\wedge d_{Ax}=d_{Bx}\\
{}\wedge\bigl(p_B=1\leftrightarrow(d_{Bz}\wedge d_{Bx})\bigr)\wedge(d_{Bz}\Rightarrow i=m_1)\wedge(d_{Bx}\Rightarrow j=m_2),\\
\mathit{Tele}(p_B,m_1,m_2)[B]\equiv X^{(1-p_B)m_2}Z^{(1-p_B)m_1}\ket\psi_B.
\end{array}&&
\end{flalign*}
Write $C$ for $\mathit{Tele}(p_B,m_1,m_2)[B]$.
$\mathit{Sync}$ holds after initialization and after each matching communication with both branch bodies, which may break it temporarily.

\paragraph{Initialization.}
Let $L_{\mathit{init}}$ be the sequential composition of Alice's and Bob's initializations in Figure~\ref{fig:language-teleport}.
We prove
\begin{equation}\label{eq:app-tele-init}
 \vdash\{(\mathit{true},\ket\psi_{A_1}\ket{\Phi^+}_{A_2B})\}\ L_{\mathit{init}}\ \{(\mathit{Sync},C)\}.
\end{equation}
The two measurements are handled outcome by outcome.
For $u,v\in\{0,1\}$ the following derivation holds.
\begin{equation}\label{eq:app-tele-meas}
\begin{array}{@{}l@{\qquad}l@{}}
 \{(\mathit{true},\ \ket{uv}_{A_1A_2}X^vZ^u\ket\psi_B)\}\\
 \quad m_1:=M[A_1];\\
 \{(m_1=u,\ \ket v_{A_2}X^vZ^u\ket\psi_B)\} & \RuleRef{Meas},\ \RuleRef{Aux-Subst}\\
 \quad m_2:=M[A_2]\\
 \{(m_1=u\wedge m_2=v,\ X^vZ^u\ket\psi_B)\} & \RuleRef{Meas},\ \RuleRef{Aux-Subst}\\
 \models\ \{(m_1=u\wedge m_2=v,\ X^{m_2}Z^{m_1}\ket\psi_B)\} & \RuleRef{Conseq}
\end{array}
\end{equation}
In the first step \RuleRef{Meas} with a fresh $y$ gives the precondition $(\mathit{true},F_M(y)[A_1](\ket v_{A_2}X^vZ^u\ket\psi_B))$, and \RuleRef{Aux-Subst}, replacing $y$ by $u$, turns it into $(\mathit{true},\ket u_{A_1}\ket v_{A_2}X^vZ^u\ket\psi_B)$.
The second step is the same with $m_1=u$ carried in the classical part.
The four classical postconditions are mutually exclusive, all four share the quantum postcondition $X^{m_2}Z^{m_1}\ket\psi_B$, and the preconditions sum to $\Pi\le I$, so \RuleRef{Branch-Accum} and \RuleRef{Conseq} give
\begin{equation}\label{eq:app-tele-accum}
 \vdash\{(\mathit{true},\Pi)\}\ m_1:=M[A_1];m_2:=M[A_2]\ \{(m_1,m_2\in\{0,1\},\ X^{m_2}Z^{m_1}\ket\psi_B)\}.
\end{equation}
Equation~\eqref{eq:app-tele-init} is derived as follows.
\begin{equation}\label{eq:app-tele-ctl}
\begin{array}{@{}l@{\qquad}l@{}}
 \{(\mathit{true},\ \ket\psi_{A_1}\ket{\Phi^+}_{A_2B})\}\ \models\ \{(\mathit{true},\ U^\dagger\Pi U)\} & \RuleRef{Conseq},\ \eqref{eq:app-tele-R}\\
 \quad \mathit{CNOT}[A_1,A_2];\\
 \{(\mathit{true},\ H_{A_1}\Pi H_{A_1})\} & \RuleRef{Unitary}\\
 \quad H[A_1];\\
 \{(\mathit{true},\ \Pi)\} & \RuleRef{Unitary}\\
 \quad m_1:=M[A_1];\ m_2:=M[A_2];\\
 \{(m_1,m_2\in\{0,1\},\ X^{m_2}Z^{m_1}\ket\psi_B)\} & \eqref{eq:app-tele-accum}\\
 \quad p_A:=0;\ d_{Az}:=\mathit{false};\ d_{Ax}:=\mathit{false};\ p_B:=0;\ d_{Bz}:=\mathit{false};\ d_{Bx}:=\mathit{false}\\
 \{\left(\begin{gathered}m_1,m_2\in\{0,1\}\wedge p_A=p_B=0\\{}\wedge\neg d_{Az}\wedge\neg d_{Ax}\wedge\neg d_{Bz}\wedge\neg d_{Bx}\end{gathered},\ X^{m_2}Z^{m_1}\ket\psi_B\right)\} & \RuleRef{Assign},\ \RuleRef{Seq}\\
 \models\ \{(\mathit{Sync},C)\} & \RuleRef{Conseq}
\end{array}
\end{equation}
Since $U=H[A_1]\,\mathit{CNOT}[A_1,A_2]$, the two \RuleRef{Unitary} steps give the precondition $U^\dagger\Pi U$.
The last step holds because $p_A=p_B=0$ and $\neg d_{Az},\neg d_{Ax},\neg d_{Bz},\neg d_{Bx}$ imply $\mathit{Sync}$, and $C$ is $X^{m_2}Z^{m_1}\ket\psi_B$ where $p_B=0$.

\paragraph{Matching communication bodies.}
Write $L^A_z$ and $L^B_z$ for the bodies of Alice's and Bob's $c_z$ branches, $g_z\equiv p_A=0\wedge\neg d_{Az}\wedge p_B=0\wedge\neg d_{Bz}$, and
\begin{equation}\label{eq:app-tele-corr-def}
 \mathit{Corr}\ \equiv\ \mathbf{if}\ j=1\ \mathbf{then}\ X[B]\ \mathbf{else}\ \mathbf{skip}\ \mathbf{fi};\
 \mathbf{if}\ i=1\ \mathbf{then}\ Z[B]\ \mathbf{else}\ \mathbf{skip}\ \mathbf{fi}.
\end{equation}
We prove the communication premise of \RuleRef{Distributed-tot} for the pair $c_z$,
\begin{equation}\label{eq:app-tele-body}
 \vdash\{(\mathit{Sync}\wedge g_z,\ C)\}\ i:=m_1;\ L^A_z;\ L^B_z\ \{(\mathit{Sync},C)\}.
\end{equation}
For Alice's part we derive
\begin{equation}\label{eq:app-tele-alice}
\begin{gathered}
 \vdash\{(\mathit{Sync}\wedge g_z,C)\}\\[2pt]
 i:=m_1;\ L^A_z\\[2pt]
 \left\{\left(\begin{gathered}
 m_1,m_2,p_A\in\{0,1\}\wedge p_B=0\wedge d_{Az}\wedge\neg d_{Bz}\\
 {}\wedge d_{Ax}=d_{Bx}\wedge(p_A=1\leftrightarrow d_{Ax})\\
 {}\wedge i=m_1\wedge(d_{Bx}\Rightarrow j=m_2)
 \end{gathered},\ X^{m_2}Z^{m_1}\ket\psi_B\right)\right\}.
\end{gathered}
\end{equation}
The guard and $\mathit{Sync}$ give $p_A=p_B=0$ and $\neg d_{Az}\wedge\neg d_{Bz}$.
The assignment $i:=m_1$ establishes the received value.
The assignment $d_{Az}:=\mathit{true}$ establishes Alice's send flag.
The conditional then sets $p_A$ to $1$ if $d_{Ax}$ holds and otherwise leaves it at $0$.
Both branches preserve the displayed receive equations and leave the quantum component unchanged.
Thus \RuleRef{Assign}, \RuleRef{If}, \RuleRef{Skip}, \RuleRef{Seq}, and \RuleRef{Conseq} give~\eqref{eq:app-tele-alice}.

For Bob's part we derive
\begin{equation}\label{eq:app-tele-bob}
\begin{gathered}
 \vdash\left\{\left(\begin{gathered}
 m_1,m_2,p_A\in\{0,1\}\wedge p_B=0\wedge d_{Az}\wedge\neg d_{Bz}\\
 {}\wedge d_{Ax}=d_{Bx}\wedge(p_A=1\leftrightarrow d_{Ax})\\
 {}\wedge i=m_1\wedge(d_{Bx}\Rightarrow j=m_2)
 \end{gathered},\ X^{m_2}Z^{m_1}\ket\psi_B\right)\right\}\\[2pt]
 L^B_z\\[2pt]
 \{(\mathit{Sync},C)\}.
\end{gathered}
\end{equation}
Bob first sets $d_{Bz}:=\mathit{true}$, restoring $d_{Az}=d_{Bz}$.
If $d_{Bx}$ is false, then $d_{Ax}$ is false and $p_A=p_B=0$.
His conditional skips, and the displayed facts imply $\mathit{Sync}$ with $C=X^{m_2}Z^{m_1}\ket\psi_B$.
If $d_{Bx}$ is true, then $d_{Ax}$ is true, $p_A=1$, and $i=m_1\wedge j=m_2$.
The corrections satisfy
\begin{equation}\label{eq:app-tele-corr}
\begin{array}{@{}l@{\qquad}l@{}}
 \{(m_1,m_2\in\{0,1\}\wedge i=m_1\wedge j=m_2,\ X^{m_2}Z^{m_1}\ket\psi_B)\}\\
 \quad \mathbf{if}\ j=1\ \mathbf{then}\ X[B]\ \mathbf{else}\ \mathbf{skip}\ \mathbf{fi};\\
 \{(m_1,m_2\in\{0,1\}\wedge i=m_1\wedge j=m_2,\ Z^{m_1}\ket\psi_B)\} & \RuleRef{If}\\
 \quad \mathbf{if}\ i=1\ \mathbf{then}\ Z[B]\ \mathbf{else}\ \mathbf{skip}\ \mathbf{fi}\\
 \{(m_1,m_2\in\{0,1\}\wedge i=m_1\wedge j=m_2,\ \ket\psi_B)\} & \RuleRef{If}
\end{array}
\end{equation}
In the first conditional, $j=m_2=1$ gives the \RuleRef{Unitary} step $X_BX_B=I$.
For $j=m_2=0$ it is \RuleRef{Skip}.
The second conditional uses $i=m_1$ and $Z_BZ_B=I$ in the same way.
These commands change none of the classical facts, so the same derivation carries the flag and completion conditions from~\eqref{eq:app-tele-bob}.
The final assignment $p_B:=1$ restores $p_B=1\leftrightarrow(d_{Bz}\wedge d_{Bx})$ and makes $C=\ket\psi_B$.
The rules \RuleRef{Assign}, \RuleRef{Unitary}, \RuleRef{Skip}, \RuleRef{If}, \RuleRef{Seq}, and \RuleRef{Conseq} therefore establish~\eqref{eq:app-tele-bob}.
Composing~\eqref{eq:app-tele-alice} and~\eqref{eq:app-tele-bob} by \RuleRef{Seq} gives~\eqref{eq:app-tele-body}.

The communication premise for $c_x$,
\[
 \vdash\{(\mathit{Sync}\wedge g_x,\ C)\}\ j:=m_2;\ L^A_x;\ L^B_x\ \{(\mathit{Sync},C)\},
\]
follows by exchanging $(z,i,m_1,d_{Az},d_{Bz})$ and $(x,j,m_2,d_{Ax},d_{Bx})$ in the classical conditions above.
Bob still applies $\mathit{Corr}$ in its original order, and the received values again satisfy $i=m_1\wedge j=m_2$ when both corrections execute.

\paragraph{Exit.}
Here $\mathit{TERM}\equiv\bigwedge_{s\in\{z,x\}}\neg(p_A=0\wedge\neg d_{As})\wedge\neg(p_B=0\wedge\neg d_{Bs})$.
If $\mathit{Sync}\wedge\mathit{TERM}$ and $p_B=0$, then $\neg(d_{Bz}\wedge d_{Bx})$ by $\mathit{Sync}$, so one guard $p_B=0\wedge\neg d_{Bs}$ holds, contradicting $\mathit{TERM}$.
Hence $p_B=1$ and
\begin{equation}\label{eq:app-tele-exit}
 (\mathit{Sync}\wedge\mathit{TERM},C)\models(\mathit{true},\ket\psi_B).
\end{equation}

\paragraph{Termination.}
Let $t\equiv2-d_{Az}-d_{Ax}$.
Under $\mathit{Sync}$, $t\ge0$.
$\neg g_z\wedge\neg g_x$ is $(p_A\ne0\vee d_{Az})\wedge(p_A\ne0\vee d_{Ax})$ under $\mathit{Sync}$, which with $p_A=p_B$ and $d_{As}=d_{Bs}$ is $\mathit{TERM}$.
For a fresh integer variable $\xi$ and the pair $c_z$ we prove
\begin{equation}\label{eq:app-tele-rank}
 \vdash\{(\mathit{Sync}\wedge g_z\wedge t=\xi,\ I)\}\ i:=m_1;\ L^A_z;\ L^B_z\ \{(t<\xi,\ I)\}
\end{equation}
by the derivation
\[
\begin{array}{@{}l@{\qquad}l@{}}
 \{(\mathit{Sync}\wedge g_z\wedge t=\xi,\ I)\}\ \models\ \{(\xi=2-d_{Ax},\ I)\} & \RuleRef{Conseq}\\
 \quad i:=m_1;\\
 \{(\xi=2-d_{Ax},\ I)\} & \RuleRef{Assign}\\
 \quad d_{Az}:=\mathit{true};\\
 \{(t<\xi,\ I)\} & \RuleRef{Assign}\\
 \quad \mathbf{if}\ d_{Az}\wedge d_{Ax}\ \mathbf{then}\ \mathbf{skip};p_A:=1\ \mathbf{else}\ \mathbf{skip}\ \mathbf{fi};\\
 \{(t<\xi,\ I)\} & \RuleRef{If}\\
 \quad d_{Bz}:=\mathit{true};\\
 \{(t<\xi,\ I)\} & \RuleRef{Assign}\\
 \quad \mathbf{if}\ d_{Bz}\wedge d_{Bx}\ \mathbf{then}\ \mathit{Corr};p_B:=1\ \mathbf{else}\ \mathbf{skip}\ \mathbf{fi}\\
 \{(t<\xi,\ I)\} & \RuleRef{If}
\end{array}
\]
The first step uses $\neg d_{Az}$ under $g_z$, and the step for $d_{Az}:=\mathit{true}$ uses $(t<\xi)[\mathit{true}/d_{Az}]\equiv1-d_{Ax}<\xi$, which $\xi=2-d_{Ax}$ implies.
The two conditionals change neither $d_{Az}$ nor $d_{Ax}$, and their unitaries map $I$ to $X^\dagger IX=Z^\dagger IZ=I$, so each of their branches preserves $(t<\xi,I)$ by \RuleRef{Skip}, \RuleRef{Unitary}, \RuleRef{Assign}, \RuleRef{If}, \RuleRef{Seq}, and \RuleRef{Conseq}.
The premise for $c_x$ follows in the same way with $x$ and $z$ exchanged.

\paragraph{Conclusion.}
\RuleRef{Distributed-tot} with~\eqref{eq:app-tele-init}, \eqref{eq:app-tele-body}, \eqref{eq:app-tele-rank}, and their $c_x$ counterparts, together with $\mathit{Sync}\to t\ge0$ and the deadlock condition shown under Termination, gives
\[
\vdash_{\mathit{tot}}\{(\mathit{true},\ket\psi_{A_1}\ket{\Phi^+}_{A_2B})\}\ \mathit{TeleProgram}\ \{(\mathit{Sync}\wedge\mathit{TERM},C)\}.
\]
\RuleRef{Conseq} with~\eqref{eq:app-tele-exit} gives Theorem~\ref{thm:teleport}.
This is the derivation of Figure~\ref{fig:teleport-proof}.

\subsection{Entanglement Swapping}
\label{app:case-study:swap}

\begin{figure}[!tp]
\centering
\includegraphics[page=2,trim=0in 5.72in 0in 0.02in,clip,width=0.98\linewidth,height=0.90\textheight,keepaspectratio]{locqhl_all_examples_proof_figures.pdf}
\caption{Derivation for entanglement swapping.}
\Description{The classical part Sync of the invariant tracks the completion flags. The quantum part Swap records the two pending corrections and yields the remote Bell pair at termination.}
\label{fig:swap-proof}
\end{figure}

Charlie's Bell operation $U_C=H[C_A]\mathit{CNOT}[C_A,C_B]$ satisfies
\[
U_C\bigl(\ket{\Phi^+}_{AC_A}\ket{\Phi^+}_{BC_B}\bigr)
=\frac12\sum_{u,v\in\{0,1\}}\ket{uv}_{C_AC_B}\,X_B^v Z_A^u\ket{\Phi^+}_{AB}.
\]
Let $\Pi_C\triangleq\sum_{u,v}\ket{uv}_{C_AC_B}X_B^vZ_A^u\ket{\Phi^+}_{AB}$.
As for $\Pi$ in Appendix~\ref{app:case-study:teleport}, it is a sum of mutually orthogonal projectors.
The unit vector $U_C(\ket{\Phi^+}_{AC_A}\ket{\Phi^+}_{BC_B})$ lies in its range, so
\begin{equation}\label{eq:app-swap-R}
\ket{\Phi^+}_{AC_A}\ket{\Phi^+}_{BC_B}\ \le\ U_C^\dagger \Pi_C U_C.
\end{equation}

\paragraph{Invariant.}
The invariant of Figure~\ref{fig:swap-proof} is $(\mathit{Sync},\mathit{Swap}(p_A,p_B,m_1,m_2)[AB])$, where
\begin{flalign*}
&\begin{array}{@{}l@{}}
\mathit{Sync}\equiv m_1,m_2,p_A,p_B\in\{0,1\}\wedge(d_{CA}\leftrightarrow p_A=1)\wedge(d_{CB}\leftrightarrow p_B=1)\\
{}\wedge(p_A=1\Rightarrow i=m_1)\wedge(p_B=1\Rightarrow j=m_2),\\
\mathit{Swap}(p_A,p_B,m_1,m_2)[AB]\equiv X_B^{(1-p_B)m_2}Z_A^{(1-p_A)m_1}\ket{\Phi^+}_{AB}.
\end{array}&&
\end{flalign*}

Write $C$ for $\mathit{Swap}(p_A,p_B,m_1,m_2)[AB]$.

\paragraph{Initialization.}
Let $L_{\mathit{init}}$ be the sequential composition of the three initializations of Figure~\ref{fig:swap-overview}.
The derivation is that of~\eqref{eq:app-tele-meas} to~\eqref{eq:app-tele-ctl} with $U_C$, $\Pi_C$, \eqref{eq:app-swap-R}, and the registers $C_A,C_B$.
It ends with the assignments $d_{CA}:=\mathit{false};d_{CB}:=\mathit{false};p_A:=0;p_B:=0$ and gives
\begin{equation}\label{eq:app-swap-init}
 \vdash\{(\mathit{true},\ket{\Phi^+}_{AC_A}\ket{\Phi^+}_{BC_B})\}\ L_{\mathit{init}}\ \{(\mathit{Sync},C)\},
\end{equation}
where the final \RuleRef{Conseq} uses $C=X_B^{m_2}Z_A^{m_1}\ket{\Phi^+}_{AB}$ at $p_A=p_B=0$.

\paragraph{Matching communication bodies.}
The matching pairs are $c_A$ (Charlie's first branch with Alice's branch) and $c_B$ (Charlie's second branch with Bob's branch), with guards $g_A\equiv\neg d_{CA}\wedge p_A=0$ and $g_B\equiv\neg d_{CB}\wedge p_B=0$.
For classical formulas $\varphi_1,\varphi_2$ with $\varphi_1\to m_1\in\{0,1\}\wedge i=m_1$ and $\varphi_2\to m_2\in\{0,1\}\wedge j=m_2$, \RuleRef{If}, \RuleRef{Unitary}, \RuleRef{Skip}, and \RuleRef{Conseq} give
\begin{equation}\label{eq:app-swap-corr}
\begin{aligned}
 &\vdash\{(\varphi_1,\ X_B^{(1-p_B)m_2}Z_A^{m_1}\ket{\Phi^+}_{AB})\}\ \mathbf{if}\ i=1\ \mathbf{then}\ Z[A]\ \mathbf{else}\ \mathbf{skip}\ \mathbf{fi}\ \{(\varphi_1,\ X_B^{(1-p_B)m_2}\ket{\Phi^+}_{AB})\},\\
 &\vdash\{(\varphi_2,\ X_B^{m_2}Z_A^{(1-p_A)m_1}\ket{\Phi^+}_{AB})\}\ \mathbf{if}\ j=1\ \mathbf{then}\ X[B]\ \mathbf{else}\ \mathbf{skip}\ \mathbf{fi}\ \{(\varphi_2,\ Z_A^{(1-p_A)m_1}\ket{\Phi^+}_{AB})\},
\end{aligned}
\end{equation}
where in the then-branch $\varphi_1$ gives $m_1=1$ and $Z_AZ_A=I$, and in the else-branch it gives $m_1=0$.
Likewise for $\varphi_2$.
The two communication premises of \RuleRef{Distributed-tot} are
\begin{equation}\label{eq:app-swap-bodies}
\begin{aligned}
 &\vdash\{(\mathit{Sync}\wedge g_A,C)\}\ i:=m_1;\ d_{CA}:=\mathit{true};\ \mathbf{if}\ i=1\ \mathbf{then}\ Z[A]\ \mathbf{else}\ \mathbf{skip}\ \mathbf{fi};\ p_A:=1\ \{(\mathit{Sync},C)\},\\
 &\vdash\{(\mathit{Sync}\wedge g_B,C)\}\ j:=m_2;\ d_{CB}:=\mathit{true};\ \mathbf{if}\ j=1\ \mathbf{then}\ X[B]\ \mathbf{else}\ \mathbf{skip}\ \mathbf{fi};\ p_B:=1\ \{(\mathit{Sync},C)\}.
\end{aligned}
\end{equation}
The first premise is derived as follows.
\begin{equation}\label{eq:app-swap-outline}
\begin{array}{@{}l@{\quad}l@{}}
 \{(\mathit{Sync}\wedge g_A,\ C)\}\ \models\ \{(\mathit{Sync}\wedge g_A,\ X_B^{(1-p_B)m_2}Z_A^{m_1}\ket{\Phi^+}_{AB})\} & \RuleRef{Conseq}\\
 \quad i:=m_1;\ d_{CA}:=\mathit{true};\\
 \{(\begin{gathered}m_1,m_2,p_B\in\{0,1\}\wedge p_A=0\wedge d_{CA}\wedge i=m_1\\{}\wedge(d_{CB}\leftrightarrow p_B=1)\wedge(p_B=1\Rightarrow j=m_2)\end{gathered},\ X_B^{(1-p_B)m_2}Z_A^{m_1}\ket{\Phi^+}_{AB})\} & \RuleRef{Assign}\\
 \quad \mathbf{if}\ i=1\ \mathbf{then}\ Z[A]\ \mathbf{else}\ \mathbf{skip}\ \mathbf{fi};\\
 \{(\begin{gathered}m_1,m_2,p_B\in\{0,1\}\wedge p_A=0\wedge d_{CA}\wedge i=m_1\\{}\wedge(d_{CB}\leftrightarrow p_B=1)\wedge(p_B=1\Rightarrow j=m_2)\end{gathered},\ X_B^{(1-p_B)m_2}\ket{\Phi^+}_{AB})\} & \eqref{eq:app-swap-corr}\\
 \quad p_A:=1\\
 \{(\mathit{Sync},\ C)\} & \RuleRef{Assign},\ \RuleRef{Conseq}
\end{array}
\end{equation}
The first step holds because $p_A=0$ under $g_A$.
The conditional uses~\eqref{eq:app-swap-corr} with $\varphi_1$ the displayed classical assertion.
The last assignment restores $d_{CA}\leftrightarrow p_A=1$.
The received value $i=m_1$ and the unchanged conditions for Bob give the other conjuncts of $\mathit{Sync}$.
At $p_A=1$, $C=X_B^{(1-p_B)m_2}\ket{\Phi^+}_{AB}$.
\RuleRef{Seq} over these steps gives the triple.
The second is symmetric with $B$, $X$, $j$, $m_2$, $p_B$, $d_{CB}$.

\paragraph{Exit.}
$\mathit{TERM}\equiv d_{CA}\wedge d_{CB}\wedge p_A\ne0\wedge p_B\ne0$, so under $\mathit{Sync}\wedge\mathit{TERM}$ both exponents in $C$ vanish and
\begin{equation}\label{eq:app-swap-exit}
 (\mathit{Sync}\wedge\mathit{TERM},C)\models(\mathit{true},\ket{\Phi^+}_{AB}).
\end{equation}

\paragraph{Termination.}
Let $t\equiv2-d_{CA}-d_{CB}$.
Under $\mathit{Sync}$, $t\ge0$, and $\neg g_A\wedge\neg g_B$ is $d_{CA}\wedge d_{CB}$, which is $\mathit{TERM}$ by $d_{CA}\leftrightarrow p_A=1$ and $d_{CB}\leftrightarrow p_B=1$.
Each body of~\eqref{eq:app-swap-bodies} sets the flag that is false under its guard and changes no other variable of $t$, so \RuleRef{Assign}, \RuleRef{If}, \RuleRef{Unitary}, \RuleRef{Skip}, \RuleRef{Seq}, and \RuleRef{Conseq} give
\begin{equation}\label{eq:app-swap-rank}
 \vdash\{(\mathit{Sync}\wedge g_A\wedge t=\xi,\ I)\}\ i:=m_1;\ d_{CA}:=\mathit{true};\ \mathbf{if}\ i=1\ \mathbf{then}\ Z[A]\ \mathbf{else}\ \mathbf{skip}\ \mathbf{fi};\ p_A:=1\ \{(t<\xi,\ I)\}
\end{equation}
and its counterpart for $c_B$.

\paragraph{Conclusion.}
\RuleRef{Distributed-tot} with~\eqref{eq:app-swap-init}, \eqref{eq:app-swap-bodies}, and~\eqref{eq:app-swap-rank}, followed by \RuleRef{Conseq} with~\eqref{eq:app-swap-exit}, gives Theorem~\ref{thm:swap}.
This is the derivation of Figure~\ref{fig:swap-proof}.

\subsection{Entanglement Distillation}
\label{app:case-study:distill}

We use the program $\mathit{DistillProgram}$ of Figure~\ref{fig:distill-overview} and the notation of Section~\ref{subsec:distill}.
With the theorem's proof parameter $n$, write
\[
c_k=(a_c[k],b_c[k]),\qquad t_k=(a_t[k],b_t[k]),\qquad
\mathit{Pass}_{>k}=\sum_{\ell=k+1}^{n-1}\Bigl(\bigotimes_{j=k+1}^{\ell-1}\mathit{Rej}_j\Bigr)\otimes\mathit{Pass}_\ell,
\]
so that $E_n^{\mathit{pass}}=\mathit{Pass}_0+\mathit{Rej}_0\otimes\mathit{Pass}_{>0}$ and $\mathit{Pass}_{>k}=0$ for $k\ge n-1$.
The summands of $\mathit{Pass}_{>k}$ are mutually orthogonal projectors, because $\mathit{Pass}_\ell$ and $\mathit{Rej}_\ell$ are orthogonal projectors on attempt $\ell$.
Hence $0\le\mathit{Pass}_{>k}\le I$.
For an attempt $k$ and outcomes $u,v\in\{0,1\}$ let
\[
\begin{aligned}
\Pi^A_u(k)&=\mathit{CNOT}[a_c[k],a_t[k]]\,\ket u_{a_t[k]}\,\mathit{CNOT}[a_c[k],a_t[k]]=\textstyle\sum_{i}\ket{i}_{a_c[k]}\ket{i\oplus u}_{a_t[k]},\\
\Pi^B_v(k)&=\mathit{CNOT}[b_c[k],b_t[k]]\,\ket v_{b_t[k]}\,\mathit{CNOT}[b_c[k],b_t[k]]=\textstyle\sum_{j}\ket{j}_{b_c[k]}\ket{j\oplus v}_{b_t[k]},\\
\Pi_{uv}(k)&=\Pi^A_u(k)\otimes\Pi^B_v(k)=U_k\,\ket{uv}_{t_k}\,U_k=\textstyle\sum_{i,j}\ket{ij}_{c_k}\ket{(i\oplus u)(j\oplus v)}_{t_k},
\end{aligned}
\]
where $U_k$ is the bilateral CNOT $\mathit{CNOT}[a_c[k],a_t[k]]\,\mathit{CNOT}[b_c[k],b_t[k]]$ of attempt $k$, and the last equalities hold because each CNOT is self-adjoint and maps $\ket{i}\ket{t}$ to $\ket{i}\ket{t\oplus i}$.
These are the projectors onto the inputs of attempt $k$ on which Alice's test, Bob's test, and the bilateral test produce the outcomes $u$, $v$, and $(u,v)$.
The Kraus operators of these tests on attempt $r$ are
\[
V^A_{r,u}=\ket u\!\bra u_{a_t[r]}\,\mathit{CNOT}[a_c[r],a_t[r]],
\quad
V^B_{r,v}=\ket v\!\bra v_{b_t[r]}\,\mathit{CNOT}[b_c[r],b_t[r]],
\quad
T_{r,uv}=V^A_{r,u}V^B_{r,v},
\]
so $(V^A_{r,u})^\dagger V^A_{r,u}=\Pi^A_u(r)$, $(V^B_{r,v})^\dagger V^B_{r,v}=\Pi^B_v(r)$, and $T_{r,uv}^\dagger T_{r,uv}=\Pi_{uv}(r)$.
In the Bell-product basis the bilateral CNOT acts as $U_r\bigl(\ket{\beta_{xz}}_{c_r}\ket{\beta_{x'z'}}_{t_r}\bigr)=\ket{\beta_{x,z\oplus z'}}_{c_r}\ket{\beta_{x\oplus x',z'}}_{t_r}$.
So the measured target bits agree exactly when $x=x'$, and
\begin{equation}\label{eq:app-distill-kraus-ids}
\sum_u T_{r,uu}^\dagger T_{r,uu}=\mathit{Pass}_r,
\qquad
\sum_{u\ne v}T_{r,uv}^\dagger T_{r,uv}=\mathit{Rej}_r,
\qquad
\sum_u T_{r,uu}^\dagger\,\ket{\beta_{00}}_{c_r}\,T_{r,uu}=\mathit{Good}_r .
\end{equation}

\paragraph{Invariant.}
The invariant of Figure~\ref{fig:distill-proof} is $(\theta,C)$, where
\[
\theta\triangleq\mathit{Sync}\wedge k_A<n\wedge(\mathit{sent}_A\leftrightarrow\mathit{recv}_B)\wedge(\mathit{sent}_B\leftrightarrow\mathit{recv}_A),
\]
$\mathit{Sync}$ is as in Figure~\ref{fig:distill-proof}, and $C$ is defined below.

When $k_A=k_B$, $\mathit{Sync}$ requires $(\mathit{sent}_A\leftrightarrow\mathit{recv}_B)\vee(\mathit{sent}_B\leftrightarrow\mathit{recv}_A)$ and equates each received value with the peer's current outcome.
When $k_A>k_B$, it requires $\neg\mathit{sent}_A\wedge\neg\mathit{recv}_A$, exactly one of $\mathit{sent}_B$ and $\mathit{recv}_B$, and $r_B\ne m_B$, and symmetrically when $k_B>k_A$.
The branch bodies preserve these clauses when they skip, accept, or retry, for either direction and either order of the two bodies.

$\theta$ implies $k_A=k_B$.
If one counter were greater, its two flags would be false and exactly one flag of the peer would be true, which contradicts the two equivalences $\mathit{sent}_A\leftrightarrow\mathit{recv}_B$ and $\mathit{sent}_B\leftrightarrow\mathit{recv}_A$.
With $k_A=k_B$, it gives $\mathit{done}_A\leftrightarrow\mathit{done}_B$, $r_B=m_A$ when $\mathit{sent}_A$ holds, and $r_A=m_B$ when $\mathit{sent}_B$ holds.
Under $\theta$, the $A\to B$ matching guard is equivalent to $\neg\mathit{sent}_A$, and the $B\to A$ guard to $\neg\mathit{sent}_B$.
Indeed, an unset send flag implies that the sender's $\mathit{done}$ flag is false and that the peer's receive flag is unset.
Thus the shorter guarded preconditions in the figure are justified by \RuleRef{Conseq}.
Declare a predicate symbol $\mathit{Distill}$ with classical parameter types $\mathbb N^2\times\{0,1\}^2$ on the ordered registers
\[
\overline q=(a_c[0],b_c[0],a_t[0],b_t[0],\ldots,a_c[n],b_c[n],a_t[n],b_t[n])
\]
of attempts $0,\ldots,n$, interpreted by
\begin{flalign*}
&\mathit{Distill}(k,k',u,v)[\overline q]\equiv
\begin{cases}
I,& k=k'<n\wedge u=v,\\
\mathit{Pass}_{>k},& k=k'<n\wedge u\ne v,\\
\Pi^B_u(k)+\Pi^B_{1-u}(k)\otimes\mathit{Pass}_{>k},& k=k'+1<n,\\
0,&\text{otherwise},
\end{cases}&&
\end{flalign*}and write $C$ for $\mathit{Distill}(k_A,k_B,m_A,m_B)[\overline q]$.
The parameters are Alice's counter, Bob's counter, and their current outcomes.
The first two cases apply at the start of the loops, where both parties have tested the same attempt.
Nothing remains to be checked when the outcomes agree, and the remaining attempts must produce an acceptance when they disagree.
The third case applies when Alice has tested attempt $k$ and Bob has not.
It is the quantum part of the weakest liberal precondition of Bob's retry at a state with $k_A=k$, $k_B=k-1$, and $m_A=u$.
Bob's retry increments $k_B$ and tests attempt $k$.
Bob's test agrees with Alice's on the range of $\Pi^B_u(k)$ and disagrees on the range of $\Pi^B_{1-u}(k)$.
Every case lies between $0$ and $I$, since the two summands of the third case are orthogonal projectors, so $C$ is a quantum predicate.
Attempt $n$ is included in $\overline q$ so that every register touched under the invariant lies in $\overline q$, and no case of $\mathit{Distill}$ acts on it.
A substitution into $C$ replaces its parameters simultaneously.
The projectors of attempt $k$ commute with $\mathit{Distill}(k,k,u,v)[\overline q]$, which acts on attempts $k+1,\ldots,n-1$ or is a multiple of the identity.
For $k\ge1$, Alice's projectors $\Pi^A_u(k)$ commute with $\mathit{Distill}(k,k-1,u,v)[\overline q]$, which acts on Bob's registers of attempt $k$ and on attempts $k+1,\ldots,n-1$.
At every $k\le n$,
\begin{equation}\label{eq:app-distill-accum}
 \sum_{u,v}\Pi_{uv}(k)\,\mathit{Distill}(k,k,u,v)[\overline q]
 =\mathit{Pass}_k+\mathit{Rej}_k\otimes\mathit{Pass}_{>k},
\end{equation}
where the right-hand side is read as $0$ for $k=n$, and at every $1\le k\le n$
\begin{equation}\label{eq:app-distill-accum-alice}
 \sum_{u}\Pi^A_u(k)\,\mathit{Distill}(k,k-1,u,v)[\overline q]
 =\sum_{u,v}\Pi_{uv}(k)\,\mathit{Distill}(k,k,u,v)[\overline q].
\end{equation}
For $k<n$, \eqref{eq:app-distill-accum} follows from the first two identities of~\eqref{eq:app-distill-kraus-ids} and the tensor product over the disjoint attempts $k$ and $k+1,\ldots,n-1$.
Equation~\eqref{eq:app-distill-accum-alice} unfolds the third case of $\mathit{Distill}$ and uses $\Pi^A_u(k)\otimes\Pi^B_v(k)=\Pi_{uv}(k)$.
For $k=n$ every member is $0$.
The right-hand side of~\eqref{eq:app-distill-accum} is $E_n^{\mathit{pass}}$ for $k=0$ and $\mathit{Pass}_{>k-1}$ for $1\le k\le n$.
Each sum is a predicate since its summands are dominated by orthogonal projectors.

\paragraph{Initialization.}
Let
\begin{equation}\label{eq:app-distill-test-def}
 \mathit{Test}\ \equiv\ \mathit{CNOT}[a_c[k_A],a_t[k_A]];m_A:=M[a_t[k_A]];\mathit{CNOT}[b_c[k_B],b_t[k_B]];m_B:=M[b_t[k_B]].
\end{equation}
\RuleRef{Unitary}, \RuleRef{Meas}, \RuleRef{Aux-Subst}, and \RuleRef{Seq} give
\begin{equation}\label{eq:app-distill-outcome}
 \vdash\{(k_A=k_B,\ \Pi_{uv}(k_A)\,\mathit{Distill}(k_A,k_B,u,v)[\overline q])\}\ \mathit{Test}\ \{(k_A=k_B\wedge m_A=u\wedge m_B=v,\ C)\},
\end{equation}
where $\Pi_{uv}(k_A)$ commutes with $\mathit{Distill}(k_A,k_B,u,v)[\overline q]$, and \RuleRef{Conseq} rewrites the postcondition $C[u/m_A,v/m_B]$ to $C$ under $m_A=u\wedge m_B=v$.

The initialization premise is
\begin{equation}\label{eq:app-distill-init}
\begin{gathered}
 \vdash\{(\mathit{true},E_n^{\mathit{pass}})\}\ L_{\mathit{init}}\ \{(\theta,C)\},
\end{gathered}
\end{equation}
where $L_{\mathit{init}}$ is the composition of Alice's and Bob's initializations.
In $L_{\mathit{init}}$ the four commands of $\mathit{Test}$ are interleaved with assignments.
Alice's $\mathit{sent}_A:=\mathit{false};\mathit{recv}_A:=\mathit{false}$ and Bob's $k_B:=0;r_B:=0;\mathit{done}_B:=\mathit{false}$ lie between $m_A:=M[a_t[k_A]]$ and $\mathit{CNOT}[b_c[k_B],b_t[k_B]]$.
For $u,v\in\{0,1\}$ we carry out the derivation of~\eqref{eq:app-distill-outcome} with the assignments at their positions.
Read backwards from the postcondition $(\theta\land k_A=0\wedge m_A=u\wedge m_B=v,\ C)$, its intermediate assertions are the following.
Before Bob's CNOT, $(k_A=k_B=0\wedge m_A=u,\ \Pi^B_v(k_B)\,\mathit{Distill}(k_A,k_B,u,v)[\overline q])$, by \RuleRef{Meas} and \RuleRef{Unitary}.
Before $k_B:=0$, $(k_A=0\wedge m_A=u,\ \Pi^B_v(0)\,\mathit{Distill}(k_A,0,u,v)[\overline q])$, by \RuleRef{Assign}.
Before Alice's CNOT, $(k_A=0,\ (\Pi^A_u(k_A)\otimes\Pi^B_v(0))\,\mathit{Distill}(k_A,0,u,v)[\overline q])$.
Before $k_A:=0$, $(\mathit{true},\ \Pi_{uv}(0)\,\mathit{Distill}(0,0,u,v)[\overline q])$.
Only the conjuncts of the classical parts on which the quantum parts depend are displayed.
The remaining assignments set $k_A,k_B$ to $0$ and all $\mathit{done}$, $\mathit{sent}$, and $\mathit{recv}$ flags to $\mathit{false}$.
These facts imply $\theta\land k_A=0$, independently of the fresh measurement outcomes.
\RuleRef{Seq} gives
\begin{equation}\label{eq:app-distill-init-outcome}
\begin{gathered}
 \vdash\{(\mathit{true},\ \Pi_{uv}(0)\,\mathit{Distill}(0,0,u,v)[\overline q])\}\\[2pt]L_{\mathit{init}}\\[2pt]\{(\theta\land k_A=0\wedge m_A=u\wedge m_B=v,\ C)\}.
\end{gathered}
\end{equation}
The four classical postconditions are mutually exclusive, and the four preconditions sum to $E_n^{\mathit{pass}}$ by~\eqref{eq:app-distill-accum} at $k=0$.
So \RuleRef{Branch-Accum} gives $\vdash\{(\mathit{true},E_n^{\mathit{pass}})\}\ L_{\mathit{init}}\ \{(\theta\land k_A=0,C)\}$.
\RuleRef{Conseq} weakens the postcondition to $(\theta,C)$ and gives~\eqref{eq:app-distill-init}, which is Step~I of Figure~\ref{fig:distill-proof}.

\paragraph{Matching communication bodies.}
For the $A\to B$ rendezvous, $g_{AB}\equiv\neg\mathit{done}_A\wedge\neg\mathit{sent}_A\wedge\neg\mathit{done}_B\wedge\neg\mathit{recv}_B$, the effect is $r_B:=m_A$, and the two bodies are $L^A_!\equiv\mathit{sent}_A:=\mathit{true};\mathit{Body}_A$ and $L^B_?\equiv\mathit{recv}_B:=\mathit{true};\mathit{Body}_B$, where
\[
\mathit{Body}_i\equiv\mathbf{if}\ \mathit{sent}_i\wedge\mathit{recv}_i\ \mathbf{then}\ (\mathbf{if}\ m_i=r_i\ \mathbf{then}\ \mathit{done}_i:=\mathit{true}\ \mathbf{else}\ \mathit{Retry}_i\ \mathbf{fi})\ \mathbf{else}\ \mathbf{skip}\ \mathbf{fi}
\]
and $\mathit{Retry}_i\equiv k_i:=k_i+1;\mathit{CNOT}[i_c[k_i],i_t[k_i]];m_i:=M[i_t[k_i]];\mathit{sent}_i:=\mathit{false};\mathit{recv}_i:=\mathit{false}$ for $i\in\{A,B\}$, with $i_c,i_t$ the arrays $a_c,a_t$ for $i=A$ and $b_c,b_t$ for $i=B$.
We prove
\begin{equation}\label{eq:app-distill-body}
\begin{gathered}
 \vdash\{(\theta\land\neg\mathit{sent}_A,C)\}\\[2pt]r_B:=m_A;\ L^A_{!};\ L^B_{?}\\[2pt]\{(\theta,C)\}
\end{gathered}
\end{equation}
from the derivations of the two triples of Step~II of Figure~\ref{fig:distill-proof}, which separate the cases $\neg\mathit{recv}_A$ and $\mathit{recv}_A$.

For $\neg\mathit{recv}_A$ we derive
\begin{equation}\label{eq:app-distill-first}
\begin{gathered}
 \vdash\{(\theta\land\neg\mathit{sent}_A\land\neg\mathit{recv}_A,C)\}\\[2pt]r_B:=m_A;\ L^A_{!};\ L^B_{?}\\[2pt]\{(\theta\land\mathit{sent}_A\land\neg\mathit{recv}_A,C)\}.
\end{gathered}
\end{equation}
Since $\theta$ gives $\mathit{sent}_B\leftrightarrow\mathit{recv}_A$, the flag $\mathit{sent}_B$ is false.
Hence the tests of both bodies fail, and \RuleRef{If} and \RuleRef{Skip} reduce the program to $r_B:=m_A;\mathit{sent}_A:=\mathit{true};\mathit{recv}_B:=\mathit{true}$, as in Figure~\ref{fig:distill-proof}.
These assignments preserve $\mathit{Sync}$, restore $\mathit{sent}_A\leftrightarrow\mathit{recv}_B$, and change no argument of $C$.
\RuleRef{Assign}, \RuleRef{Seq}, and \RuleRef{Conseq} give~\eqref{eq:app-distill-first}.

For $\mathit{recv}_A$ we derive
\begin{equation}\label{eq:app-distill-second}
\begin{gathered}
 \vdash\{(\theta\land\neg\mathit{sent}_A\land\mathit{recv}_A,C)\}\\[2pt]r_B:=m_A;\ L^A_{!};\ L^B_{?}\\[2pt]\{(\theta,C)\}
\end{gathered}
\end{equation}
by \RuleRef{Seq} through $(\theta',C)$, where
\[
 \theta'\triangleq\mathit{Sync}\wedge k_A<n\wedge\neg\mathit{recv}_B\wedge\bigl((\mathit{sent}_A\wedge\mathit{recv}_A\wedge k_A=k_B)\vee k_A=k_B+1\bigr).
\]
The intermediate assertion $\theta'$ admits two cases after Alice's body.
If the outcomes agree, then $\mathit{sent}_A\wedge\mathit{recv}_A$, $k_A=k_B$, $\mathit{sent}_B$, $\mathit{done}_A$, and $r_A=r_B=m_A=m_B$.
If the outcomes disagree, Alice has tested the next attempt, so $\neg\mathit{sent}_A$, $k_A=k_B+1$, $\neg\mathit{recv}_A$, $\mathit{sent}_B$, $\neg\mathit{done}_A$, and $r_B\ne m_B$.
In both cases $\neg\mathit{done}_B\wedge\neg\mathit{recv}_B$ holds.
Conversely, each of the two cases implies $\mathit{Sync}$ and the flag and counter conditions of $\theta'$.

For Alice's part we derive
\begin{equation}\label{eq:app-distill-alice}
\begin{gathered}
 \vdash\{(\theta\land\neg\mathit{sent}_A\land\mathit{recv}_A,C)\}\\[2pt]r_B:=m_A;\ L^A_{!}\\[2pt]\{(\theta',C)\}.
\end{gathered}
\end{equation}
The assignments $r_B:=m_A;\mathit{sent}_A:=\mathit{true}$ establish the received value and Alice's send flag.
The test of her body then holds, and her conditional restores $\mathit{Sync}$ and establishes the flag and counter conditions of $\theta'$.
If $m_A=r_A$, $\theta$ gives $r_A=m_B$, so her completion assignment establishes the first case.
If $m_A\ne r_A$, the outcomes disagree.
The value $r_B$ still records Alice's old outcome, so $r_B\ne m_B$ remains true while Alice retries.
Her counter increment, measurement, and flag resets establish the classical part of the second case.

For this retry, the quantum part starts at $\mathit{Pass}_{>k_A}$.
For a fresh outcome $u$, \RuleRef{Assign}, \RuleRef{Unitary}, \RuleRef{Meas}, and \RuleRef{Aux-Subst} pull the assertion after Alice's test back to
\[
\Pi^A_u(k_A+1)\,\mathit{Distill}(k_A+1,k_B,u,m_B)[\overline q].
\]
The outcome postconditions $m_A=u$ are mutually exclusive, and, when $k_A=k_B$, their quantum preconditions sum to $\mathit{Pass}_{>k_A}$ by~\eqref{eq:app-distill-accum-alice} and~\eqref{eq:app-distill-accum} at attempt $k_A+1$.
\RuleRef{Branch-Accum} therefore gives the retry triple from $\mathit{Pass}_{>k_A}$ to $C$, which takes its third case at $k_A=k_B+1$.
At the boundary $k_A=n$, $C$ is zero, so \RuleRef{Assert-Eq} restricts the postcondition to $k_A<n$ without changing its quantitative value.
The flag resets preserve $C$ by \RuleRef{Assign}.
\RuleRef{If}, \RuleRef{Skip}, \RuleRef{Seq}, and \RuleRef{Conseq} give~\eqref{eq:app-distill-alice}.

For Bob's part we derive
\begin{equation}\label{eq:app-distill-bob}
\begin{gathered}
 \vdash\{(\theta',C)\}\\[2pt]L^B_{?}\\[2pt]\{(\theta,C)\}.
\end{gathered}
\end{equation}
Bob first sets $\mathit{recv}_B:=\mathit{true}$, and $\mathit{sent}_B$ holds in both cases, so the test of his body holds.
In the first case $m_B=r_B$ holds, so his completion assignment restores $\theta$.
In the second case $m_B\ne r_B$ holds, so he increments $k_B$, tests Alice's current attempt, and clears his flags.
These updates restore $k_A=k_B$ and the two equivalences of $\theta$.

For Bob's fresh outcome $w$, the quantum rules give the precondition
\[
\Pi^B_w(k_A)\,\mathit{Distill}(k_A,k_A,m_A,w)[\overline q].
\]
The outcome postconditions $m_B=w$ are mutually exclusive, and their preconditions sum to
\[
\sum_w\Pi^B_w(k_A)\,\mathit{Distill}(k_A,k_A,m_A,w)[\overline q]
=\mathit{Distill}(k_A,k_B,m_A,m_B)[\overline q]
\]
when $k_A=k_B+1<n$, by the third case of $\mathit{Distill}$.
Thus \RuleRef{Branch-Accum} gives Bob's retry triple from $C$ in its third case to $C$ at $k_A=k_B$.
The flag resets preserve $C$.
\RuleRef{If}, \RuleRef{Skip}, \RuleRef{Seq}, and \RuleRef{Conseq} give~\eqref{eq:app-distill-bob}.
\RuleRef{Seq} applied to~\eqref{eq:app-distill-alice} and~\eqref{eq:app-distill-bob} gives~\eqref{eq:app-distill-second}.

The two derivations take opposite branches of the conditionals in the two bodies.
After $r_B:=m_A;\mathit{sent}_A:=\mathit{true}$, the test of Alice's body is equivalent to $\mathit{recv}_A$.
After $\mathit{recv}_B:=\mathit{true}$, the test of Bob's body is equivalent to $\mathit{sent}_B$, which by $\theta$ equals $\mathit{recv}_A$ before Alice's body.
After Alice's body, the derivation of~\eqref{eq:app-distill-first} passes through $\mathit{Sync}\wedge k_A<n\wedge\neg\mathit{recv}_B\wedge\mathit{sent}_A\wedge\neg\mathit{recv}_A\wedge k_A=k_B$ and that of~\eqref{eq:app-distill-second} through $\theta'$.
With the disjunction of these two assertions after Alice's body, \RuleRef{Assign}, \RuleRef{If}, \RuleRef{Seq}, and \RuleRef{Conseq} combine the two derivations into~\eqref{eq:app-distill-body}.
This is the \RuleRef{If} step in Step~III of Figure~\ref{fig:distill-proof}.

For $B\to A$, we derive
\[
\begin{gathered}
\vdash\{(\theta\land\neg\mathit{sent}_B,C)\}\\[2pt]r_A:=m_B;\ L^A_{?};\ L^B_{!}\\[2pt]\{(\theta,C)\},
\end{gathered}
\]
where $g_{BA}$ is the conjunction of its two guards, $L^A_?\equiv\mathit{recv}_A:=\mathit{true};\mathit{Body}_A$, and $L^B_!\equiv\mathit{sent}_B:=\mathit{true};\mathit{Body}_B$.
The classical updates exchange the roles of the send and receive flags in the argument above.
Alice's body again comes first, so every quantum step and both accumulation identities are unchanged.

\paragraph{Exit.}
Here
\[
\mathit{TERM}\equiv\bigwedge_{i\in\{A,B\}}\bigl((\mathit{done}_i\vee\mathit{sent}_i)\wedge(\mathit{done}_i\vee\mathit{recv}_i)\bigr).
\]
Under $\theta\wedge\mathit{TERM}$ we have $\mathit{done}_A\wedge\mathit{done}_B$, hence $m_A=m_B$ and $k_A=k_B<n$, so $C$ has value $I$ and
\begin{equation}\label{eq:app-distill-exit}
(\theta\wedge\mathit{TERM},C)\models(\mathit{Acc}_n,\ I).
\end{equation}

\paragraph{Termination.}
\label{app:case-study:distill:term}
The premises~\eqref{eq:app-distill-init} and~\eqref{eq:app-distill-body}, together with the $B\to A$ premise, are the initialization and communication premises of \RuleRef{Distributed-tot} for $(\theta,C)$.
Under $\theta$ with $\neg\mathit{done}_A$, if $\neg\mathit{sent}_A$ then $\neg\mathit{recv}_B$ and $g_{AB}$ holds.
Otherwise, if $\neg\mathit{sent}_B$ then $\neg\mathit{recv}_A$ and $g_{BA}$ holds.
Otherwise $\mathit{sent}_A\wedge\mathit{recv}_A$ and $\theta$ gives $\mathit{done}_A$, a contradiction.
Hence $\theta\wedge\neg g_{AB}\wedge\neg g_{BA}$ implies $\mathit{done}_A$, thus $\mathit{done}_B$, and thus $\mathit{TERM}$.

Let $t\equiv2(n-k_A)-\mathit{sent}_A-\mathit{recv}_A$.
Under $\theta$, $k_A\le n-1$ gives $t\ge0$.
In the $A\to B$ rendezvous every branch of Alice's part decreases $t$ by exactly $1$.
Indeed, $\mathit{sent}_A$ is false under $g_{AB}$.
The $\mathbf{skip}$ and $\mathit{done}_A$ branches set it and leave $k_A$ and $\mathit{recv}_A$ unchanged.
The $\mathit{Retry}_A$ branch is taken only when $\mathit{recv}_A$ is true, and it increments $k_A$ and clears both flags.
Bob's part changes no variable of $t$.
The quantum commands preserve the trace, and \RuleRef{Branch-Accum} sums the outcomes of each measurement using $\sum_uM_u^\dagger M_u=I$.
So the sequential rules and \RuleRef{Branch-Accum} give $\vdash\{(\theta\wedge g_{AB}\wedge t=\xi,\ I)\}\ r_B:=m_A;\ L^A_{!}\ \{(t<\xi,\ I)\}$ and $\vdash\{(t<\xi,\ I)\}\ L^B_{?}\ \{(t<\xi,\ I)\}$.
\RuleRef{Seq} then gives
\begin{equation}\label{eq:app-distill-rank}
\begin{gathered}
 \vdash\{(\theta\wedge g_{AB}\wedge t=\xi,\ I)\}\\[2pt]r_B:=m_A;\ L^A_{!};\ L^B_{?}\\[2pt]\{(t<\xi,\ I)\}.
\end{gathered}
\end{equation}
In the $B\to A$ rendezvous Bob's part changes no variable of $t$, and every branch of Alice's part decreases $t$ by exactly $1$.
Indeed, $\mathit{recv}_A$ is false under $g_{BA}$.
The $\mathbf{skip}$ and $\mathit{done}_A$ branches set it and leave $k_A$ and $\mathit{sent}_A$ unchanged.
The $\mathit{Retry}_A$ branch is taken only when $\mathit{sent}_A$ is true, and it increments $k_A$ and clears both flags.
The same derivation gives its bound-function premise.

\paragraph{Conclusion.}
\RuleRef{Distributed-tot} with the premises above, followed by \RuleRef{Conseq} with~\eqref{eq:app-distill-exit}, gives the first triple of Theorem~\ref{thm:distill-func}.
This is Step~III of Figure~\ref{fig:distill-proof}.

\paragraph{The Good variant.}
Define $\mathit{Pass}^{\mathit{good}}_{>k}$ as $\mathit{Pass}_{>k}$ with $\mathit{Good}_\ell$ in place of $\mathit{Pass}_\ell$, so $E^{\mathit{good}}_n=\mathit{Good}_0+\mathit{Rej}_0\otimes\mathit{Pass}^{\mathit{good}}_{>0}$.
Use the same $\theta$ and $\theta'$, and let
\begin{flalign*}
&C^{\mathit{good}}\equiv\mathit{Distill}^{\mathit{good}}(k_A,k_B,m_A,m_B)[\overline q],&&
\end{flalign*}where $\mathit{Distill}^{\mathit{good}}$ has the parameter types of $\mathit{Distill}$ and
\begin{flalign*}
&\mathit{Distill}^{\mathit{good}}(k,k',u,v)[\overline q]\equiv
\begin{cases}
\ket{\beta_{00}}_{a_c[k]b_c[k]},& k=k'<n\wedge u=v,\\
\mathit{Pass}^{\mathit{good}}_{>k},& k=k'<n\wedge u\ne v,\\
\sum_{w}(V^B_{k,w})^\dagger\,\mathit{Distill}^{\mathit{good}}(k,k,u,w)[\overline q]\,V^B_{k,w},& k=k'+1<n,\\
0,&\text{otherwise}.
\end{cases}&&
\end{flalign*}The third case is bounded by $\sum_w(V^B_{k,w})^\dagger V^B_{k,w}=I$, so $0\le\mathit{Distill}^{\mathit{good}}\le I$.
The quantum parts of the intermediate assertions in the initialization and communication premises are given by \RuleRef{Meas} and \RuleRef{Unitary}, namely
\[
(V^B_{k,w})^\dagger\,\mathit{Distill}^{\mathit{good}}(k,k,u,w)[\overline q]\,V^B_{k,w}
\quad\text{and}\quad
T_{k,uv}^\dagger\,\mathit{Distill}^{\mathit{good}}(k,k,u,v)[\overline q]\,T_{k,uv}
\]
before Bob's test of attempt $k$ with outcome $w$ and before the bilateral test with outcomes $u,v$, respectively.
In the $\mathit{Pass}$ derivation these preconditions equal the products $\Pi^B_w(k)\,\mathit{Distill}(k,k,u,w)[\overline q]$ and $\Pi_{uv}(k)\,\mathit{Distill}(k,k,u,v)[\overline q]$, since $\mathit{Distill}(k,k,u,w)[\overline q]$ commutes with $V^B_{k,w}$ and with $T_{k,uv}$.
The Bell projector in $\mathit{Distill}^{\mathit{good}}(k,k,u,u)[\overline q]$ acts on $b_c[k]$ and does not commute with $V^B_{k,u}$.
By~\eqref{eq:app-distill-kraus-ids}, for $r\le n$,
\[
\sum_{u,v}T_{r,uv}^\dagger\,\mathit{Distill}^{\mathit{good}}(r,r,u,v)[\overline q]\,T_{r,uv}
=\mathit{Good}_r+\mathit{Rej}_r\otimes\mathit{Pass}^{\mathit{good}}_{>r},
\]
where the right-hand side is read as $0$ for $r=n$, so that it is $E_n^{\mathit{good}}$ for $r=0$ and $\mathit{Pass}^{\mathit{good}}_{>r-1}$ for $1\le r\le n$.
This is the \RuleRef{Branch-Accum} identity needed at initialization ($r=0$) and in Alice's $\mathit{Retry}_A$ branch ($r=k_A+1$), where the sum over Alice's outcomes $u$ is taken after the sum over Bob's outcomes $w$ has produced the third case of $\mathit{Distill}^{\mathit{good}}$.
Since $\mathit{Good}_\ell\le\mathit{Pass}_\ell$, the summands of $\mathit{Pass}^{\mathit{good}}_{>k}$ are dominated by orthogonal projectors, so $0\le\mathit{Pass}^{\mathit{good}}_{>k}\le I$.
The classical steps and the remaining premises of \RuleRef{Distributed-tot} are those of the $\mathit{Pass}$ derivation.
Under $\theta\wedge\mathit{TERM}$, $C^{\mathit{good}}$ has value $\ket{\beta_{00}}_{a_c[k_A]b_c[k_A]}$ and $k_A=k_B$, so
\[
(\theta\wedge\mathit{TERM},C^{\mathit{good}})\models(\mathit{Acc}_n,\ \ket{\beta_{00}}_{a_c[k_A]b_c[k_B]}),
\]
and \RuleRef{Distributed-tot} with the invariant $(\theta,C^{\mathit{good}})$, followed by \RuleRef{Conseq}, gives the second triple of Theorem~\ref{thm:distill-func}.

\paragraph{Output bounds for every scheduler.}
\label{app:case-study:distill:output}
Fix an input $\rho$ and a computation $\pi=(\mathcal G_m)_m$.
For a terminated occurrence $\ell$ of $\pi$ whose state satisfies $\mathit{done}_A$, let $\eta_\ell^{\mathit{out}}$ be the reduced state of its quantum state on the pair $(a_c[k_A],b_c[k_B])$ of its classical state, relabeled to a fixed output pair $(o_A,o_B)$, and let
\begin{equation}\label{eq:app-distill-rho-out}
 \rho_{\mathit{out}}\triangleq\lim_{m\to\infty}\ \sum_{\ell\in\mathit{term}(\mathcal G_m),\ \ell\models\mathit{done}_A}\eta_\ell^{\mathit{out}},
\end{equation}
which exists because the sums are nondecreasing in the L\"owner order and bounded in trace by $\tr(\rho)$.
A terminated occurrence $\ell$ satisfying $\mathit{Acc}_n$ contributes $\tr(\eta_\ell^{\mathit{out}})$ to $\mathit{Post}_{(\mathit{Acc}_n,I)}$ and $\bra{\beta_{00}}\eta_\ell^{\mathit{out}}\ket{\beta_{00}}$ to $\mathit{Post}_{(\mathit{Acc}_n,\ket{\beta_{00}}_{a_c[k_A]b_c[k_B]})}$.
Since $\mathit{Acc}_n$ implies $\mathit{done}_A$, both are terms of the sum in~\eqref{eq:app-distill-rho-out}.
Theorem~\ref{thm:distill-func} and Theorem~\ref{thm:soundness}(2) therefore give, for every $n\ge1$,
\begin{equation}\label{eq:app-distill-output-bound}
\begin{aligned}
 \tr(E_n^{\mathit{pass}}\rho)&\le\mathit{Post}_{(\mathit{Acc}_n,I)}(\pi)\le\tr(\rho_{\mathit{out}}),\\
 \tr(E_n^{\mathit{good}}\rho)&\le\mathit{Post}_{(\mathit{Acc}_n,\ket{\beta_{00}}_{a_c[k_A]b_c[k_B]})}(\pi)\le\bra{\beta_{00}}\rho_{\mathit{out}}\ket{\beta_{00}}.
\end{aligned}
\end{equation}

\paragraph{Werner inputs.}
Let $\rho$ be an input whose reduced state on the $2n$ pairs of the first $n$ attempts is $\rho_F^{\otimes 2n}$, as in Section~\ref{subsec:distill}.
For $\epsilon=(1-F)/3$, a Werner pair has Bell weights $F$ on $\ket{\beta_{00}}$ and $\epsilon$ on the other three Bell states.
The one-attempt identities give
\[
\tr\bigl(\mathit{Pass}_r(\rho_F\otimes\rho_F)\bigr)=(F+\epsilon)^2+(2\epsilon)^2=p,
\qquad
\tr\bigl(\mathit{Good}_r(\rho_F\otimes\rho_F)\bigr)=F^2+\epsilon^2=g,
\]
and the rejecting effect has value $1-p$.
Independence of the pairs yields
\[
\tr(E_n^{\mathit{pass}}\rho)=\sum_{k=0}^{n-1}(1-p)^kp=1-(1-p)^n,
\qquad
\tr(E_n^{\mathit{good}}\rho)=\sum_{k=0}^{n-1}(1-p)^kg=\frac gp\bigl(1-(1-p)^n\bigr).
\]
Combining with the output bounds, for this $n$ and input $\rho$, every computation satisfies
\[
1\ge\tr(\rho_{\mathit{out}})\ge1-(1-p)^n,
\qquad
\bra{\beta_{00}}\rho_{\mathit{out}}\ket{\beta_{00}}\ge\frac gp\bigl(1-(1-p)^n\bigr).
\]
As $n\to\infty$, the first bound tends to $1$ and the second to
\[
\frac gp
=F+\frac{(1-F)(2F-1)(4F-1)}{8F^2-4F+5}>F
\qquad\text{for }\tfrac12<F<1,
\]
which is the fidelity statement of Section~\ref{subsec:distill}.

\section{Additional Case Studies}
\label{app:additional-case-studies}

We present non-local CNOT, remote state preparation, and phase choice, using the assertion and derivation conventions of Appendix~\ref{app:case-study}.

\subsection{Non-local CNOT}
\label{sec:rcnot}
\label{app:case-study:rcnot}

This protocol implements CNOT on a control qubit $C$ owned by Alice and a target qubit $T$ owned by Bob, using one shared Bell pair and one classical bit in each direction~\cite{Eisert2000NonlocalGates}.
We use the presentation of Huang et al.~\cite[Fig.~1]{Huang2004CNOTTeleportation} with registers relabeled as $C,A,B,T$.
Alice's message enables Bob's $X[T]$ correction, and Bob's message enables Alice's $Z[C]$ correction.
Neither communication is required to precede the other.
Figure~\ref{fig:rcnot-overview} shows the circuit and the program $\mathit{RCNOTProgram}$.

\begin{figure}[!htp]
\centering
\begin{subfigure}[c]{0.3\linewidth}
\centering
\begingroup
\scriptsize
\[
\Qcircuit @C=0.34em @R=0.5em {
\lstick{C} & \ctrl{1} & \qw    & \qw      & \qw    & \qw                        & \gate{Z^{m_2}}\cwx[2] & \rstick{C}\qw \\
\lstick{A} & \targ    & \meter & \cw      & \cw    & \cw                        &                         &               \\
\lstick{B} & \qw      & \ctrl{1} & \gate{H} & \meter & \cw                        & \cw                    &               \\
\lstick{T} & \qw      & \targ  & \qw      & \qw    & \gate{X^{m_1}}\cwx[-2] & \qw                    & \rstick{T}\qw
}
\]
\endgroup
\caption*{\textbf{(a)} Quantum circuit.}
\end{subfigure}\hfill
\begin{subfigure}[c]{0.69\linewidth}
\CSDisplay{\CSRCNOT}
\caption*{\textbf{(b)} \sysname\ program.}
\end{subfigure}
\caption{Quantum circuit and \sysname\ program $\mathit{RCNOTProgram}$ for non-local CNOT, following Huang et al.~\cite[Fig.~1]{Huang2004CNOTTeleportation}.}
\Description{The non-local CNOT circuit and parallel processes.
Alice and Bob initialize their local measurements and exchange correction bits through two communication branches.}
\label{fig:rcnot-overview}
\end{figure}

Let
\[
\ket\psi_{CT}=\alpha\ket{00}+\beta\ket{01}+\gamma\ket{10}+\delta\ket{11},
\qquad
\ket{\chi_0}_{CT}=\alpha\ket{00}+\beta\ket{01}+\gamma\ket{11}+\delta\ket{10},
\]
where the input is normalized and may be entangled across $C,T$.
\begin{theorem}[Correctness of non-local CNOT]\label{thm:rcnot}
\[
\vdash_{\mathit{tot}}\ \{(\mathit{true},\ket{\Phi^+}_{AB}\ket{\psi}_{CT})\}\
\mathit{RCNOTProgram}\
\{(\mathit{true},\ket{\chi_0}_{CT})\}.
\]
\end{theorem}

\begin{figure}[!tp]
\centering
\includegraphics[page=3,trim=0in 5.54in 0in 0.02in,clip,width=0.98\linewidth,height=0.90\textheight,keepaspectratio]{locqhl_all_examples_proof_figures.pdf}
\caption{Derivation for non-local CNOT.}
\Description{A non-local CNOT proof with both measurements in initialization, separate classical Sync and quantum RCNOT predicates, and the two communication premises of the Distributed-tot rule.}
\label{fig:rcnot-proof}
\end{figure}

Both measurements occur in initialization.
The two communications then remove $X_T^{m_1}$ and $Z_C^{m_2}$, respectively, in either order.
This is the branch decomposition of Huang et al.~\cite[Eq.~(1)]{Huang2004CNOTTeleportation}, written below with explicit normalization and Bob's Hadamard.

\begin{lemma}[Initialization state decomposition]\label{lem:rcnot-state-branches}
For the input $\ket{\Phi^+}_{AB}\ket{\psi}_{CT}$,
\[
\begin{aligned}
&H[B]\,\mathit{CNOT}[B,T]\,\mathit{CNOT}[C,A]
 \ket{\Phi^+}_{AB}\ket{\psi}_{CT}\\
&\qquad=\frac12\sum_{u,v\in\{0,1\}}(-1)^{uv}
 \ket{uv}_{AB}\,X_T^u Z_C^v\ket{\chi_0}_{CT}.
\end{aligned}
\]
Consequently, the joint outcome $(m_1,m_2)=(u,v)$ has probability $1/4$ and leaves the state $X_T^u Z_C^v\ket{\chi_0}_{CT}$ on $C,T$.
\end{lemma}

\begin{proof}
Expand the Bell pair as $2^{-1/2}\sum_{a\in\{0,1\}}\ket{aa}_{AB}$.
On a computational-basis component with control $c$ and target $t$, Alice's CNOT changes $A$ from $a$ to $a\oplus c$.
Set $u=a\oplus c$.
Bob's CNOT changes the target to $t\oplus a=t\oplus c\oplus u$, and his Hadamard contributes $2^{-1/2}(-1)^{av}=2^{-1/2}(-1)^{uv}(-1)^{cv}$ to outcome $v$.
The factor $(-1)^{cv}$ is $Z_C^v$, and the additional target flip is $X_T^u$.
This proves the displayed identity, including the relative phase $(-1)^{uv}$.
Measuring $A$ and $B$ selects the corresponding summand.
The relative phase becomes a global phase and disappears from its projector.
\end{proof}

\paragraph{Invariant.}
The invariant of Figure~\ref{fig:rcnot-proof} is $(\mathit{Sync},\mathit{RCNOT}(p_A,p_B,m_1,m_2)[CT])$, where
\begin{flalign}\label{eq:app-rcnot-inv}
&\begin{array}{@{}l@{}}
 \mathit{Sync}\equiv m_1,m_2,p_A,p_B\in\{0,1\}\wedge(d_A\leftrightarrow p_B=1)\wedge(d_B\leftrightarrow p_A=1),\\
 \mathit{RCNOT}(p_A,p_B,m_1,m_2)[CT]\equiv X_T^{(1-p_B)m_1}Z_C^{(1-p_A)m_2}\ket{\chi_0}_{CT}.
\end{array}&&
\end{flalign}
Write $R$ for $\mathit{RCNOT}(p_A,p_B,m_1,m_2)[CT]$.
Here $p_A,p_B$ record completion of the local corrections and $d_A,d_B$ completion of the sends.
The received variables $i,j$ are consumed by the corrections in the communication bodies, so $\mathit{Sync}$ keeps no equation for them.
Write $U_A=\mathit{CNOT}[C,A]$, $U_B=H[B]\,\mathit{CNOT}[B,T]$, and $U=U_BU_A$.

\paragraph{Initialization.}
Let $L_{\mathit{init}}$ be the composition of Alice's initialization $\mathit{CNOT}[C,A];m_1:=M[A];p_A:=0;d_A:=\mathit{false}$ and Bob's initialization $\mathit{CNOT}[B,T];H[B];m_2:=M[B];p_B:=0;d_B:=\mathit{false}$.
For $u,v\in\{0,1\}$, \RuleRef{Unitary}, \RuleRef{Meas}, \RuleRef{Aux-Subst}, \RuleRef{Assign}, \RuleRef{Seq}, and \RuleRef{Conseq} give
\begin{equation}\label{eq:app-rcnot-meas}
 \vdash\{(\mathit{true},\ U^\dagger\bigl(\ket{uv}_{AB}\,X_T^uZ_C^v\ket{\chi_0}_{CT}\bigr)U)\}\ L_{\mathit{init}}\ \{(\mathit{Sync}\wedge m_1=u\wedge m_2=v,\ R)\},
\end{equation}
where the precondition that \RuleRef{Unitary} and \RuleRef{Meas} give, read backwards from the postcondition, is
\begin{equation}\label{eq:app-rcnot-pre}
 U_A^\dagger\,\ket u_A\,U_B^\dagger\bigl(\ket v_B\,X_T^uZ_C^v\ket{\chi_0}_{CT}\bigr)U_B\,\ket u_A\,U_A
 =U^\dagger\bigl(\ket{uv}_{AB}\,X_T^uZ_C^v\ket{\chi_0}_{CT}\bigr)U,
\end{equation}
the equality holding because $\ket u_A$ commutes with Bob's gates.
The assignments to $p_A,d_A,p_B,d_B$ are handled by \RuleRef{Assign}, and \RuleRef{Conseq} uses $R=X_T^{m_1}Z_C^{m_2}\ket{\chi_0}_{CT}$ at $p_A=p_B=0$.
The four classical postconditions are mutually exclusive and the four preconditions are orthogonal projectors, so \RuleRef{Branch-Accum} and \RuleRef{Conseq} with Lemma~\ref{lem:rcnot-state-branches}, which gives
\begin{equation}\label{eq:app-rcnot-accum}
 \ket{\Phi^+}_{AB}\ket\psi_{CT}\ \le\ U^\dagger\Bigl(\sum_{u,v}\ket{uv}_{AB}\,X_T^uZ_C^v\ket{\chi_0}_{CT}\Bigr)U,
\end{equation}
yield the initialization premise
\begin{equation}\label{eq:app-rcnot-init}
 \vdash\{(\mathit{true},\ \ket{\Phi^+}_{AB}\ket\psi_{CT})\}\ L_{\mathit{init}}\ \{(\mathit{Sync},R)\}.
\end{equation}

\paragraph{Matching communication bodies.}
The matching pairs are $c_1$ (Alice's send with Bob's receive) and $c_2$ (Bob's send with Alice's receive), with guards $g_1\equiv\neg d_A\wedge p_B=0$ and $g_2\equiv\neg d_B\wedge p_A=0$.
For classical formulas $\varphi_1,\varphi_2$ with $\varphi_1\to m_1\in\{0,1\}\wedge i=m_1$ and $\varphi_2\to m_2\in\{0,1\}\wedge j=m_2$, \RuleRef{If}, \RuleRef{Unitary}, \RuleRef{Skip}, and \RuleRef{Conseq} give
\begin{equation}\label{eq:app-rcnot-corr}
\begin{aligned}
 &\vdash\{(\varphi_1,\ X_T^{m_1}Z_C^{(1-p_A)m_2}\ket{\chi_0}_{CT})\}\ \mathbf{if}\ i=1\ \mathbf{then}\ X[T]\ \mathbf{else}\ \mathbf{skip}\ \mathbf{fi}\ \{(\varphi_1,\ Z_C^{(1-p_A)m_2}\ket{\chi_0}_{CT})\},\\
 &\vdash\{(\varphi_2,\ X_T^{(1-p_B)m_1}Z_C^{m_2}\ket{\chi_0}_{CT})\}\ \mathbf{if}\ j=1\ \mathbf{then}\ Z[C]\ \mathbf{else}\ \mathbf{skip}\ \mathbf{fi}\ \{(\varphi_2,\ X_T^{(1-p_B)m_1}\ket{\chi_0}_{CT})\}.
\end{aligned}
\end{equation}
The then-branches use $X_TX_T=Z_CZ_C=I$ and $X_TZ_C=Z_CX_T$.
The two communication premises of \RuleRef{Distributed-tot} are
\begin{equation}\label{eq:app-rcnot-bodies}
\begin{aligned}
 &\vdash\{(\mathit{Sync}\wedge g_1,R)\}\ i:=m_1;\ d_A:=\mathit{true};\ \mathbf{if}\ i=1\ \mathbf{then}\ X[T]\ \mathbf{else}\ \mathbf{skip}\ \mathbf{fi};\ p_B:=1\ \{(\mathit{Sync},R)\},\\
 &\vdash\{(\mathit{Sync}\wedge g_2,R)\}\ j:=m_2;\ \mathbf{if}\ j=1\ \mathbf{then}\ Z[C]\ \mathbf{else}\ \mathbf{skip}\ \mathbf{fi};\ p_A:=1;\ d_B:=\mathit{true}\ \{(\mathit{Sync},R)\}.
\end{aligned}
\end{equation}
Both are derived as~\eqref{eq:app-swap-outline}.
For $c_1$, under $g_1$ we have $p_B=0$, so $R=X_T^{m_1}Z_C^{(1-p_A)m_2}\ket{\chi_0}_{CT}$.
\RuleRef{Assign} handles $i:=m_1$ and $d_A:=\mathit{true}$.
The intermediate assertions carry $\mathit{Sync}$ without the conjunct $(d_A\leftrightarrow p_B=1)$, together with $p_B=0\wedge d_A\wedge i=m_1$.
The conditional removes $X_T^{m_1}$ by~\eqref{eq:app-rcnot-corr} with $\varphi_1$ the intermediate assertion.
The assignment $p_B:=1$ restores the dropped conjunct, and $R=Z_C^{(1-p_A)m_2}\ket{\chi_0}_{CT}$ at $p_B=1$.
For $c_2$ the correction precedes $d_B:=\mathit{true}$, so the conjunct $(d_B\leftrightarrow p_A=1)$ is dropped between $p_A:=1$ and $d_B:=\mathit{true}$.
Otherwise the derivation is symmetric with $j$, $m_2$, $Z[C]$, $p_A$, $d_B$.

\paragraph{Exit.}
$\mathit{TERM}\equiv d_A\wedge p_A\ne0\wedge p_B\ne0\wedge d_B$, so under $\mathit{Sync}\wedge\mathit{TERM}$ both exponents in $R$ vanish and
\begin{equation}\label{eq:app-rcnot-exit}
 (\mathit{Sync}\wedge\mathit{TERM},R)\models(\mathit{true},\ket{\chi_0}_{CT}).
\end{equation}

\paragraph{Termination.}
Let $t\equiv2-d_A-d_B$.
Under $\mathit{Sync}$, $t\ge0$, and $\neg g_1\wedge\neg g_2$ is $d_A\wedge d_B$, which is $\mathit{TERM}$ by $d_A\leftrightarrow p_B=1$ and $d_B\leftrightarrow p_A=1$.
Each body of~\eqref{eq:app-rcnot-bodies} sets the flag that is false under its guard and changes no other variable of $t$, so the sequential rules give
\begin{equation}\label{eq:app-rcnot-rank}
 \vdash\{(\mathit{Sync}\wedge g_1\wedge t=\xi,\ I)\}\ i:=m_1;\ d_A:=\mathit{true};\ \mathbf{if}\ i=1\ \mathbf{then}\ X[T]\ \mathbf{else}\ \mathbf{skip}\ \mathbf{fi};\ p_B:=1\ \{(t<\xi,\ I)\}
\end{equation}
and its counterpart for $c_2$.

\paragraph{Conclusion.}
\RuleRef{Distributed-tot} with~\eqref{eq:app-rcnot-init}, \eqref{eq:app-rcnot-bodies}, and~\eqref{eq:app-rcnot-rank}, followed by \RuleRef{Conseq} with~\eqref{eq:app-rcnot-exit}, gives Theorem~\ref{thm:rcnot}.
This is the derivation of Figure~\ref{fig:rcnot-proof}.

\newcommand{\true}{\mathit{true}}
\newcommand{\false}{\mathit{false}}
\newcommand{\PC}{\mathit{PhaseChoiceProgram}}
\newcommand{\TERM}{\mathit{TERM}}

\newcommand{\RSP}{\mathit{RSPProgram}}
\newcommand{\CSRSP}{\CSPar{
 R(\alpha)[A];H[A];m:=M[A];d:=\mathit{false};\\
 \CSKeyword{do}\ \neg d;\CSComm{c!m}\to d:=\mathit{true}\ \CSKeyword{od}
}{
 p:=0;\\
 \CSKeyword{do}\ p=0;\CSComm{c?r}\to\\
 \quad\CSKeyword{if}\ r=1\ \CSKeyword{then}\ Z[B]\ \CSKeyword{else}\ \mathbf{skip}\ \CSKeyword{fi};p:=1\ \CSKeyword{od}
}}

\newcommand{\CSPhase}{\CSPar{
 a:=\mathit{false};\\
 \CSKeyword{do}\ \neg a;\CSComm{c!0}\to a:=\mathit{true}\\
 \CSChoice\ \neg a;\CSComm{c!1}\to a:=\mathit{true}\ \CSKeyword{od}
}{
 b:=\mathit{false};\\
 \CSKeyword{do}\ \neg b;\CSComm{c?s}\to U(s)[B];b:=\mathit{true}\ \CSKeyword{od}
}}

\subsection{Remote State Preparation}
\label{app:case-study:rsp}

This example shows that \sysname\ verifies a protocol whose specification depends on a real classical parameter.
Its postcondition ranges over a continuum of target states.

Alice holds a real classical variable $\alpha$ with $0\le\alpha<2\pi$, which no command changes, and Alice and Bob initially share the Bell state $\ket{\Phi^+}_{AB}$.
Write
\[
\ket{\psi_\alpha}=\tfrac1{\sqrt2}\bigl(\ket0+e^{i\alpha}\ket1\bigr),
\qquad
R(\alpha)=\ket0\!\bra0+e^{i\alpha}\ket1\!\bra1 .
\]
The variable $d$ is Boolean, $p\in\{0,1\}$, and $m,r$ take values in $\{0,1\}$.
Alice applies the parameterized gate $R(\alpha)$ and then $H$ to $A$, measures $A$ in the computational basis, and sends the outcome on the channel $c$.
Bob applies $Z$ to $B$ when the outcome is $1$.
Figure~\ref{fig:rsp-overview} shows the circuit and the program $\RSP$.

\begin{figure}[!htp]
\centering
\begin{subfigure}[c]{0.3\linewidth}
\centering
\begingroup
\scriptsize
\[
\Qcircuit @C=0.34em @R=0.5em {
\lstick{A} & \gate{R(\alpha)} & \gate{H} & \meter & \cw \\
\lstick{B} & \qw              & \qw      & \qw    & \gate{Z^{m}}\cwx[-1] & \rstick{\ket{\psi_\alpha}}\qw
}
\]
\endgroup
\caption*{\textbf{(a)} Quantum circuit.}
\end{subfigure}\hfill
\begin{subfigure}[c]{0.69\linewidth}
\CSDisplay{\CSRSP}
\caption*{\textbf{(b)} \sysname\ program.}
\end{subfigure}
\caption{Quantum circuit and \sysname\ program $\RSP$ for remote state preparation.}
\Description{Alice applies R of alpha and H to her half of a Bell pair, measures it, and sends the outcome.
Bob applies Z to his qubit when the outcome is 1 and obtains psi alpha.}
\label{fig:rsp-overview}
\end{figure}

The state vector after Alice's two gates is
\begin{equation}\label{eq:rsp-vec}
H_AR(\alpha)_A\ket{\Phi^+}_{AB}=\tfrac1{\sqrt2}\bigl(\ket0_A\ket{\psi_\alpha}_B+\ket1_AZ\ket{\psi_\alpha}_B\bigr),
\end{equation}
so outcome $u$ leaves Bob in $Z^u\ket{\psi_\alpha}$ with probability $\tfrac12$, and the correction $Z^u$ restores $\ket{\psi_\alpha}$.

\begin{theorem}[Correctness of remote state preparation]\label{thm:rsp}
\[
\vdash_{\mathit{tot}}\ \{(0\le\alpha<2\pi,\ \ket{\Phi^+}_{AB})\}\ \RSP\ \{(0\le\alpha<2\pi,\ \ket{\psi_\alpha}_B)\}.
\]
\end{theorem}

From the Bell state, Bob ends in $\ket{\psi_\alpha}$ for every $\alpha$ in $[0,2\pi)$, so one triple covers every target state $\ket{\psi_\alpha}$.

\paragraph{Invariant.}
The invariant is $(\mathit{Sync},\mathit{RSP}(p,m,\alpha)[B])$, where
\begin{flalign*}
&\begin{array}{@{}l@{}}
\mathit{Sync}\equiv 0\le\alpha<2\pi\wedge m\in\{0,1\}\wedge p\in\{0,1\}\wedge(d\leftrightarrow p=1),\\
\mathit{RSP}(p,m,\alpha)[B]\equiv Z_B^{(1-p)m}\ket{\psi_\alpha}_B .
\end{array}&&
\end{flalign*}
Write $C$ for $\mathit{RSP}(p,m,\alpha)[B]$.
This quantum predicate records the pending correction when $p=0$ and reduces to the target when $p=1$.
The bound function is $1-d$.

No command changes $\alpha$, so every assertion below carries the conjunct $0\le\alpha<2\pi$, which we leave implicit.
The only matching pair joins Alice's branch and Bob's branch on $c$.
Its guard $g$, the condition $\TERM$, and the sequence $L_c$ of its communication effect $r:=m$ and the two branch bodies are
\[
\begin{aligned}
g&\equiv\neg d\wedge p=0,
\qquad
\TERM\equiv d\wedge p\ne0,\\
L_c&\equiv r:=m;\ d:=\true;\ \CSKeyword{if}\ r=1\ \CSKeyword{then}\ Z[B]\ \CSKeyword{else}\ \mathbf{skip}\ \CSKeyword{fi};\ p:=1 .
\end{aligned}
\]

\paragraph{Initialization.}
Let $\Pi_\alpha\triangleq\sum_{u\in\{0,1\}}\ket u_A\,Z^u\ket{\psi_\alpha}_B$, a sum of mutually orthogonal projectors, and $V\triangleq H_AR(\alpha)_A$.
Then $0\le\Pi_\alpha\le I$, and since $V\ket{\Phi^+}_{AB}$ is a unit vector in the range of $\Pi_\alpha$ by~\eqref{eq:rsp-vec},
\begin{equation}\label{eq:rsp-R}
\ket{\Phi^+}_{AB}\ \le\ V^\dagger\Pi_\alpha V .
\end{equation}
For $u\in\{0,1\}$ the following derivation holds.
\begin{equation}\label{eq:rsp-meas}
\begin{array}{@{}l@{\qquad}l@{}}
 \{(\true,\ \ket u_A\,Z^u\ket{\psi_\alpha}_B)\}\\
 \quad m:=M[A]\\
 \{(m=u,\ Z^u\ket{\psi_\alpha}_B)\} & \RuleRef{Meas},\ \RuleRef{Aux-Subst}\\
 \models\ \{(m=u,\ Z^m\ket{\psi_\alpha}_B)\} & \RuleRef{Conseq}
\end{array}
\end{equation}
The two classical postconditions are mutually exclusive and share the quantum postcondition $Z^m\ket{\psi_\alpha}_B$.
Their preconditions sum to $\Pi_\alpha\le I$, so \RuleRef{Branch-Accum} and \RuleRef{Conseq} give
\begin{equation}\label{eq:rsp-accum}
\vdash\{(\true,\ \Pi_\alpha)\}\ m:=M[A]\ \{(m\in\{0,1\},\ Z^m\ket{\psi_\alpha}_B)\}.
\end{equation}
The initialization premise is derived as follows.
\begin{equation}\label{eq:rsp-init}
\begin{array}{@{}l@{\qquad}l@{}}
 \{(\true,\ \ket{\Phi^+}_{AB})\}\ \models\ \{(\true,\ V^\dagger\Pi_\alpha V)\} & \RuleRef{Conseq},\ \eqref{eq:rsp-R}\\
 \quad R(\alpha)[A];\\
 \{(\true,\ H_A\Pi_\alpha H_A)\} & \RuleRef{Unitary}\\
 \quad H[A];\\
 \{(\true,\ \Pi_\alpha)\} & \RuleRef{Unitary}\\
 \quad m:=M[A];\\
 \{(m\in\{0,1\},\ Z^m\ket{\psi_\alpha}_B)\} & \eqref{eq:rsp-accum}\\
 \quad d:=\false;\ p:=0\\
 \{(m\in\{0,1\}\wedge\neg d\wedge p=0,\ Z^m\ket{\psi_\alpha}_B)\} & \RuleRef{Assign},\ \RuleRef{Seq}\\
 \models\ \{(\mathit{Sync},C)\} & \RuleRef{Conseq}
\end{array}
\end{equation}
The first \RuleRef{Unitary} step has the precondition $R(\alpha)^\dagger H\Pi_\alpha H\,R(\alpha)=V^\dagger\Pi_\alpha V$, with the gate parameter evaluated in the current classical state.
The last step holds because $C$ is $Z^m\ket{\psi_\alpha}_B$ where $p=0$.

\paragraph{Matching communication bodies.}
The communication premise
\begin{equation}\label{eq:rsp-body}
\vdash\{(\mathit{Sync}\wedge g,\ C)\}\ L_c\ \{(\mathit{Sync},C)\}
\end{equation}
is derived as follows.
\[
\begin{array}{@{}l@{\qquad}l@{}}
 \{(\mathit{Sync}\wedge g,\ C)\}\ \models\ \{(\mathit{Sync}\wedge g,\ Z^m\ket{\psi_\alpha}_B)\} & \RuleRef{Conseq}\\
 \quad r:=m;\\
 \{(\mathit{Sync}\wedge g\wedge r=m,\ Z^m\ket{\psi_\alpha}_B)\} & \RuleRef{Assign}\\
 \quad d:=\true;\\
 \{(m\in\{0,1\}\wedge d\wedge p=0\wedge r=m,\ Z^m\ket{\psi_\alpha}_B)\} & \RuleRef{Assign}\\
 \quad \CSKeyword{if}\ r=1\ \CSKeyword{then}\ Z[B]\ \CSKeyword{else}\ \mathbf{skip}\ \CSKeyword{fi};\\
 \{(m\in\{0,1\}\wedge d\wedge p=0\wedge r=m,\ \ket{\psi_\alpha}_B)\} & \RuleRef{If}\\
 \quad p:=1\\
 \{(m\in\{0,1\}\wedge d\wedge p=1,\ \ket{\psi_\alpha}_B)\} & \RuleRef{Assign}\\
 \models\ \{(\mathit{Sync},C)\} & \RuleRef{Conseq}
\end{array}
\]
The first step holds because $C$ is $Z^m\ket{\psi_\alpha}_B$ where $p=0$.
In the conditional, the then-branch is \RuleRef{Unitary} for $\{(m\in\{0,1\}\wedge d\wedge p=0\wedge r=m,\ Z\ket{\psi_\alpha}_B)\}\ Z[B]\ \{(m\in\{0,1\}\wedge d\wedge p=0\wedge r=m,\ \ket{\psi_\alpha}_B)\}$, preceded by \RuleRef{Conseq} with $(m\in\{0,1\}\wedge d\wedge p=0\wedge r=m\wedge r=1,\ Z^m\ket{\psi_\alpha}_B)\models(m\in\{0,1\}\wedge d\wedge p=0\wedge r=m,\ Z\ket{\psi_\alpha}_B)$ since $m=r=1$ there.
The else-branch is \RuleRef{Skip} preceded by \RuleRef{Conseq}, since $m=r=0$ there.
The last step holds because $d\wedge p=1$ gives $d\leftrightarrow p=1$, and $C$ is $\ket{\psi_\alpha}_B$ where $p=1$.

\paragraph{Exit.}
Under $\mathit{Sync}\wedge\TERM$ we have $p=1$, so $C$ is $\ket{\psi_\alpha}_B$ and
\begin{equation}\label{eq:rsp-exit}
(\mathit{Sync}\wedge\TERM,C)\models(0\le\alpha<2\pi,\ \ket{\psi_\alpha}_B).
\end{equation}

\paragraph{Termination.}
For a fresh integer variable $\xi$, the bound-function premise
\begin{equation}\label{eq:rsp-rank}
\vdash\{(\mathit{Sync}\wedge g\wedge 1-d=\xi,\ I)\}\ L_c\ \{(1-d<\xi,\ I)\}
\end{equation}
is derived as follows.
\[
\begin{array}{@{}l@{\qquad}l@{}}
 \{(\mathit{Sync}\wedge g\wedge 1-d=\xi,\ I)\}\ \models\ \{(\xi=1,\ I)\} & \RuleRef{Conseq}\\
 \quad r:=m;\\
 \{(\xi=1,\ I)\} & \RuleRef{Assign}\\
 \quad d:=\true;\\
 \{(1-d<\xi,\ I)\} & \RuleRef{Assign}\\
 \quad \CSKeyword{if}\ r=1\ \CSKeyword{then}\ Z[B]\ \CSKeyword{else}\ \mathbf{skip}\ \CSKeyword{fi};\\
 \{(1-d<\xi,\ I)\} & \RuleRef{If}\\
 \quad p:=1\\
 \{(1-d<\xi,\ I)\} & \RuleRef{Assign}
\end{array}
\]
The first step uses $\neg d$ under $g$.
Both branches of the conditional preserve $(1-d<\xi,\ I)$ by \RuleRef{Unitary}, \RuleRef{Skip}, and \RuleRef{Conseq}, since $Z^\dagger IZ=I$ and neither branch changes $d$.
Under $\mathit{Sync}$ the bound function is nonnegative.
If $\mathit{Sync}$ holds and $g$ fails, then $d$ holds, since $\neg d$ gives $p=0$ by $d\leftrightarrow p=1$ and hence $g$.
Hence $p=1$ and $\TERM$.

\paragraph{Conclusion.}
\RuleRef{Distributed-tot} applied to~\eqref{eq:rsp-init}, \eqref{eq:rsp-body}, and~\eqref{eq:rsp-rank} gives
\[
\vdash_{\mathit{tot}}\ \{(0\le\alpha<2\pi,\ \ket{\Phi^+}_{AB})\}\ \RSP\ \{(\mathit{Sync}\wedge\TERM,\ C)\}.
\]
\RuleRef{Conseq} with~\eqref{eq:rsp-exit} gives Theorem~\ref{thm:rsp}.

\subsection{Phase Choice}
\label{app:case-study:phase}

This example shows that \sysname\ verifies a program whose quantum output depends on the scheduler's choice of communication.
Its postcondition relates the classical record of that choice to the resulting quantum state.

Alice and Bob initially share the Bell state $\ket{\Phi^+}_{AB}$.
The variables $a,b$ are Boolean, and $s$ takes values in $\{0,1\}$.
Alice may send either $0$ or $1$ on the channel $c$, and the scheduler chooses which.
After receiving $s$, Bob applies the parameterized phase rotation
\[
U(s)=\sqrt{q_s}\,I+i\sqrt{1-q_s}\,Z,
\qquad q_0=0.9,\quad q_1=0.7.
\]
Since $Z^\dagger=Z$ and $Z^2=I$, $U(s)^\dagger U(s)=I$.
Figure~\ref{fig:phase-overview} shows the program $\PC$ and its circuit.

\begin{figure}[!htp]
\centering
\begin{subfigure}[c]{0.3\linewidth}
\centering
\begingroup
\scriptsize
\[
\Qcircuit @C=0.6em @R=1.5em {
\lstick{A} & \qw & \qw                   & \qw \\
\lstick{s} & \cw & \cw                   &     \\
\lstick{B} & \qw & \gate{U(s)}\cwx[-1]   & \qw
}
\]
\endgroup
\caption*{\textbf{(a)} Quantum circuit.}
\end{subfigure}\hfill
\begin{subfigure}[c]{0.69\linewidth}
\CSDisplay{\CSPhase}
\caption*{\textbf{(b)} \sysname\ program.}
\end{subfigure}
\caption{Quantum circuit and \sysname\ program $\PC$ for phase choice.}
\Description{Alice and Bob share a Bell pair. The scheduler selects the bit s that Alice sends, and Bob applies the phase rotation U of s to his qubit.}
\label{fig:phase-overview}
\end{figure}

For $s\in\{0,1\}$ let
\[
\ket{\chi_s}_{AB}=\sqrt{q_s}\ket{\Phi^+}_{AB}+i\sqrt{1-q_s}\ket{\Phi^-}_{AB}.
\]
Bob's gate satisfies
\begin{equation}\label{eq:phase-vec}
U(s)_B\ket{\Phi^+}_{AB}=\ket{\chi_s}_{AB}.
\end{equation}
Sending $v$ therefore leaves $s=v$ and the quantum state $\ket{\chi_v}_{AB}$.
Both matching pairs are enabled after initialization from the same input cq-state, and the scheduler can select either one.
The two resulting states have fidelities $q_0=0.9$ and $q_1=0.7$ with the fixed Bell state $\ket{\Phi^+}_{AB}$, so they differ.

\begin{theorem}[Correctness of phase choice]\label{thm:phase}
\[
\vdash_{\mathit{tot}}\ \{(\true,\ \ket{\Phi^+}_{AB})\}\ \PC\ \{(\true,\ \ket{\chi_s}_{AB})\}.
\]
\end{theorem}

From the initial Bell state, every scheduler produces $\ket{\chi_s}_{AB}$ for its recorded choice $s$.
One triple covers both choices without requiring the two output states to agree.

\paragraph{Invariant.}
The invariant is $(\mathit{Sync},\mathit{PhaseChoice}(a,s)[AB])$, where
\begin{flalign*}
&\mathit{Sync}\equiv(a\leftrightarrow b),
\qquad
\mathit{PhaseChoice}(a,s)[AB]\equiv U(s)_B^{a}\ket{\Phi^+}_{AB}.&&
\end{flalign*}
In the exponent, $a$ counts as $1$ when true and $0$ when false.
Write $C$ for $\mathit{PhaseChoice}(a,s)[AB]$.
This quantum predicate is $\ket{\Phi^+}_{AB}$ when $a=0$ and reduces to the target $\ket{\chi_s}_{AB}$ when $a=1$.
The bound function is $1-a$.
Alice's two branches share the guard $\neg a$ and the channel $c$, so the program does not have compatible branches.
Soundness covers every well-formed program, so the derivation below establishes the theorem without this condition.

The matching pairs are $d_v$ for $v\in\{0,1\}$, in which Alice sends $v$.
Their common guard $g$, the condition $\TERM$, and the sequence $L_v$ of the communication effect $s:=v$ of $d_v$ and the two branch bodies are
\[
g\equiv\neg a\wedge\neg b,
\qquad
L_v\equiv s:=v;\ a:=\true;\ U(s)[B];\ b:=\true,
\qquad
\TERM\equiv a\wedge b.
\]

\paragraph{Initialization.}
\RuleRef{Assign}, \RuleRef{Seq}, and \RuleRef{Conseq} give
\begin{equation}\label{eq:phase-init}
\vdash\{(\true,\ \ket{\Phi^+}_{AB})\}\ a:=\false;\ b:=\false\ \{(\mathit{Sync},C)\},
\end{equation}
since $(\mathit{Sync},C)[\false/b][\false/a]\equiv(\false\leftrightarrow\false,\ \ket{\Phi^+}_{AB})$.

\paragraph{Bob's branch body.}
By~\eqref{eq:phase-vec} and unitarity,
\begin{equation}\label{eq:phase-adj}
U(s)_B^\dagger\ket{\chi_s}_{AB}=\ket{\Phi^+}_{AB}.
\end{equation}
The following derivation holds.
\begin{equation}\label{eq:phase-outline}
\begin{array}{@{}l@{\qquad}l@{}}
 \{(a,\ \ket{\Phi^+}_{AB})\}\\
 \quad U(s)[B];\\
 \{(a,\ \ket{\chi_s}_{AB})\} & \RuleRef{Unitary},\ \eqref{eq:phase-adj}\\
 \quad b:=\true\\
 \{(\mathit{Sync},C)\} & \RuleRef{Assign},\ \RuleRef{Conseq}
\end{array}
\end{equation}
The last step uses $(a,\ket{\chi_s}_{AB})\models(\mathit{Sync},C)[\true/b]$, since $(\mathit{Sync},C)[\true/b]$ is $(a,C)$ and $C$ is $\ket{\chi_s}_{AB}$ where $a$ holds.
By \RuleRef{Seq} this gives
\begin{equation}\label{eq:phase-local}
\vdash\{(a,\ \ket{\Phi^+}_{AB})\}\ U(s)[B];\ b:=\true\ \{(\mathit{Sync},C)\}.
\end{equation}

\paragraph{Matching communication bodies.}
For $v\in\{0,1\}$,
\begin{equation}\label{eq:phase-body}
\vdash\{(\mathit{Sync}\wedge g,\ C)\}\ L_v\ \{(\mathit{Sync},C)\}
\end{equation}
by the derivation
\[
\begin{array}{@{}l@{\qquad}l@{}}
 \{(\mathit{Sync}\wedge g,\ C)\}\ \models\ \{(\true,\ \ket{\Phi^+}_{AB})\} & \RuleRef{Conseq}\\
 \quad s:=v;\ a:=\true;\\
 \{(a,\ \ket{\Phi^+}_{AB})\} & \RuleRef{Assign},\ \RuleRef{Seq}\\
 \quad U(s)[B];\ b:=\true\\
 \{(\mathit{Sync},C)\} & \eqref{eq:phase-local}
\end{array}
\]
Under $g$, $a$ is false, so $C$ is $\ket{\Phi^+}_{AB}$, which gives the first step.
The assignment $s:=v$ records the selected communication, and no later command changes $s$.
The same proof applies to both matching pairs because~\eqref{eq:phase-adj} holds for both values of $s$.

\paragraph{Exit.}
Under $\mathit{Sync}\wedge\TERM$ the flag $a$ holds, so $C$ is $\ket{\chi_s}_{AB}$ and
\begin{equation}\label{eq:phase-exit}
(\mathit{Sync}\wedge\TERM,C)\models(\true,\ \ket{\chi_s}_{AB}).
\end{equation}

\paragraph{Termination.}
For $v\in\{0,1\}$ and a fresh integer variable $\xi$,
\begin{equation}\label{eq:phase-rank}
\vdash\{(\mathit{Sync}\wedge g\wedge 1-a=\xi,\ I)\}\ L_v\ \{(1-a<\xi,\ I)\}
\end{equation}
by the derivation
\[
\begin{array}{@{}l@{\qquad}l@{}}
 \{(\mathit{Sync}\wedge g\wedge 1-a=\xi,\ I)\}\ \models\ \{(\xi=1,\ I)\} & \RuleRef{Conseq}\\
 \quad s:=v;\ a:=\true;\\
 \{(a\wedge\xi=1,\ I)\} & \RuleRef{Assign},\ \RuleRef{Seq}\\
 \quad U(s)[B];\\
 \{(a\wedge\xi=1,\ I)\} & \RuleRef{Unitary}\\
 \quad b:=\true\\
 \{(a\wedge\xi=1,\ I)\}\ \models\ \{(1-a<\xi,\ I)\} & \RuleRef{Assign},\ \RuleRef{Conseq}
\end{array}
\]
The first step uses $\neg a$ under $g$.
The unitary step preserves the classical assertion and $I$, since $U(s)_B^\dagger I U(s)_B=I$.
Under $\mathit{Sync}$ the bound function is nonnegative, and $\mathit{Sync}\wedge\neg g$ gives $a\wedge b$, so no schedule deadlocks.

\paragraph{Conclusion.}
\RuleRef{Distributed-tot} applied to~\eqref{eq:phase-init}, \eqref{eq:phase-body}, and~\eqref{eq:phase-rank} gives
\[
\vdash_{\mathit{tot}}\ \{(\true,\ \ket{\Phi^+}_{AB})\}\ \PC\ \{(\mathit{Sync}\wedge\TERM,\ C)\}.
\]
\RuleRef{Conseq} with~\eqref{eq:phase-exit} gives Theorem~\ref{thm:phase}.

\end{document}